\documentclass[12 pt, fleqn, a4paper]{article} 
\usepackage{hyperref}
\hypersetup{pdfstartview = FitH,
            pdfborder    = {0 0 0.5},
            colorlinks   = false}
 \usepackage{epsfig, subcaption}
 \usepackage{multirow}
 \usepackage{tikz}
 \usetikzlibrary{arrows.meta}
 \usepackage{clshan-math}
 \usepackage{clshan-dm-dd, clshan-dm-ddd}
 \usepackage{clshan-nu}
 \def \lsim {\:\raisebox{-0.7 ex}{$\stackrel{\textstyle <}{\sim}$}\:}
 \def \gsim {\:\raisebox{-0.7 ex}{$\stackrel{\textstyle >}{\sim}$}\:}
 \newcommand{\seta}              {\sin  (  \eta)}
 \newcommand{\sdeta}             {\sin  (2 \eta)}
 \newcommand{\ceta}              {\cos  (  \eta)}
 \newcommand{\cceta}             {\cos^2(  \eta)}
 \newcommand{\stheta}            {\sin  (  \theta_{\rm N_R, \nu_{in}})}
 \newcommand{\sdtheta}           {\sin  (2 \theta_{\rm N_R, \nu_{in}})}
 \newcommand{\sstheta}           {\sin^2(  \theta_{\rm N_R, \nu_{in}})}
 \newcommand{\ssstheta}          {\sin^3(  \theta_{\rm N_R, \nu_{in}})}
 \newcommand{\cctheta}           {\cos^2(  \theta_{\rm N_R, \nu_{in}})}
 \newcommand{\ccctheta}          {\cos^3(  \theta_{\rm N_R, \nu_{in}})}
 \def \PeriodAa        {  0    -- 365}
 \def \PlotNumberAa    {00000}
 \def \PeriodCa        { 19.49 --  79.49}
 \def \PeriodCb        {110.74 -- 170.74}
 \def \PeriodCc        {201.99 -- 261.99}
 \def \PeriodCd        {293.24 -- 353.24}
 \def \PlotNumberCa    {04949}
 \def \PlotNumberCb    {14074}
 \def \PlotNumberCc    {23199}
 \def \PlotNumberCd    {32324}
 \newcommand{\rmB}               {\rmXA{B}   {8}}
 \newcommand{\rmF}     [1] [ 19] {\rmXA{F}  {#1}}
 \newcommand{\rmS}               {\rmXA{S}  {32}}
 \newcommand{\rmCl}    [1] [ 35] {\rmXA{Cl} {#1}}
 \newcommand{\rmBr}    [1] [ 79] {\rmXA{Br} {#1}}
 \newcommand{\rmI}               {\rmXA{I} {127}}
\newcommand{\InsertSKPPlotS} [3] [10.5] {
\begin{figure} [t!]
\begin{center}
 \includegraphics [width = #1 cm] {skp-#2}
\end{center}
\caption{
 #3
}
\label{fig:#2}
\end{figure}
}
\newcommand{\InsertSKPPlotD} [7] [8.25] {
\begin{figure} [t!]
\begin{center}
 \begin{subfigure} [c] {#1 cm}
  \includegraphics [width = #1 cm] {skp-#2}
 \caption{#4}
 \end{subfigure}
 \hspace{1 cm}
 \begin{subfigure} [c] {#1 cm}
  \includegraphics [width = #1 cm] {skp-#3}
 \caption{#5}
 \end{subfigure}
\end{center}
\caption{
 #7
}
\label{fig:#6}
\end{figure}
}
\newcommand{\InsertPlotNang} [6] {%
 \begin{minipage} {#1 cm}
  {\begin{center}
    \includegraphics [width = #1 cm]
     {#2_ang#3-\ShortFrame-\EventNumber-#4#5} \\ \vspace{0.05 cm}
    {\small #6}
   \end{center}}
 \end{minipage}
}
\newcommand{\InsertSubfigureNangAnnual} [3] {
 \InsertPlotNang
  {8}
  {#1} {#2} {\PlotNumberAa} {#3} {\PeriodAa\ day}%
 \\ \vspace{0.2 cm}
 \InsertPlotNang
  {4}
  {#1} {#2} {\PlotNumberCa} {#3} {\PeriodCa\ day}%
 \InsertPlotNang
  {4}
  {#1} {#2} {\PlotNumberCb} {#3} {\PeriodCb\ day}%
 \InsertPlotNang
  {4}
  {#1} {#2} {\PlotNumberCc} {#3} {\PeriodCc\ day}%
 \InsertPlotNang
  {4}
  {#1} {#2} {\PlotNumberCd} {#3} {\PeriodCd\ day}%
}
\newcommand{\InsertPlotdRdQ} [4] {
 \begin{subfigure} [c] {#1 cm}%
  \includegraphics [width = #1 cm]
   {#2_dRdQ-\Target-\WIMPMass-\vzero#3#4-\EnergyWindow-\EventNumber-\PlotNumberAa}%
 \end{subfigure}
}
\newcommand{\InsertPlotNRang} [7] {
 \begin{subfigure} [c] {#1 cm}%
  \includegraphics [width = #1 cm]
   {#2_#3_ang-\Target-\WIMPMass-\vzero#4#5-\ShortFrame-\EnergyWindow-\EventNumber-#6#7}%
 \end{subfigure}
}
\newcommand{\InsertSubfigureNRangAnnual} [5] {
 \InsertPlotNRang
  {4.5}
  {#1} {#2} {#3} {#4} {\PlotNumberAa} {#5}%
 \\ \vspace{0.1 cm}
 \InsertPlotNRang
  {3.5}
  {#1} {#2} {#3} {#4} {\PlotNumberCa} {#5}%
 \InsertPlotNRang
  {3.5}
  {#1} {#2} {#3} {#4} {\PlotNumberCb} {#5}%
 \InsertPlotNRang
  {3.5}
  {#1} {#2} {#3} {#4} {\PlotNumberCc} {#5}%
 \InsertPlotNRang
  {3.5}
  {#1} {#2} {#3} {#4} {\PlotNumberCd} {#5}%
}
\newcommand{\InsertFigureNRangAnnual} [5] {
\begin{figure} [t!]
\begin{center}
 \InsertPlotdRdQ
  {4.5}
  {#1} {#2} {#3}%
 \\ \vspace{0.5 cm}
 \InsertSubfigureNRangAnnual {#1} {NR}  {#2} {#3} {#4}%
 \\ \vspace{0.5 cm}
 \InsertSubfigureNRangAnnual {#1} {Q}   {#2} {#3} {#4}%
 \\ \vspace{0.5 cm}
 \InsertSubfigureNRangAnnual {#1} {QoN} {#2} {#3} {#4}%
\end{center}
\caption{
 #5
}
\label{fig:#1_ang-\Target-\WIMPMass-\vzero#2#3-\ShortFrame-\EnergyWindow-\EventNumber#4}
\end{figure}
}
\begin{document}
\thispagestyle{empty}
\begin{flushright}
 December 2026
\end{flushright}
\begin{center}
{\Large\bf
 Simulations of
 the Angular Recoil--Energy Distribution of     \\
 WIMP--Scattered Target Nuclei for              \\
 Directional Dark Matter Detection Experiments: \\ \vspace{0.2 cm}
 Mixed with Solar Neutrino Induced
 \boldmath\CEnuNS\ Events}                      \\
\vspace*{0.7 cm}
 {\sc Kwang-Chang Lai}$^{\ddagger}$
 and
 {\sc Chung-Lin Shan}$^{\S}$                          \\~\\
\vspace{0.5 cm}
 ${}^{\ddagger}$%
 {\small\it
  Center for General Education,
  Chang Gung University                               \\ \vspace{0.05 cm}
  Kwei-Shan, Taoyuan, 333323, Taiwan, R.O.C.}         \\ \vspace{0.5  cm}
 {\it E-mail:}
 {\tt kcl@mail.cgu.edu.tw}                            \\ \vspace{1.5  cm}
 ${}^{\S}$%
 {\small\it
  Preparatory Office of
  the Supporting Center for
  Taiwan Independent Researchers                       \\ \vspace{0.05 cm}
  P.O.BOX 21 National Yang Ming Chiao Tung University,
  Hsinchu City 300093, Taiwan, R.O.C.}                 \\ \vspace{0.5  cm}
 {\it E-mail:}
 {\tt clshan@tir.tw}
\end{center}
\vspace{2 cm}
\begin{abstract}

 In this paper,
 as the first job in the second stage of
 our study on developing
 data analysis procedures
 for using 3-dimensional information
 offered by directional direct Dark Matter (DM) detection experiments
 in the future,
 we extend
 our double--Monte Carlo scattering--by--scattering simulation of
 the 3-D elastic WIMP--nucleus scattering process
 to include
 a non--negligible amount of
 coherent elastic neutrino--nucleus scattering (\CEnuNS) events
 induced by Solar $\rmB$ neutrinos.
 We investigate
 the mixed angular distributions of
 the nuclear recoil flux
 and energy of
 target nuclei
 scattered by incident Galactic halo WIMPs
 and Solar $\rmB$ neutrinos.
 Our simulations show that,
 firstly,
 for the considered light masses of
 incident Galactic halo WIMPs
 between 2 and 20 GeV
 as well as
 for incident Solar $\rmB$ neutrinos,
 the angular distributions of
 the nuclear recoil flux
 depend primarily on
 the mixing ratio of \CEnuNS\ events
 and have at most very weak
 WIMP--mass and target dependence.
 Secondly,
 by comparing
 the average nuclear recoil energy of
 all recorded scattering events
 in our dataset
 and
 the observed angular distributions of
 the nuclear recoil flux/energy
 with simulations,
 one could narrow down
 a most likely range of the WIMP mass
 and estimate
 the \CEnuNS\ mixing ratio.

\end{abstract}
\clearpage
 \tableofcontents
 \addtocontents{toc}{}
 \clearpage
\section{Introduction}
 \subsubsection*{Direct Dark Matter (DM) detection}

 Weakly Interacting Massive Particles (WIMPs)
 arising in several extensions of
 the Standard Model of particle physics
 are one of the most favorite candidates
 for cosmological Dark Matter (DM).
 In the last four decades,
 a large number of experiments has been built
 and is being planned
 to search for different WIMP candidates
 by
 direct detection of
 (elastic) WIMP--nucleus scattering
 observed
 in ultra--low background detectors
 at deep underground laboratories.
 These would be
 the most reliable experimental strategy
 for identifying Galactic DM/WIMP particles
 and determining their astrophysical and particle properties
  \cite{SUSYDM96,
        Schumann19,
        Baudis20,
        Cooley21,
        Cirelli24,
        Baudis25,
        Ghaith26, Kahlhoefer26b}.

 Since
 the transferred momenta
 from incident Galactic halo WIMPs
 are so low that
 the associated wavelengths
 are comparable to or larger than
 the size of the nucleus,
 the scattering amplitudes from individual nucleons add coherently.
 This coherent elastic WIMP--nucleus scattering
 enlarges significantly the cross section,
 approximately proportional to
 the square of the atomic mass number of
 the target nucleus.

 While
 most direct DM/WIMP detection experiments
 measure only recoil energies,
 the directional direct detection experiments
 proposed more than one decade ago
 are aimed to provide
 additional 3-dimensional information
 (recoil tracks and/or head--tail senses)
 of WIMP--nucleus scattering events
 \cite{Ahlen09, Mayet16, Vahsen21}.
 As sketched
 in Figs.~\ref{fig:directional-1293-summer},
 the original idea of
 directional direct DM detection
 was motivated by
 two kinds of
 possible diurnal modulation of WIMP scattering signals
 cause by the rotation of the Earth
 to observe.
 The first one is
 the diurnal modulation of
 the incident direction (flux) of halo WIMPs,
 the so--called directionality of
 the WIMP wind.
 The second one is
 that of the number (rate) of WIMP scattering events
 caused by the Earth's shielding of the WIMP flux.
 Directional DM detection experiments
 were aimed
 to identify positive daily--modulated anisotropic
 WIMP signals
 and discriminate them
 from theoretically (approximately) isotropic
 astronomical and/or atmospheric background events.

 Over the past two decades,
 great progresses in detector mass and purity,
 background shielding and rejection
 as well as
 energy threshold and signal readout
 have
 led to more and more stringent constraints
 on the WIMP--nucleon scattering cross sections,
 corresponding to
 a much lowered scattering event rate
 \cite{ZBo24, Aalbers24d, Aprile25a}.
 Combined with ``null results''
 from direct detection experiments so far,
 this
 however means
 a requirement of
 a very long observation period
 with ton--scale detector materials
 for accumulating a few (tens of) WIMP scattering events
 to achieve an identification of
 the expected diurnal modulation.
 Considering
 the orbital motion of the Earth around the Sun,
 a very long observation period
 would cause a cancel--out of
 the directional information of
 nuclear recoil events
 observed in the same daily shifts.

\InsertSKPPlotD [6.5]
 {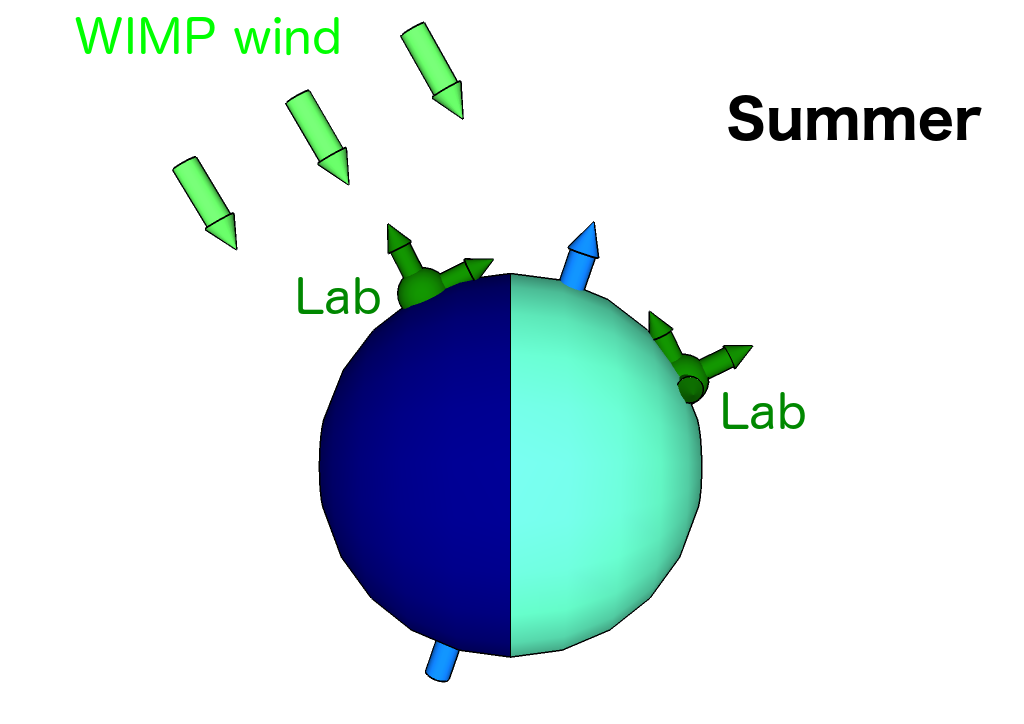}
 {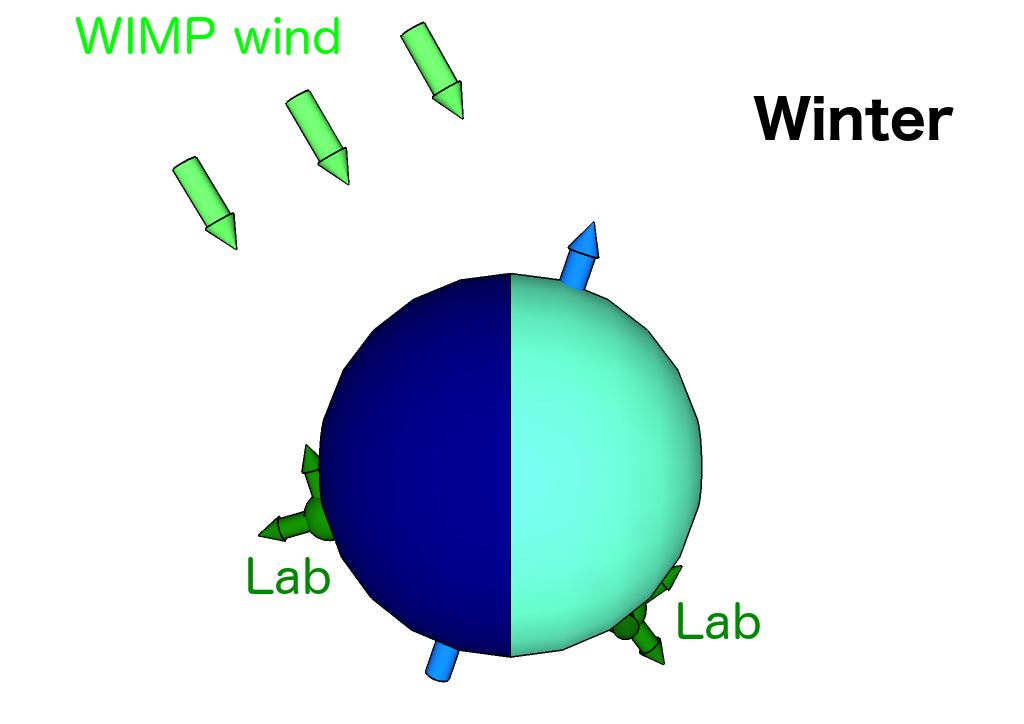}
 {Directionality}
 {Flux shielding}
 {directional-1293-summer}
 {The original idea of
  directional direct DM detection:
  (a)
  the diurnal modulation of
  the incident direction (flux) of halo WIMPs,
  the so--called directionality of
  the (light--green) WIMP wind,
  for a laboratory located in the Northern Hemisphere
  (in Summer);
  (b)
  except for the directionality of the WIMP wind,
  the number (rate) of WIMP scattering events
  observed at a laboratory located in the Southern Hemisphere
  (in Winter)
  could also have the diurnal modulation
  caused by the Earth's shielding of the WIMP flux.
  The darkened/lightened (left/right--hand) spheres
  indicate that
  the laboratory of interest is in the night/day.%
  }
 \subsubsection*{\boldmath
                 Coherent elastic neutrino--nucleus scattering (\CEnuNS)}

 On the other hand,
 a half--century ago,
 D.~Z.~Freedman proposed the possibility of
 elastic scattering of
 low--energy neutrinos
 off atomic nuclei
 via the neutral electroweak current
 \cite{Freedman74, Drukier84}.
 The estimated recoil energy
 would be maximal a few tens of keV
 and down to the sub--keV range.
 Similar to WIMP--nucleus scattering,
 the transferred momenta
 from incident neutrinos
 are so low that
 the scattering amplitudes from individual nucleons add coherently.
 This coherent elastic neutrino--nucleus scattering (\CEnuNS)
 enlarges significantly the cross section,
 approximately proportional to
 the square of the neutron number of
 the target nucleus.

 As a result of
 the similarity of the interaction mechanisms
 and the overlap of
 the theoretically predicted recoil energy range,
 when the exclusion limits
 in the WIMP mass versus WIMP--nucleon cross section planes
 decrease continuously and strongly
 \cite{ZBo24, Aalbers24d, Aprile25a},
 \CEnuNS\ events
 would become unignorable background
 for direct DM/WIMP detection experiments
 \cite{Guetlein10,
       Billard13b, Gaspert21}.
 In particular,
 as discussed in the literature
 \cite{Billard13b,
       OHare15b}
 and shown in Ref.~\cite{3D-CEnuNS},
 once the WIMP mass is below ${\cal O}(10~{\rm GeV})$,
 the \CEnuNS\ spectrum
 could almost perfectly mimic
 the theoretically predicted WIMP scattering spectrum.
 The predicted limits/areas
 with such light WIMP masses
 in the mass versus cross section planes
 are called the neutrino floor or the neutrino fog
 \cite{OHare16, Papoulias18, OHare20, OHare21,
       AristizabalSierra21, Bloch24}.

 Among various neutrino sources,
 Solar neutrinos play a dominant role.
 In particular,
 neutrinos produced in the $\beta$--decay of $\rmB$ nuclei
 in the Solar core
 possess the highest energies
 among Solar neutrino components.
 Firstly,
 except for
 the $\rmB$ and hep neutrinos,
 the incident energy of most types of Solar neutrinos
 are less than 2 MeV
 \cite{3D-CEnuNS}.
 Hence,
 the maximal transferrable recoil energy of
 target nuclei as light as $\rmF$
 is less than 0.35 keV
 \cite{3D-CEnuNS}.
 For heavy target nuclei like $\rmI$,
 the maximal recoil energy
 can even be as low as only 0.05 keV
 \cite{3D-CEnuNS}.
 Secondly,
 the ratio between
 the maximal fluxes of
 the two most energetic Solar ($\rmB$ and hep) neutrinos
 is $\sim 10^3$
 \cite{3D-CEnuNS}.
 This means that,
 as long as
 we consider
 only a few tens to hundreds of
 \CEnuNS\ events,
 it should be safe to only take into account
 the Solar $\rmB$ neutrinos.

 \subsubsection*{\boldmath
                 Discrimination of WIMP signals from \CEnuNS\ backgrounds}
\InsertSKPPlotS [8.25]
 {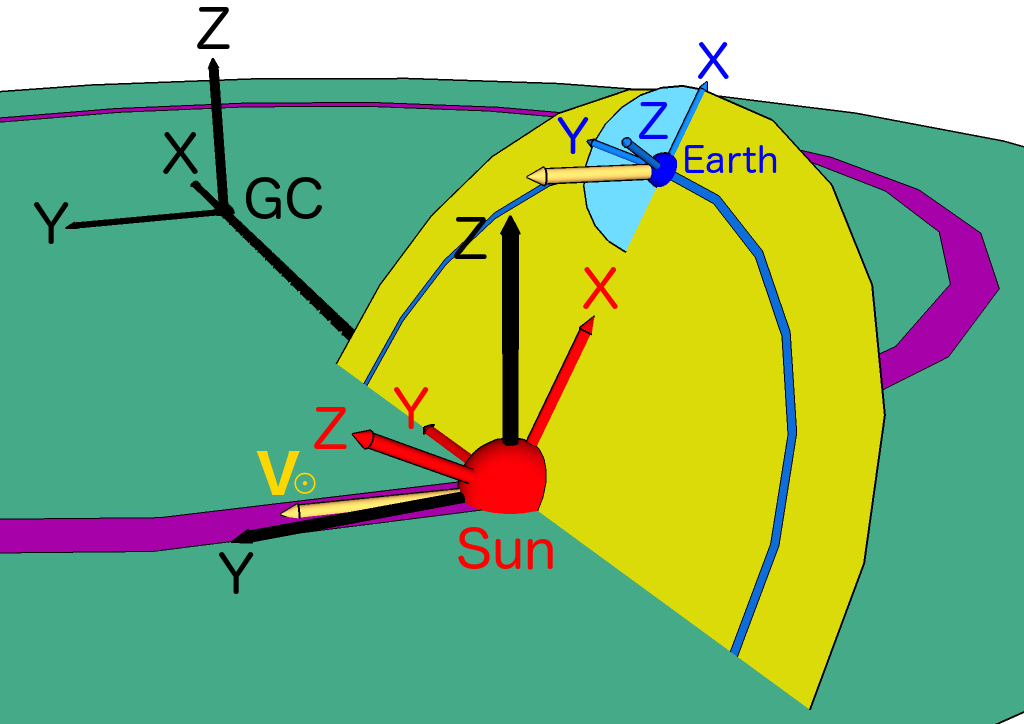}
 {The definitions of
  and the relative orientations between
  the (black) Galactic,
  the (red) Ecliptic,
  and the (blue) Equatorial coordinate systems
  (on the date of the vernal equinox).
  While
  the magenta circular band
  indicates an approximate path of
  the orbital motion of the Solar system
  in the Galaxy
  and
  the blue circular band
  the Earth's orbit around the Sun,
  the additional (golden) arrows
  indicate
  the direction of the movement of the Solar system
  around the Galactic center,
  which towards the Cygnus constellation.
  }

 As sketched
 in Fig.~\ref{fig:v_Sun_Eq-S-G-rotated},
 due to
 the orbital motion of
 the Solar system
 through the Galactic halo,
 the incident flux of
 halo DM/WIMPs
 is considered to be peaked around
 the direction opposite to
 the Solar Galactic movement,
 namely,
 the direction approximately
 from the Cygnus constellation to the Solar center,
 while
 Solar neutrinos come directly
 from the Solar center to the Earth's center.
 Hence,
 directional--sensitive direct DM detection
 could be a promising experimental strategy
 for not only detecting but also discriminating
 signals induced by
 halo WIMPs and Solar neutrinos
 from each other
 \cite{OHare15b, OHare20}.

 In our earlier works
 \cite{DMDDD-NR, 3D-CEnuNS},
 we studied
 the 3-dimensional distributions of
 the nuclear recoil flux and energy of
 halo--WIMP and Solar--$\rmB$--neutrino induced scattering events
 in directional direct DM detectors
 with different target nuclei
 and in different observation periods.
 In this paper,
 we investigate
 mixed datasets of comparable amounts of scattering events
 induced by halo WIMPs
 (with different assumed masses)
 and Solar $\rmB$ neutrinos.
 Instead of
 the integral expressions for
 the differential event rates for
 WIMP-- and neutrino--nucleus scattering
 used in many previous works
 explored by other authors
 \cite{Gondolo02, Alenazi07,
       Reynoso-Cordova26},
 \cite{Billard10d},
 \cite{SKLee12,
       Alves12,
       Mohlabeng15},
 \cite{OHare14, Kavanagh15,
       Kavanagh16, OHare17},
 \cite{Strigari09a,
       Billard13b, Ruppin14,
       OHare15b,
       OHare16, OHare20,
       Abdullah20,
       Lisotti24, AristizabalSierra24,
       Shekar25,
       OHare26},
 we simulate
 the elastic WIMP/neutrino--nucleus scattering processes
 in a microscopic scattering--by--scattering approach
 based on classical elastic two--body collision
 \cite{DMDDD-3D-WIMP-N, DMDDD-NR,
       3D-CEnuNS}.
 This would
 not only
 be easily extended to superpose scattering events
 induced by (different) particles
 incoming from different directions in different times,
 but also
 reproduce the physical mechanism
 more realistically.

 The remainder of this paper is organized as follows.
 In Sec.~2,
 we describe
 the overall workflows of
 our double--Monte Carlo (MC)
 scattering--by--scattering simulation processes of
 3-dimensional
 elastic WIMP-- and neutrino--nucleus scattering,
 respectively.
 Then,
 in Sec.~3,
 we review
 the (first) MC generations of
 the 3-D velocity of
 Galactic halo WIMPs
 and
 the 3-D energy (momentum) of
 Solar $\rmB$ neutrinos,
 respectively.
 In Sec.~4,
 we discuss
 the recoil kinematics,
 the validation criteria,
 and
 the (second) MC generations of
 3-D
 elastic WIMP/neutrino--nucleus scattering events,
 respectively.
 Numerical simulation results
 will be presented in Sec.~5.
 We summarize our observations
 in Sec.~6.
 The definitions of
 all celestial coordinate systems
 used in our simulation package
 and
 the transformation matrices
 between these coordinate systems
 will be given in Appendix.

 \renewcommand{\arraystretch}{1.25}
\section{Simulation workflow}
\label{sec:workflow}

 In Secs.~2 to 4,
 we provide
 all information
 needed in
 our simulation and data analysis procedure
 presented in this paper.

\subsection{Main simulation workflow}
\label{subsec:workflow}
\begin{figure} [t!]
\begin{center}
 \includegraphics [width = 15.5 cm] {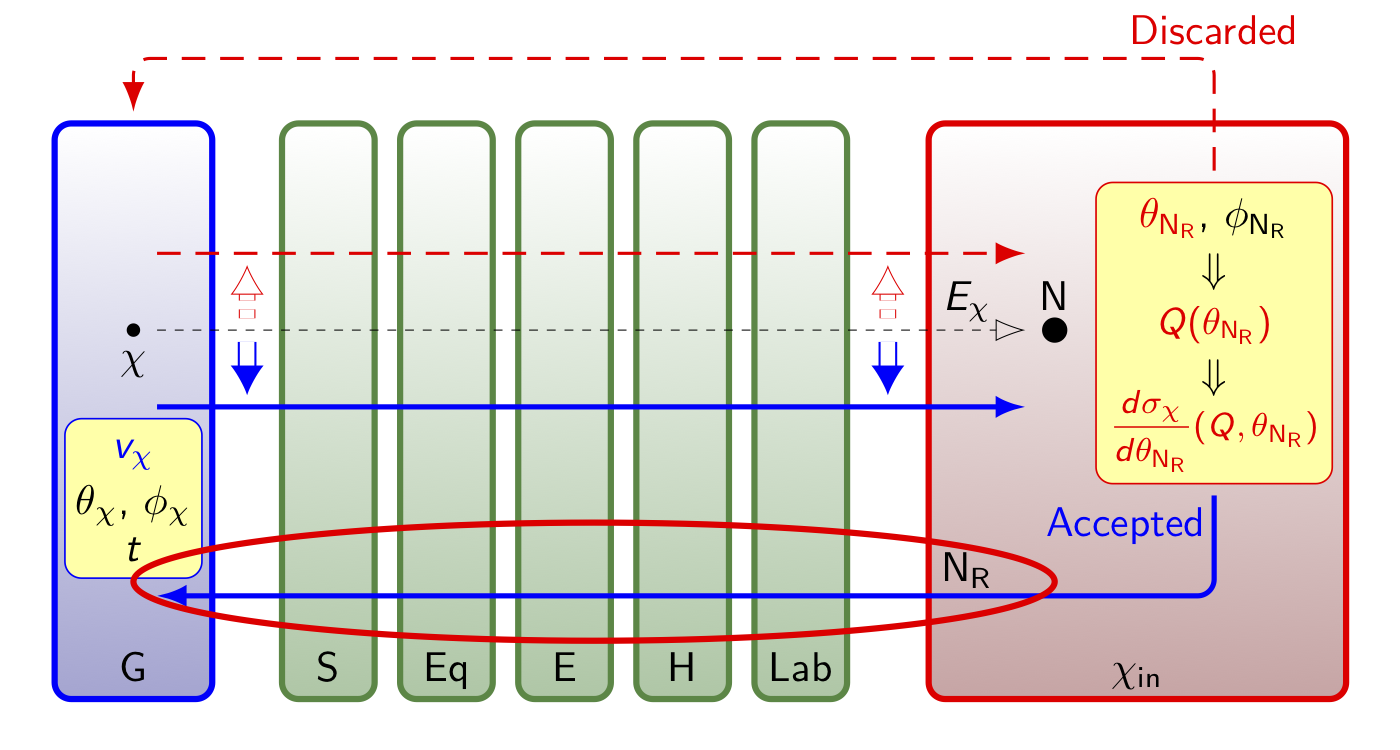}
\end{center}
\caption{
 The main workflow of
 our double--Monte Carlo
 scattering--by--scattering simulation
 and data analysis procedure of
 3-D elastic WIMP--nucleus scattering events
 \cite{DMDDD-3D-WIMP-N}.
 See the text
 for detailed descriptions.
}
\label{fig:workflow}
\end{figure}

 In this subsection,
 we describe
 the main workflow of
 the double--Monte Carlo
 scattering--by--scattering simulation
 and data analysis procedure of
 3-D elastic WIMP--nucleus scattering
 sketched in Fig.~\ref{fig:workflow}
 in detail:

\begin{enumerate}
\item
 The 3-D velocity information on
 incident halo WIMPs
 (the magnitude and the direction
  as well as
  the incoming/scattering time)
 is MC generated
 according to
 a specified model of the Dark Matter halo
 in the Galactic coordinate system
 (the blue subframe),
 which will be described
 in Sec.~\ref{subsec:chi_N-G}.
\item
 The generated 3-D WIMP velocities
 will be transformed through
 the laboratory--independent
 (Ecliptic,
  Equatorial,
  and Earth)
 coordinate systems
 as well as
 the laboratory--dependent
 (horizontal
  and laboratory)
 coordinate systems
 (the green subframes,
  see Appendix \ref{sec:XYZ}
  and Ref.~\cite{DMDDD-N})
 and
 in the end into
 the incoming--WIMP ($\chiin$)
 coordinate system
 (the red subframe,
  see Sec.~\ref{subsec:XYZ_chi}).
\item
 In the incoming--WIMP coordinate system,
 the 3-D elastic WIMP--nucleus scattering process
 will also be MC simulated
 by generating
 an equivalent recoil angle $\thetaNRchi$
 and an orientation of the scattering plane $\phiNRchi$
 (see Sec.~\ref{subsec:theta_phi_NR_chi}).
 They define the recoil direction of
 the scattered target nucleus
 and the former,
 combined with the transformed WIMP incident velocity,
 will then be used for estimating
 the transferred recoil energy to
 the scattered target nucleus,
 $Q (\thetaNRchi)$,
 and
 to validate
 the differential WIMP--nucleus scattering cross section
 with respect to
 the equivalent recoil angle $\thetaNRchi$,
 $d \sigma_{\chi {\rm N}} / d \thetaNRchi$,
 in our event validation criterion
 (\ref{eqn:f_NR_thetaNRchi}).
\item
 The MC generated equivalent recoil angle $\thetaNRchi$
 and orientation of the scattering plane $\phiNRchi$ of
 the accepted recoil events
 will be transformed (back)
 through all celestial coordinate systems
 (indicated by the lower solid blue arrow).
 All these 3-D recoil information on
 the scattered target nucleus
 accompanied with
 the corresponding recoil energy
 as well as
 that of the scattering WIMP
 in different coordinate systems
 (the upper solid blue arrow)
 will be recorded
 for further analyses
 \cite{DMDDD-NR, DMDDD-fv_eff}.
\item
 For the invalid cases,
 in which
 the estimated recoil energies
 are either out of the experimental measurable energy window
 or suppressed by the validation criterion,
 $d \sigma_{\chi {\rm N}} / d \thetaNRchi$,
 the generated 3-D information
 on the incident WIMP
 (the lower dashed red arrow)
 (and that on the scattered nucleus)
 will be discarded
 and the generation/validation process of
 one WIMP scattering event
 will be restarted from the Galactic coordinate system
 (the upper dashed red arrow).
\end{enumerate}
\subsection[Modified simulation workflow for \CEnuNS\ events]
           {\boldmath
            Modified simulation workflow for \CEnuNS\ events}
\label{subsec:workflow-CEnuNS}
\begin{figure} [t!]
\begin{center}
 \includegraphics [width = 15.5 cm] {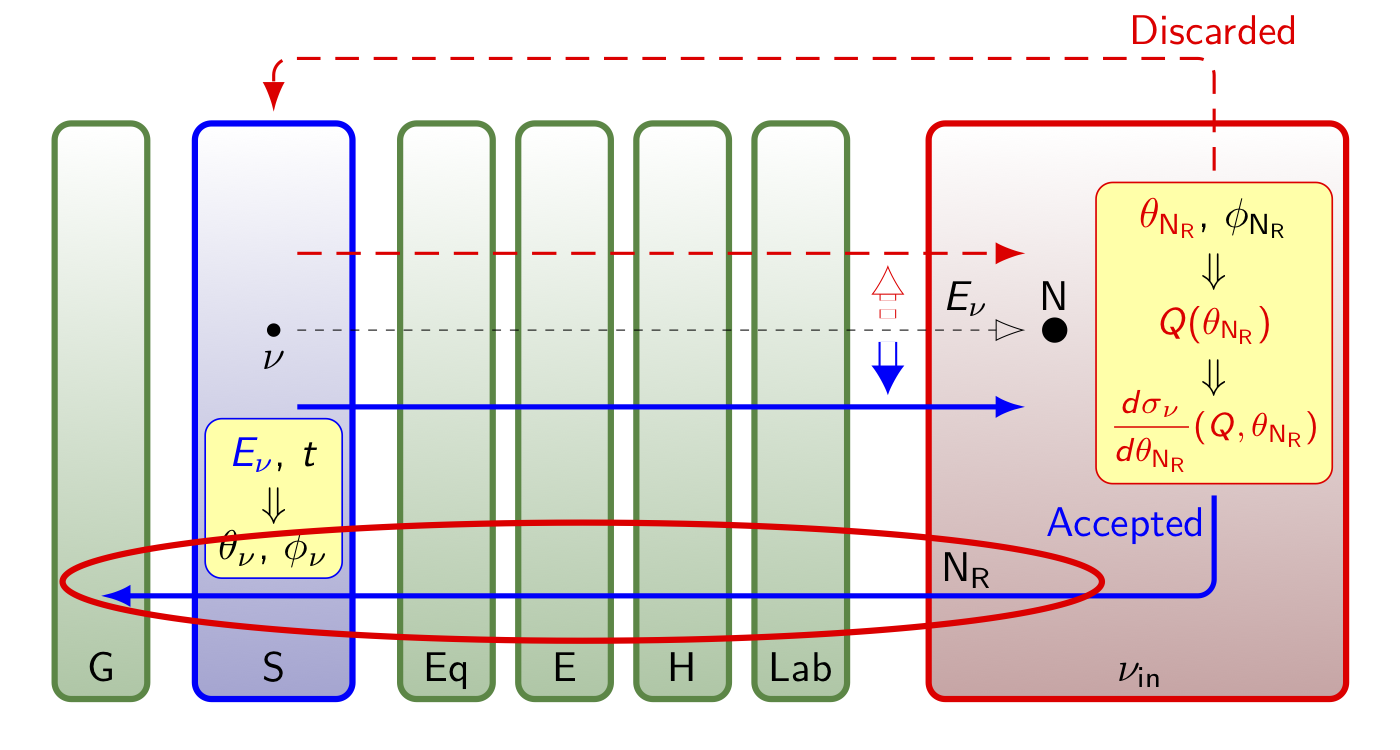}
\end{center}
\caption{
 The supplementary workflow of
 our double--MC simulation and data analysis of
 3-D \CEnuNS\ events
 \cite{3D-CEnuNS}.
 See the text
 for descriptions.
}
\label{fig:workflow-CEnuNS}
\end{figure}

 As sketched in Fig.~\ref{fig:workflow-CEnuNS},
 the supplementary workflow of
 the double--Monte Carlo simulation and data analysis procedure of
 3-D coherent elastic neutrino--nucleus scattering
 has been modified as
\begin{enumerate}
\item
 The 3-D information on
 incident Solar $\rmB$ neutrinos
 (the energy,
  the incoming/scattering time
  and thus the moving direction)
 is MC generated
 according to
 the theoretically estimated energy spectrum
 \cite{Solarnuspectrum}
 in the Ecliptic coordinate system,
 which will be described
 in Sec.~\ref{subsec:nu_N-S}.
\item
 The generated 3-D neutrino energy
 will be transformed through
 all celestial coordinate systems
 and into
 the incoming--neutrino ($\nuin$) coordinate system.
\item
 In the incoming--neutrino coordinate system,
 the 3-D \CEnuNS\ process
 will also be MC simulated
 by generating
 an equivalent recoil angle $\thetaNRnu$
 and an orientation of the scattering plane $\phiNRnu$
 (see Sec.~\ref{subsec:theta_phi_NR_nu}).
 The former,
 combined with the neutrino incident energy $\Enu$,
 will then be used for estimating
 the transferred recoil energy to
 the scattered target nucleus,
 $Q \~ (\Enu, \eta = \pi / 2 - \thetaNRnu)$,
 and
 to validate
 the differential \CEnuNS\ cross section
 with respect to
 the equivalent recoil angle $\thetaNRnu$,
 $d \sigmanuNSM / d \thetaNRnu$,
 in our event validation criterion (\ref{eqn:f_NR_thetaNRnu}).
\item
 The MC generated equivalent recoil angle $\thetaNRnu$
 and orientation of the scattering plane $\phiNRnu$ of
 the accepted recoil events
 will be transformed (back)
 through all celestial coordinate systems.
 All these 3-D recoil information on
 the scattered target nucleus
 accompanied with
 the corresponding recoil energy
 as well as
 that of the scattering Solar $\rmB$ neutrino
 in different coordinate systems
 will be recorded
 for further analyses
 \cite{3D-CEnuNS}.
\item
 For the invalid cases,
 in which
 the estimated recoil energies
 are either out of the experimental measurable energy window
 or suppressed by the validation criterion,
 $d \sigmanuNSM / d \thetaNRnu$,
 the generated 3-D information
 on the incident Solar $\rmB$ neutrino
 (and that on the scattered nucleus)
 will be discarded
 and the generation/validation process of
 one \CEnuNS\ event
 will be restarted from the Ecliptic coordinate system.
\end{enumerate}
\section{\boldmath
         MC generations of
         incident Galactic halo WIMPs and Solar $\rmB$ neutrinos}
\label{sec:N_gen}

 In this section,
 we review
 the Monte Carlo generations of
 the 3-D WIMP velocity
 and the Solar $\rmB$ neutrino energy
 in the Galactic and Ecliptic coordinate systems,
 respectively.

\subsection{MC generation of
            Galactic halo WIMPs
            in the Galactic coordinate system}
\label{subsec:chi_N-G}

 In this subsection,
 we review briefly
 the MC generation of
 the 3-D velocity of
 incident Galactic halo WIMPs
 (the magnitude
  and the direction)
 in the Galactic coordinate system.

\subsubsection*{Radial distribution of the 3-D WIMP velocity}
\label{subsubsec:chi_N_v-G}

 For generating
 the radial component (magnitude) of
 the 3-D velocity of
 incident halo WIMPs
 in the Galactic coordinate system,
 we consider
 in this paper
 the simple Maxwellian velocity distribution
 truncated at the Galactic escape velocity
 \cite{SUSYDM96}:
\beqn
     f_{\chi, {\rm G, r}} (\vchiG)
 \=  f_{1, \Gau}          (\vchiG)
     \non\\
 \=  \bbrac{  \afrac{\sqrt{\pi}}{4} \erf\afrac{\vesc}{v_0}
            - \afrac{\vesc}{2 v_0}  e^{-\vesc^2 / v_0^2}   }^{-1}
     \afrac{\vchiG^2}{v_0^3}
     e^{-\vchiG^2 / v_0^2}
\~,
\label{eqn:f1v_Gau_vesc}
\eeqn
 for $\vchiG \le \vesc$,
 and
 $  f_{\chi, {\rm G, r}} \abrac{\vchiG > \vesc}
  = 0$.
 Here
 $v_0$
 is the Solar orbital speed around the Galactic center
 and $\vesc$
 is the escape velocity from our Galaxy
 at the position of the Solar system%
\footnote{
 In our simulations
 presented in this paper,
 we set $v_0 = 220$ km/s
 and $\vesc = 550$ km/s,
 respectively.
}.
\subsubsection*{Angular distribution of the 3-D WIMP velocity}
\label{subsubsec:chi_N_ang-G}

 Since
 the simplest model of the Galactic Dark Matter halo
 is assumed to be isothermal, spherical and isotropic,
 the angular distribution (direction) of
 the 3-D velocity of
 incident halo WIMPs
 in the Galactic coordinate system
 has been considered to be isotropic
 and thus
 the velocity directions
 (i.e.,
  the elevation $\thetachiG$
  and the azimuthal angle $\phichiG$,
  respectively)
 are generated with constant probabilities:
\cheqna
\beq
     f_{\chi, {\rm G}, \theta} (\thetachiG)
  =  1
\~,
     ~~~~ ~~~~ ~~ 
     \thetachiG \in [-\pi / 2,~\pi / 2]
\~,
\label{eqn:f1v_theta_G}
\eeq
 and
\cheqnb
\beq
     f_{\chi, {\rm G}, \phi}   (\phichiG)
  =  1
\~,
     ~~~~ ~~~~ \:\: 
     \phichiG \in (-\pi,~\pi]
\~.
\label{eqn:f1v_phi_G}
\eeq
\cheqn
\subsection[MC generation of
            Solar $\rmB$ neutrinos
            in the Ecliptic coordinate system]
           {\boldmath
            MC generation of
            Solar $\rmB$ neutrinos
            in the Ecliptic coordinate system}
\label{subsec:nu_N-S}

 In this subsection,
 we describe
 the MC generation of
 the 3-D information of
 incident Solar $\rmB$ neutrinos
 (the energy,
  the incoming/scattering time
  and thus the incident direction)
 in the Ecliptic coordinate system.

\subsubsection*{\boldmath
                Spectrum of incident Solar $\rmB$ neutrinos}
\label{subsubsec:nu_N_E}
\label{subsubsec:dPhidE}

 For generating
 the energy of
 incident Solar $\rmB$ neutrinos
 in the Ecliptic coordinate system,
 we use the public numerical data of
 the theoretically estimated energy spectrum
 provided on the {\it ``Software and Data for Solar Neutrino Research''} website
 \cite{Solarnuspectrum}.

\subsubsection*{\boldmath
                Angular distribution of incident Solar $\rmB$ neutrinos}
\label{subsubsec:nu_N_ang-S}

 Since
 the distance between the Sun and the Earth
 ($1.496 \times 10^8$ km
  \cite{RPP24AP})
 is much larger than
 the Solar equatorial radius
 ($6.957 \times 10^5$ km
  \cite{RPP24AP}),
 in our simulations
 presented in this paper,
 we assumed that
 all Solar neutrinos
 move from the Solar center to the Earth's center,
 namely,
 in the Ecliptic plane.
 This means that,
 in the Ecliptic coordinate system,
 the elevation of incident Solar $\rmB$ neutrinos
 is set to be zero
\beq
     \thetanuS
  =  0
\~.
\label{eqn:thetanuS}
\eeq
 Meanwhile,
 given an incoming/scattering time $t$,
 one can determine
 the azimuthal angle of incident Solar $\rmB$ neutrinos
 by%
\footnote{
 In our simulation package,
 firstly,
 the primary direction (the $\xS$--axis) of
 the Ecliptic coordinate system
 is the direction
 pointing from the Solar center to the Earth's center
 at 12 o'clock midnight (the end) of
 the date of
 the 79th day (the March 20th).
 Secondly,
 the Earth's orbit around the Sun
 is assumed to be perfectly circular
 in the Ecliptic plane
 and the orbital speed
 is thus a constant.
}
\beq
     \phinuS
  =  2 \pi \afrac{t - 79.0}{365.0}
\~.
\label{eqn:phinuS}
\eeq
 \def \nuSource     {B8}
 \def \ShortFrame   {G}
 \def \EventNumber  {05000}
\begin{figure} [t!]
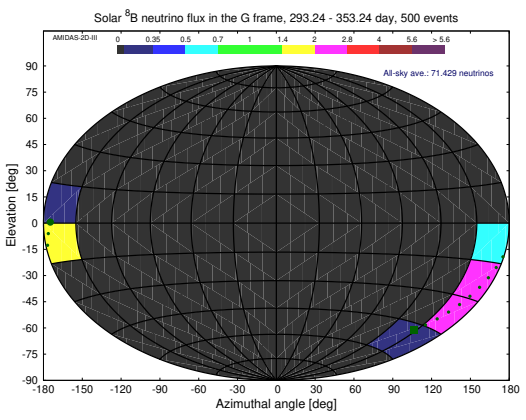

\begin{center}
 \InsertSubfigureNangAnnual
  {nu_N}
  {-\nuSource}
  {}
\end{center}
\caption{
 The angular distributions of
 incident Solar ($\rmB$) neutrinos
 in the Galactic coordinate system.
 One entire year
 and four advanced 60-day seasons
 (see Table \ref{tab:period_year})
 has been considered.
 500 total events on average
 (Poisson--distributed)
 in one experiment
 have been generated
 and binned into 12 $\times$ 12 bins
 for the elevation and the azimuthal angle,
 respectively.
 The dark--green square and the (pink) disk
 indicate the starting and the end points of
 the direction pointing
 from the Solar center to the Earth's center
 in each observation period.
 The horizontal color bar on the top of each plot
 indicates
 the mean value of the recorded event number
 (averaged over all simulated experiments)
 in each angular bin
 in unit of the all--sky average value
 (500 events/30 or 7 non--empty bins
  $=$ 16.67 or 71.43 events/bin
  here).
 See the text for further details.
}
\label{fig:nu_N_ang-B8-G-05000}
\end{figure}
 \def \LabName      {SNOLAB}
 \def \LabLocation  {(46.47$^{\circ}$N, 81.19$^{\circ}$W)}

 In Figs.~\ref{fig:nu_N_ang-B8-G-05000},
 we show
 the angular distributions of
 incident Solar ($\rmB$) neutrinos
 in the Galactic coordinate system.
 500 total events on average
 (Poisson--distributed)
 in one experiment
 in one entire year
 and four advanced 60-day seasons
 (see Table \ref{tab:period_year})
 have been generated
 and binned into 12 $\times$ 12 bins
 for the elevation and the azimuthal angle,
 respectively.
 5,000 experiments have been simulated.
 The dark--green square and the (pink) disk
 indicate the starting and the end points of
 the direction pointing
 from the Solar center to the Earth's center
 in each observation period
 (see also Fig.~\ref{fig:E-Eq-S}).
 The horizontal color bar on the top of each plot
 indicates
 the mean value of the recorded event number
 (averaged over all simulated experiments)
 in each angular bin
 in unit of the all--sky average value
 (500 events/30 or 7 non--empty bins
  $=$ 16.67 or 71.43 events/bin
  here).

\subsection{Incoming/scattering time
            of 3-D elastic WIMP/neutrino--nucleus scattering events}
\label{subsec:N_t-G/S}

 Since,
 in the Galactic/Ecliptic points of view,
 WIMP-- and neutrino--nucleus scattering events
 should be observed randomly and constantly,
 in our simulations,
 we considered a constant probability
 for generating the
 UTC (Coordinated Universal Time)
 incoming/scattering time of
 the recorded WIMP/neutrino scattering signals:
\beq
     f_{t} (t)
  =  1
\~,
     ~~~~ ~~~~ ~~ 
     t \in [t_{\rm start},~t_{\rm end}]
\~.
\label{eqn:f1v_t_G}
\eeq
\subsubsection*{Four advanced seasons}
\label{subsubsec:N_t-G/S-annual}
\begin{table} [t!]
\begin{center}
\renewcommand{\arraystretch}{1.5}
\begin{tabular}{|| c || c | c ||}
\hline
\hline
 \makebox[5 cm][c]{Option}             &
 \makebox[5 cm][c]{Central date (day)} &
 \makebox[5 cm][c]{Period       (day)} \\
\hline
\hline
 One entire year
 & ---    & \PeriodAa\ \\
\hline
 \multirow{4}{*}{Four advanced seasons}
 &  49.49 & \PeriodCa\ \\
 & 140.74 & \PeriodCb\ \\
 & 231.99 & \PeriodCc\ \\
 & 323.24 & \PeriodCd\ \\
\hline
\hline
\end{tabular}
\end{center}
\caption{
 Two options
 for the observation periods
 in a 365-day year
 considered
 in our simulations
 for demonstrating
 the annual modulations of
 the angular distributions of
 the recoil flux and energy of
 the scattered target nuclei.
}
\label{tab:period_year}
\end{table}

 As listed in Table \ref{tab:period_year},
 except for
 one entire year,
 for demonstrating
 the annual modulations of
 the angular distributions of
 the recoil flux and energy of
 the target nuclei
 scattered by both of
 Galactic halo WIMPs and
 Solar $\rmB$ neutrinos,
 we have considered
 four advanced seasons
 with the central dates on
 the February 19th     (49.49 day),
 the May 21st          (140.74 day),
 the August 20th       (231.99 day),
 and the November 20th (323.24 day),
 respectively.
 This is because
 the relative velocity of the Earth
 to the Galactic Dark Matter halo
 should be the maximum (minimum),
 when its orbital velocity is (anti--)parallel to
 the projection of the direction of the Solar movement
 on the Ecliptic plane
 around the 21st of May
 (the 20th of November)
 \cite{DMDDD-N}.
 In the four--season option,
 we considered
 a 60-day observation period.

\section{\boldmath
         MC generations of 3-D
         elastic WIMP/neutrino--nucleus scattering events}
\label{sec:3D-WIMP-N}
\label{sec:3D-CEnuNS}

 In this section,
 we first define
 the incoming--WIMP/neutrino coordinate systems
 as well as
 the orientation of the scattering plane
 and the (equivalent) recoil angles.
 Then
 we review
 the recoil kinematics
 and
 the expressions for
 the angular distributions of
 the nuclear recoil flux and energy of
 3-D elastic WIMP/neutrino--nucleus scattering events
 as well as
 the validation criteria of
 the MC generation of
 the 3-D recoil information
 (the recoil energy
  and the moving direction)
 of the scattered target nucleus.

\subsection{Definition of the incoming--WIMP coordinate system}
\label{subsec:XYZ_chi}
\label{subsec:XYZ_nu}
\InsertSKPPlotS [8.25]
 {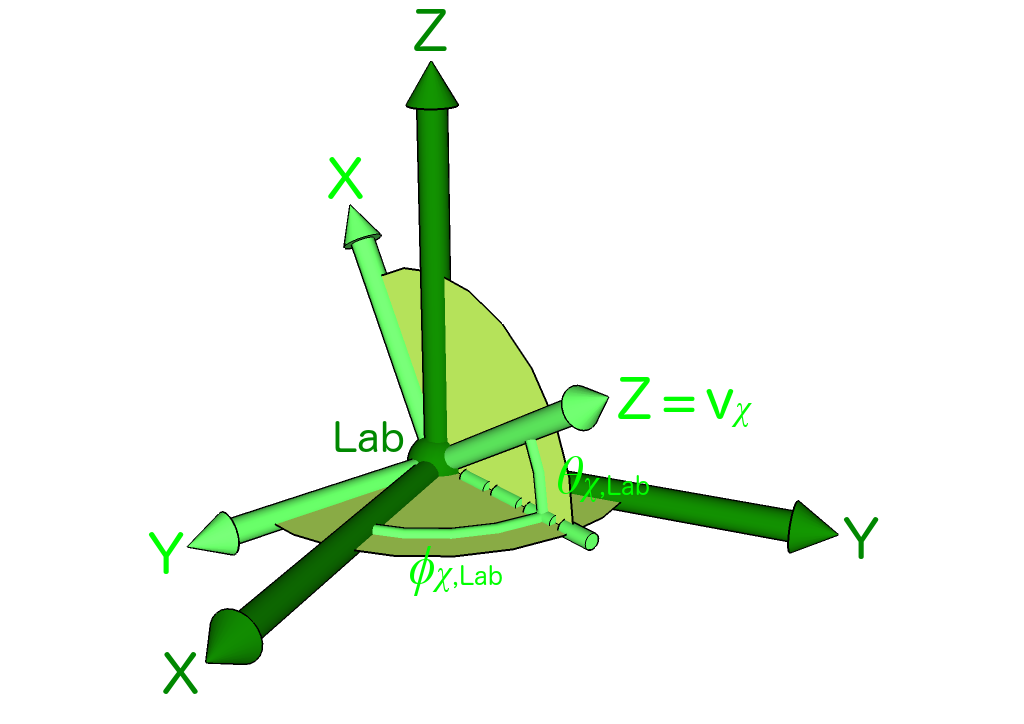}
 {The definition of
  the (light--green) incoming--WIMP coordinate system
  in the (dark--green) laboratory coordinate system.
  The $\zchi$--axis
  is defined as usual as
  the direction of the incident velocity of
  the incoming WIMP of interest
  $\bfvchi$.
  $\thetachiLab$
  and
  $\phichiLab$
  indicate
  the elevation and the azimuthal angle of
  $\bfvchi$
  measured in the laboratory coordinate system,
  respectively.
  The $\xchi$--axis
  is perpendicular to
  the $\zchi$--axis
  and lies in the $\zLab$--$\zchi$ plane.
  Then
  the $\ychi$--axis
  is defined
  by the right--handed convention.
  }

 In Fig.~\ref{fig:chi-Lab},
 we sketch
 the definition of
 the (light--green) incoming--WIMP coordinate system
 in the (dark--green) laboratory coordinate system%
\footnote{
 The incoming--neutrino coordinate system
 can be defined analogously
 \cite{3D-CEnuNS}.
}.
 The $\zchi$--axis
 is defined as usual as
 the direction of the incident velocity of
 the incoming WIMP of interest
 $\bfvchi$.%
\footnote{
 This is conventionally called
 the laboratory (Lab) reference frame,
 which has however been used
 for defining the coordinate system
 fixed to our laboratory/detector of interest
 in our simulation package.
}
 $\thetachiLab$
 and
 $\phichiLab$
 indicate
 the elevation and the azimuthal angle of
 $\bfvchi$
 measured in the laboratory coordinate system,
 respectively.
 The $\xchi$--axis
 is perpendicular to
 the $\zchi$--axis
 and lies in the $\zLab$--$\zchi$ plane.
 Then
 the $\ychi$--axis
 is defined
 by the right--handed convention.
 Note that,
 firstly,
 the $\ychi$--axis
 lies always in the $\xLab$--$\yLab$ plane,
 since
 it is by definition
 perpendicular to the $\xchi$--$\zLab$--$\zchi$ plane.
 Secondly,
 the center of the incoming--WIMP coordinate system
 is at the position of
 the scattered target nucleus
 before scattering
 (see also Fig.~\ref{fig:NR-chi-Lab}).

 Note also that,
 in our MC simulation of
 3-D elastic WIMP--nucleus scattering events,
 the incoming velocity of
 halo WIMPs
 in the Equatorial
 and
 the laboratory
 (i.e.,
  the $\zchi$--axis)
 coordinate systems
 are not fixed
 as from the direction of the Cygnus constellation
 to the Solar center.

\subsection{Generation of
            WIMP--scattered
            nuclear recoil events}
\label{subsec:theta_phi_NR_chi}

 In this subsection,
 we focus first on
 the simulation of
 the 3-D elastic WIMP--nucleus scattering process.

\subsubsection*{A 3-D elastic WIMP--nucleus scattering event}
\label{subsubsec:3D-WIMP-N}
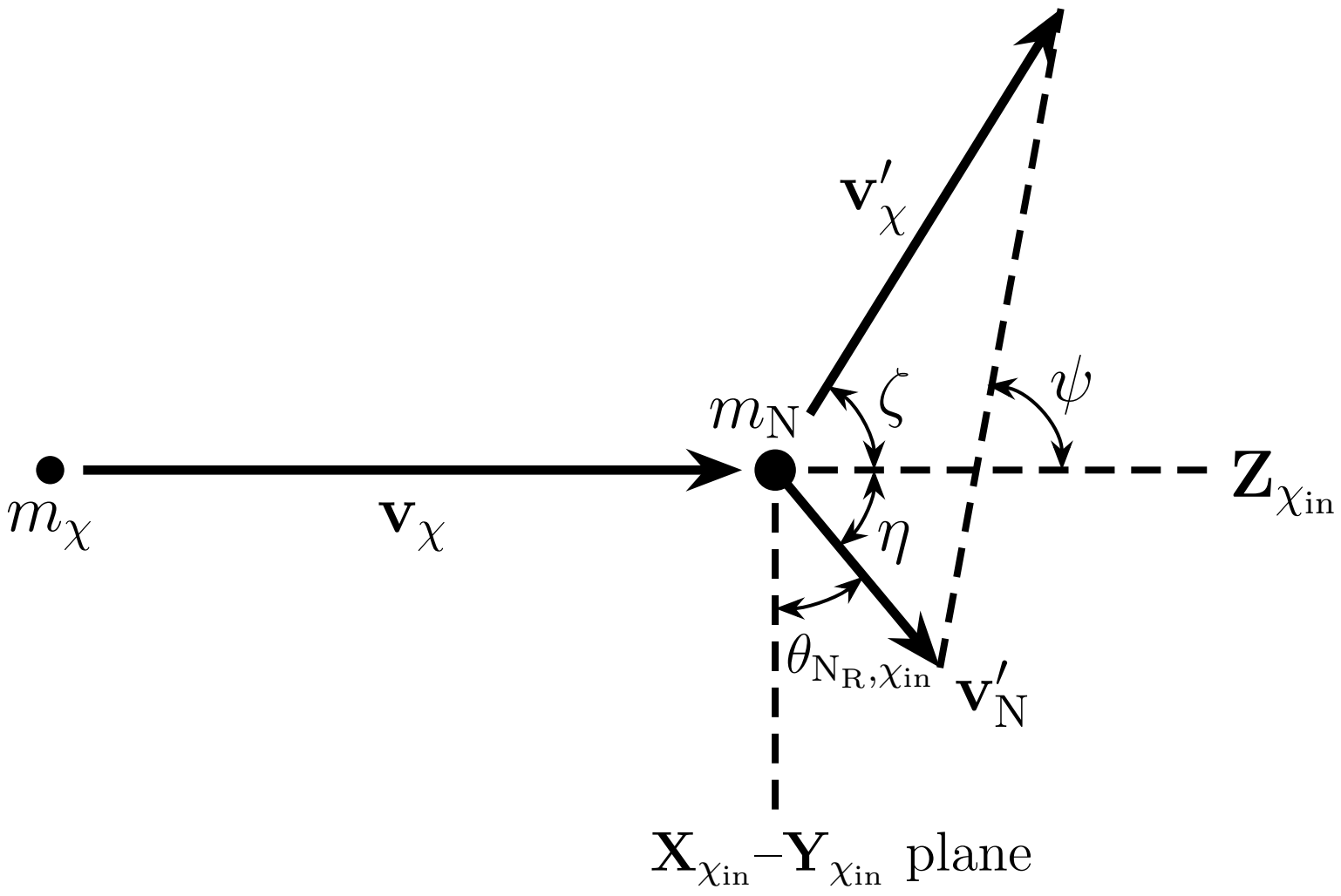
\begin{figure} [t!]
\begin{center}
\begin{tikzpicture}
      [vector/.style = {-Stealth,
                        line width = 2 pt},
       dashed/.style = {dash pattern = on 0.225 cm off 0.125 cm,
                        line width = 1.5 pt},
       angle/.style  = {Stealth-Stealth, line width = 0.75 pt}]
 \draw [very thick, color = white]
       (0, 0) rectangle (13   ,  8.5 );
%
%
 \draw [fill]      (  1.5  , 4    ) circle [radius = 0.1 ]
                  +(  0    ,-0.1  ) [below] node {\large $\mchi$};
 \draw [vector]    (  1.75 , 4    ) -- (  6.75 , 4    );
 \node [below]  at (  4.25 , 3.9  ) {\large $\bfvchi$};
%
%
 \draw [fill]      (  7    , 4    ) circle [radius = 0.15]
                  +(- 0.15 , 0.1  ) [above] node {\large $\mN$};
%
%
 \draw [vector]    (  7    , 4    ) +( 0.263, 0.425) -- +( 2.167, 3.5  );
 \node [below]  at (  7.75 , 6.5  ) {\large $\bfvchi'$};
 \draw [angle]     (  7.75 , 4    ) arc [radius = 0.75 , start angle =   0, end angle =  58.237];
 \node          at (  7.9  , 4.55 ) {\large $\zeta$};
%
%
 \draw [vector]    (  7    , 4    )                  -- +( 1.25 ,-1.5  );
 \node [below]  at (  8.65 , 2.7  ) {\large ${\bf v}_{\rm N}'$};
 \draw [angle]     (  7.75 , 4    ) arc [radius = 0.75 , start angle =   0, end angle = -50.194];
 \node          at (  7.9  , 3.45 ) {\large $\eta$};
%
%
 \draw [dashed]    (  7.25 , 4    ) -- +( 3.025, 0    );
 \node [right]  at ( 10.3  , 3.9  ) {\large $\zchi$};
%
 \draw [dashed]    (  7    , 3.75 ) -- +( 0    ,-2.325);
 \node [below]  at (  7.5  , 1.4  ) {\normalsize $\xchi$--$\ychi$ plane};
 \draw [angle]     (  7    , 2.95 ) arc [radius = 1.05, start angle = -90, end angle = -50.194];
 \node          at (  7.65 , 2.55 ) {\normalsize $\thetaNRchi$};
%
%
%
 \draw [dashed]    (  7    , 4    ) +( 1.25 ,-1.5  ) -- +( 2.167, 3.5  );
 \draw [angle]     (  9.175, 4    ) arc [radius = 0.65, start angle =   0, end angle =  82.683];
 \node          at (  9.25 , 4.65 ) {\large $\psi$};
\end{tikzpicture}
\end{center}
\caption{
 The relation between
 the scattering angle of
 the outgoing WIMP
 $\zeta$,
 the recoil angle of
 the scattered target nucleus
 $\eta$,
 and
 the elevation of
 the recoil direction of
 the target nucleus
 (the equivalent recoil angle)
 $\thetaNRchi$
 in the incoming--WIMP coordinate system,
 in which
 the $\zchi$--axis is defined as
 the direction of
 the incoming velocity of
 the incident WIMP of interest
 $\bfvchi$.
 Here
 $\psi$
 is the scattering angle of
 the outgoing WIMP
 in the center--of--momentum (CM) reference frame.
}
\label{fig:chi-N}
\end{figure}

 In Fig.~\ref{fig:chi-N},
 we sketch
 the relation between
 the scattering angle of
 the outgoing WIMP
 $\zeta$,
 the recoil angle of
 the scattered target nucleus
 $\eta$,
 and
 the elevation of
 the recoil direction of
 the target nucleus
 (the equivalent recoil angle)
 $\thetaNRchi$
 in the incoming--WIMP coordinate system,
 in which
 the $\zchi$--axis is defined as
 the direction of
 the incoming velocity of
 the incident WIMP of interest
 $\bfvchi$.

 And,
 in Fig.~\ref{fig:NR-chi-Lab},
 we sketch
 the process of
 one single 3-D elastic WIMP--nucleus scattering event:
 $\chi_{\rm in/out}$ indicate
 the incoming and the outgoing directions of
 the scattering WIMP,
 respectively.
 While
 $\zeta$ indicates
 the scattering angle of
 the outgoing WIMP $\chi_{\rm out}$
 (measured from the $\zchi$--axis),
 $\eta$ is
 the recoil angle of
 the scattered target nucleus $\rm N_R$.

 According to
 our definition of
 the incoming--WIMP coordinate system,
 the orientation of
 the ($\bfvchi'$--$\zchi$--${\bf v}_{\rm N}'$ scattering plane of
 this single scattering event
 can be specified by
 the azimuthal angle of
 the recoil direction of
 the scattered target nucleus,
 $\phiNRchi$,
 which
 should be azimuthal symmetric
 around the $\zchi$--axis
 and is thus
 generated with a constant probability
 in our simulation package:
\beq
     f_{{\rm N_R}, \chiin, \phi} (\phiNRchi)
  =  1
\~,
     ~~~~ ~~~~ ~~ 
     \phiNRchi \in (-\pi,~\pi]
\~.
\label{eqn:f_NR_phiNRchi}
\eeq
 Meanwhile,
 Figs.~\ref{fig:chi-N}
 and \ref{fig:NR-chi-Lab} show also that
 the elevation of
 the recoil direction of
 the scattered target nucleus,
 $\thetaNRchi$,
 is namely the complementary angle of
 the recoil angle
 $\eta$:
\beq
      \thetaNRchi
  =   \frac{\pi}{2} - \eta
\~.
\label{eqn:thetaNRchi_eta}
\label{eqn:thetaNRchi_psiCM}
\eeq
 Hence,
 in our simulation package,
 we use
\beq
      \thetaNRchi
 \in  [0,~\pi / 2]
\~,
\label{eqn:thetaNRchi_range}
\eeq
 as the equivalent recoil angle.
 In contrast to
 the constant generating probability
 $f_{{\rm N_R}, \chiin, \phi} (\phiNRchi)$,
 the generating probability distribution of
 the equivalent recoil angle
 $\thetaNRchi$
 is more complicated and crucial,
 which
 we discuss below.

\subsubsection*{WIMP--induced nuclear recoil energy}
\label{subsubsec:QQ:thetaNRchi}
\InsertSKPPlotS [8.25]
 {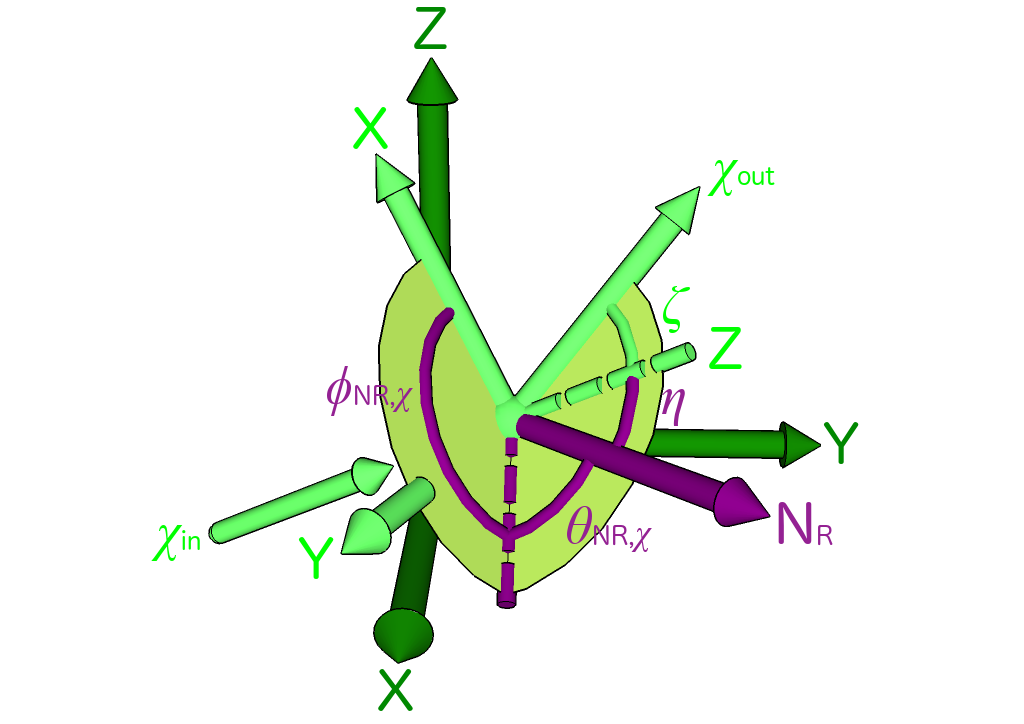}
 {A 3-D elastic WIMP--nucleus scattering event
  in the (light--green) incoming--WIMP
  and the (dark--green) laboratory coordinate systems.
  $\zeta$ and $\eta$ are
  the scattering angle of
  the outgoing WIMP $\chi_{\rm out}$
  and
  the recoil angle of
  the scattered target nucleus $\rm N_R$
  measured in the incoming--WIMP coordinate system of
  this single scattering event,
  respectively.
  The azimuthal angle of
  the recoil direction of
  $\rm N_R$
  in this incoming--WIMP coordinate system,
  $\phiNRchi$,
  indicates the orientation of the scattering plane,
  whereas
  the elevation of
  the recoil direction of $\rm N_R$,
  $\thetaNRchi$,
  is namely the complementary angle of
  the recoil angle
  $\eta$.
  }

 For one WIMP event
 generated in the Galactic coordinate system
 and transformed step by step
 into the laboratory coordinate system
 with the velocity of
 $\bfvchi (\vchiLab, \thetachiLab, \phichiLab)$,
 the kinetic energy
 can be given by
\beq
     \Echi
  =  \frac{1}{2} \mchi |\bfvchi|^2
  =  \frac{1}{2} \mchi    \vchiLab^2
\~.
\label{eqn:Echi}
\eeq
 Then
 the recoil energy of
 the scattered target nucleus
 in the incoming--WIMP coordinate system
 can be estimated by
 the recoil angle $\eta$
 as
\beqn
     Q (\Echi, \eta)
 \=  \bbrac{\frac{4 \mchi \mN}{(\mchi + \mN)^2} \~ \cos^2(\eta)}
     \Echi
  =  \bbrac{\afrac{2 \mrN^2}{\mN} \vchiLab^2}
     \cos^2(\eta)
\~,
\label{eqn:QQ:Echi_eta}
\eeqn
 where
\beq
         \mrN
 \equiv  \frac{\mchi \mN}{\mchi + \mN}
\~,
\label{eqn:mrN}
\eeq
 is the reduced mass of
 the WIMP mass $\mchi$
 and that of the target nucleus $\mN$.
 From Eq.~(\ref{eqn:QQ:Echi_eta}),
 one can get that
\cheqna
\beqn
     \Dd{Q (\Echi, \eta)}{\eta}
 \=- \bbrac{\afrac{2 \mrN^2}{\mN} \vchiLab^2}
     \sin(2 \eta)
\~,
\label{eqn:dQQ_Echi_deta}
\eeqn
 and
\cheqnb
\beqn
     \Dd{Q (\Echi, \eta)}{\Omega_{\eta}}
 \propto
      \frac{1}{\sin(\eta)} \cdot \Dd{Q (\Echi, \eta)}{\eta}
 \=- \bbrac{\afrac{4 \mrN^2}{\mN} \vchiLab^2}
     \cos(\eta)
\~.
\label{eqn:dQQ_Echi_dOmega_eta}
\eeqn
\cheqn
 The minus signs
 appearing in Eqs.~(\ref{eqn:dQQ_Echi_deta})
 and (\ref{eqn:dQQ_Echi_dOmega_eta})
 (as well as
  in Eqs.~(\ref{eqn:dQQ_Enu_deta})
  and (\ref{eqn:dQQ_Enu_dOmega_eta})
  below)
 indicate that
 the recoil energy $Q (\Echi, \eta)$ ($Q (\Enu, \eta)$)
 decreases,
 while the recoil angle $\eta$ increases
 from 0 to $\pi / 2$
 (the equivalent recoil angle $\thetaNRchi$ ($\thetaNRnu$) decreases
  from $\pi / 2$ to 0).

\subsubsection*{Differential cross section of
                elastic WIMP--nucleus scattering}
\label{subsubsec:dsigmachiN_dQQ}

 The general expression for
 the differential elastic WIMP--nucleus scattering cross section
 can generally be given by
 the absolute value of the momentum transfer
 from the incident WIMP
 to the scattered target nucleus,
\beq
     q
  =  \sqrt{2 \mN Q}
\~,
\label{eqn:qq}
\eeq
 as
 \cite{SUSYDM96}
\beqn
     d\sigma_{\chi {\rm N}}
 \=  \frac{1}{\vchiLab^2}
     \afrac{1}{4 \mrN^2}
     \bbigg{  \sigma_{\chi {\rm N}}^{\rm SI} \FSIQ
            + \sigma_{\chi {\rm N}}^{\rm SD} \FSDQ  } \~
     dq^2
\~.
\label{eqn:dsigma_dqq^2}
\eeqn
 Here
 $\sigma_{\chi {\rm N}}^{\rm (SI, SD)}$ are
 the spin--independent/dependent (SI/SD) total cross sections
 ignoring the nuclear form factor suppressions
 and
 $F_{\rm (SI, SD)} (Q)$ indicate
 the elastic nuclear form factors
 corresponding to the SI/SD WIMP interactions,
 normalized to $F_{\rm (SI, SD)} (0) = 1$,
 respectively.
 Thus
 we have
 \cite{SUSYDM96}
\beq
     \Dd{\sigma_{\chi {\rm N}}}{Q}
  =  \frac{1}{\vchiLab^2}
     \afrac{\mN}{2 \mrN^2}
     \bbigg{  \sigma_{\chi {\rm N}}^{\rm SI} \FSIQ
            + \sigma_{\chi {\rm N}}^{\rm SD} \FSDQ  }
\~.
\label{eqn:dsigma_dQQ}
\eeq
\subsubsection*{WIMP--nucleus cross sections}
\label{subsubsec:sigma_SI/SD}

 For the SI scalar WIMP--nucleus interaction,
 the WIMP--nucleus cross section
 can be expressed as
 \cite{SUSYDM96}
\beqn
     \sigma_{\chi {\rm N}}^{\rm SI}
 \=  \afrac{4}{\pi} \mrN^2 \bBig{(A - Z) \frmn + Z \frmp}^2
 \simeq
     A^2 \afrac{\mrN}{\mrp}^2 \sigmapSI
\~.
\label{eqn:sigma0SI}
\eeqn
 Here
 $\mrp$ is
 the reduced mass of
 the WIMP mass
 and the proton mass $m_{\rm p}$,
 $A$ is
 the atomic mass number,
 $Z$ is
 the atomic/proton number of
 the target nucleus,
 $A - Z = N$ is then
 the neutron number,
 $f_{\rm (n, p)}$ are
 the effective scalar couplings of WIMPs
 on neutrons
 and on protons,
 respectively,
 the theoretical prediction
 that
 the scalar couplings
 on neutrons
 and on protons
 are approximately equal:
\(
         \frmn
 \simeq  \frmp
\),
 has been adopted,
 the tiny mass difference
 between a neutron
 and a proton
 has been neglected,
 and
\beq
     \sigmapSI
  =  \afrac{4}{\pi} \mrp^2 |\frmp|^2
\~,
\label{eqn:sigmapSI}
\eeq
 is the SI scalar WIMP--nucleon cross section.
 Meanwhile,
 the SD axial--vector WIMP--nucleus cross section
 in Eq.(\ref{eqn:dsigma_dthetaNRchi})
 can be expressed as
 \cite{SUSYDM96}
\beqn
     \sigma_{\chi {\rm N}}^{\rm SD}
 \=  \afrac{32}{\pi} G_F^2 \~ \mrN^2
     \afrac{J + 1}{J} \bBig{\Srmn \armn + \Srmp \armp}^2
     \non\\
 \=  \frac{4}{3} \afrac{J + 1}{J} \afrac{\mrN}{\mrp}^2
     \bbrac{\Srmn \afrac{\armn}{\armp} + \Srmp}^2
     \sigmapSD
\~.
\label{eqn:sigma0SD}
\eeqn
 Here
 $G_F$ is
 the Fermi constant,
 $J$ is
 the total spin of the target nucleus,
 $\expv{S_{\rm (n, p)}}$ are
 the expectation values of
 the neutron and proton group spins,
 respectively
 (see Table \ref{tab:Sp/n}),
 $a_{\rm (n, p)}$ are
 the effective axial--vector WIMP couplings
 on neutrons
 and on protons,
 respectively,
 and
 the SD WIMP cross section
 on neutrons
 and on protons
 can be given as
\beq
     \sigma_{\chi {\rm (n, p)}}^{\rm SD}
  =  \afrac{24}{\pi} G_F^2 \~ m_{\rm r, (n, p)}^2 |a_{\rm (n, p)}|^2
\~,
\label{eqn:sigmap/nSD}
\eeq
 respectively%
\footnote{
 In our simulations
 presented in this paper,
 the SI WIMP--nucleon cross section
 has been fixed as $\sigmapSI = 10^{-12}~{\rm pb} = 1~{\rm yb}$,
 then
 the SD WIMP--neutron/proton couplings
 have been tuned as $\armn = 1.4 \times 10^{-4}$
 and $\armp = 2 \times 10^{-4}$,
 respectively.
}.
\begin{table}[t!]
\small
\begin{center}
\renewcommand{\arraystretch}{1.85}
\begin{tabular}{|| c   c   c   c   c   c ||}
\hline
\hline
 \makebox[2  cm][c]{Isotope}        &
 \makebox[1.5cm][c]{$Z$}            & \makebox[1.5cm][c]{$J$}     &
 \makebox[2.5cm][c]{$\Srmp$}        & \makebox[2.5cm][c]{$\Srmn$} &
 \makebox[4.5cm][c]{Natural abundance (\%)} \\
\hline
\hline
 $\rmXA{F}{19}$   &  9 & 1/2 &                    0.441   &  \hspace{-1.8ex}$-$0.109   &
 100      \\
\hline
 $\rmXA{Cl}{35}$  & 17 & 3/2 &  \hspace{-1.8ex}$-$0.059   &  \hspace{-1.8ex}$-$0.011   &
  75.78   \\
\hline
 $\rmXA{Ge}{73}$  & 32 & 9/2 &                    0.030   &                    0.378   &
   7.73  \\
\hline
 $\rmXA{I}{127}$  & 53 & 5/2 &                    0.309   &                    0.075   &
 100     \\
\hline
 $\rmXA{Xe}{129}$ & 54 & 1/2 &                    0.028   &                    0.359   &
  26.44  \\
\hline
 $\rmXA{W}{183}$  & 74 & 1/2 &                    0       &  \hspace{-1.8ex}$-$0.031   &
  14.31  \\
\hline
\hline
\end{tabular}
\end{center}
\caption{
 List of
 the commonly adopted group spin values of
 the nuclei
 used in (directional) direct DM/WIMP detection experiments
 \cite{Ressell97,
       Bednyakov04a,
       Giuliani05,
       WebElements}.
}
\label{tab:Sp/n}
\end{table}
\subsubsection*{Validation of 3-D elastic WIMP--nucleus scattering events}
\label{subsubsec:dsigma_dthetaNRchi}

 Combining Eq.~(\ref{eqn:dsigma_dQQ})
 with modified Eq.~(\ref{eqn:dQQ_Echi_deta}),
 the differential elastic WIMP--nucleus scattering cross section
 with respect to
 the equivalente recoil angle $\thetaNRchi$
 can generally be given by
 \cite{DMDDD-3D-WIMP-N}
\beqn
     \Dd{\sigma_{\chi {\rm N}}}{\thetaNRchi}
 \=  \bbigg{  \sigma_{\chi {\rm N}}^{\rm SI} \FSIQ
            + \sigma_{\chi {\rm N}}^{\rm SD} \FSDQ  }
     \sin(2 \thetaNRchi)
\~.
\label{eqn:dsigma_dthetaNRchi}
\eeqn
 Multiplying
 the recoil energy $Q$
 given in Eq.~(\ref{eqn:QQ:Echi_eta}),
 we obtain
 the angular distribution of
 the nuclear recoil energy
 as
\beqn
     Q \aDd{\sigma_{\chi {\rm N}}}{\thetaNRchi}
 \eqnpropto
     \bbigg{  \sigma_{\chi {\rm N}}^{\rm SI} \FSIQ
            + \sigma_{\chi {\rm N}}^{\rm SD} \FSDQ  }
     \sin^3(\thetaNRchi) \cos(\thetaNRchi)
\~.
\label{eqn:Q-dsigma_deta}
\label{eqn:Q-dsigma_dtheta}
\eeqn
 It is easy to solve
 the upper bound of
 the equivalent recoil angles
 for the maximal recoil flux
 and the maximal recoil energy
 as
 \cite{DMDDD-NR}
\beq
     \thetaNRchi
  =  45^{\circ}
\~,
     ~~~~ ~~~~ ~~        
     {\rm and}
     ~~~~ ~~~~ ~~~~ ~~~~ 
     \thetaNRchi
  =  60^{\circ}
\~,
\label{eqn:dsigma_dthetaNRchi:thetaNRchi}
\label{eqn:Q-dsigma_dthetaNRchi:thetaNRchi}
\eeq
 respectively.
 Note that,
 due to
 the nuclear form factor suppressions,
 the equivalent recoil angles
 for the maximal recoil flux
 and energy
 depends strongly on
 the mass of
 Galactic WIMPs
 and that of
 the target nucleus,
 thus
 could be much smaller than
 the values given here
 \cite{DMDDD-NR}.

 Finally,
 taking into account
 the proportionality of the WIMP flux
 to the incident velocity,
 the generating probability distribution of
 the equivalent recoil angle
 $\thetaNRchi$,
 which is proportional to
 the scattering event rate of
 incident halo WIMPs
 with an incoming velocity $\vchiLab$
 off target nuclei
 going into equivalent recoil angles
 between $\thetaNRchi \pm d\thetaNRchi / 2$
 with recoil energies between $Q \pm dQ / 2$,
 can generally be given by
 \cite{DMDDD-3D-WIMP-N}
\beqn
     f_{{\rm N_R}, \chiin, \theta} (\thetaNRchi)
 \=  \afrac{\vchiLab}{v_{\chi, {\rm cutoff}}}
     \aDd{\sigma_{\chi {\rm N}}}{\thetaNRchi}
     \non\\
 \=  \afrac{\vchiLab}{v_{\chi, {\rm cutoff}}}
     \bbigg{  \sigma_{\chi {\rm N}}^{\rm SI} \FSIQ
            + \sigma_{\chi {\rm N}}^{\rm SD} \FSDQ  }
     \sin(2 \thetaNRchi)
\~,
\label{eqn:f_NR_thetaNRchi}
\eeqn
 where
 $v_{\chi, {\rm cutoff}} \simeq 800$ km/s is
 a cut--off velocity of
 incident halo WIMPs
 in the Equatorial/laboratory coordinate systems.
 Remind that
 the recoil energy $Q$
 is a function of
 the equivalent recoil angle $\thetaNRchi$.

\subsection{Generation of
            neutrino--scattered
            nuclear recoil events}
\label{subsec:theta_phi_NR_nu}

 In this subsection,
 we turn to
 the simulation of
 the 3-D coherent elastic neutrino--nucleus scattering process.

\subsubsection*{\boldmath
                A 3-D \CEnuNS\ event}
\label{subsubsec:3D-CEnuNS}

 Analogous to
 elastic WIMP--nucleus scattering events,
 in the incoming--neutrino coordinate system,
 in which
 the $\znu$--axis is defined as
 the direction of
 the incoming momentum of
 the incident neutrino of interest
 $\bfpnu$,
 the orientation of
 the scattering plane of
 one \CEnuNS\ event
 can be specified by
 the azimuthal angle of
 the recoil direction of
 the scattered target nucleus,
 $\phiNRnu$,
 which
 should be azimuthal symmetric
 around the $\znu$--axis
 and is thus
 generated with a constant probability
 in our simulation package:
\beq
     f_{{\rm N_R}, \nuin, \phi} (\phiNRnu)
  =  1
\~,
     ~~~~ ~~~~ ~~ 
     \phiNRnu \in (-\pi,~\pi]
\~.
\label{eqn:f_NR_phiNRnu}
\eeq
 And,
 for
 the equivalent recoil angle $\thetaNRnu$,
 we have
\beq
      \thetaNRnu
  =   \frac{\pi}{2} - \eta
 \in  [0,~\pi / 2]
\~.
\label{eqn:thetaNRnu_range}
\eeq
 Below
 we discuss
 its generating probability distribution.

\subsubsection*{Neutrino--induced nuclear recoil energy}
\label{subsubsec:QQ:thetaNRnu}

 The nuclear recoil energy
 induced by \CEnuNS\
 can be given exactly by
 the recoil angle
 in the incoming--neutrino coordinate system
 as
 \cite{Abdullah20}
\beqn
     Q (\Enu, \eta)
 \=  \frac{2 \mN \Enu^2 \cceta}{(\mN + \Enu)^2 - \Enu^2 \cceta}
     \non\\
 \eqnapprox
     2 \mN \afrac{\Enu}{\mN + \Enu}^2 \cceta
     \non\\
 \eqnapprox
     \afrac{2 \Enu^2}{\mN} \cceta
\~.
\label{eqn:QQ:Enu_eta}
\eeqn
 This gives,
 for a given neutrino incident energy $\Enu$,
 the maximal transferable recoil energy
 \cite{Drukier84,
       Strigari09a,
       Guetlein10,
       Harnik12,
       Billard13b}:
\beqn
     \Qmax (\Enu)
  =  Q (\Enu, \eta = 0)
 \=  \frac{2 \Enu^2}{\mN + 2 \Enu}
 \approx
     \frac{2 \Enu^2}{\mN}
\~,
\label{eqn:Qmax_Enu}
\eeqn
 as well as
\cheqna
\beqn
     \Dd{Q (\Enu, \eta)}{\eta}
 \=- \frac{(2 \mN + Q)^2}{2 \mN}
     \afrac{\Enu}{\mN + \Enu}^2 \sdeta
     \non\\
 \eqnapprox
   - 2 \mN
     \afrac{\Enu}{\mN + \Enu}^2 \sdeta
     \non\\
 \eqnapprox
   - \afrac{2 \Enu^2}{\mN} \sdeta
\~,
\label{eqn:dQQ_Enu_deta}
\eeqn
 and
\cheqnb
\beqn
     \Dd{Q (\Enu, \eta)}{\Omega_{\eta}}
 \propto
      \frac{1}{\seta} \cdot \Dd{Q (\Enu, \eta)}{\eta}
 \=- \frac{(2 \mN + Q)^2}{\mN}
     \afrac{\Enu}{\mN + \Enu}^2 \ceta
     \non\\
 \eqnapprox
   - 4 \mN
     \afrac{\Enu}{\mN + \Enu}^2 \ceta
     \non\\
 \eqnapprox
   - \afrac{4 \Enu^2}{\mN} \ceta
\~.
\label{eqn:dQQ_Enu_dOmega_eta}
\eeqn
\cheqn
\subsubsection*{\boldmath
                Differential \CEnuNS\ cross section}
\label{subsubsec:dsigmanuN_dQQ}

 The general expression for
 the differential
 coherent elastic neutrino--nucleus scattering cross section
 in the Standard Model (SM)
 has been given by
 \cite{Strigari09a,
       Guetlein10,
       Ruppin14,
       Papoulias18, Abdullah20,
       Barbeau21}
\beqn
     \Dd{\sigmanuNSM}{Q}
 \=  \afrac{G_F^2}{2 \pi} \mN
     \bbrac{  \aBig {\grmv   + \grma  }^2
            + \aBig {\grmv   - \grma  }^2 \abrac{1 - \frac{Q}{\Enu}}^2
            - \abrac{\grmv^2 - \grma^2}   \afrac{\mN Q}{\Enu^2}         }
     F_{\rm (SI, SD)}^2 (Q)
     \non\\
 \eqnapprox
     \afrac{G_F^2}{2 \pi} \mN
     \bbrac{  \grmv^2 \abrac{2 - \frac{\mN Q}{\Enu^2}} \FSIQ
            + \grma^2 \abrac{2 + \frac{\mN Q}{\Enu^2}} \FSDQ  }
     \non\\
 \eqnapprox
     \afrac{G_F^2}{\pi} \grmv^2 \mN
     \abrac{1 - \frac{\mN Q}{2 \Enu^2}} \FSIQ
\~.
\label{eqn:dsigmanuN_dQQ}
\eeqn
 Here
 we have
 the nuclear recoil energy
 $Q    \~ \lsim \~ {\cal O}(100     ~{\rm keV})$,
 the energy of incident neutrino
 $\Enu \~ \lsim \~ {\cal O}(100     ~{\rm MeV})$,
 and
 the mass of the target nucleus
 $\mN  \~ \lsim \~ {\cal O}(20 - 200~{\rm GeV})$.
 Moreover,
 the effective SI vector
 and SD axial--vector couplings of a nucleus
 to the Z$^0$ boson
 $\grmv$ and $\grma$
 are given by
 \cite{Papoulias18}
\cheqna
\beqn
     \grmv
 \=  N \grmvn + Z \grmvp
     \non\\
 \eqnsim
   - \frac{1}{2} \cbigg{N -   \bbrac{1 - 4 \ssthetaW} Z}
     \non\\
 \=- \frac{1}{2} \~ \aBig{N - 0.1078 \~ Z}
\~,
\label{eqn:grmv}
\eeqn
 and
\cheqnb
\beqn
     \grma
 \=  \abrac{N_{+} - N_{-}} \grman
   + \abrac{Z_{+} - Z_{-}} \grmap
     \non\\
 \eqnsim
     \abrac{N_{+} - N_{-}}
     \abrac{-\frac{1}{2}}
   + \abrac{Z_{+} - Z_{-}}
     \abrac{\frac{1}{2}}
     \non\\
 \eqnBinary{=}
   - \Srmn + \Srmp
\~,
\label{eqn:grma}
\eeqn
\cheqn
 respectively.
 Here
 $N_{\pm}$ and $Z_{\pm}$
 are the numbers of the neutrons and the protons
 with the spin of $\pm \frac{1}{2}$,
 respectively.
 In addition,
 the vector and axial--vector couplings on neutrons and on protons are
 \cite{Sahu20, Barbeau21}
\cheqna
\beq
       \grmvn
 \sim
   - \frac{1}{2}
\~,
     ~~~~ ~~~~ ~~~~ ~~~~ 
       \grmvp
 \sim
     \frac{1}{2} - 2 \ssthetaW
\~,
\label{eqn:grmvn-grmvp}
\eeq
 and
\cheqnb
\beq
       \grman
 \sim
   - \frac{1}{2}
\~,
     ~~~~ ~~~~ ~~~~ ~~~~ 
       \grmap
 \sim
     \frac{1}{2}
\~,
\label{eqn:grman-grmap}
\eeq
\cheqn
 respectively,
 and
 $\thetaW$
 is the weak mixing angle,
 with
 $\ssthetaW = 0.23122$
 \cite{RPP24Const}.
 Note that,
 since
 the absolute values of
 the differences between the neutron and the proton group spins
 are less than 1,
 the SD interaction
 in Eq.~(\ref{eqn:dsigmanuN_dQQ})
 is typically smaller by a factor of $4 / N^2$.
 The differential \CEnuNS\ cross section
 $d\sigmanuNSM / dQ$
 would therefore be dominated
 by the SI interaction.

\subsubsection*{\boldmath
                Validation of 3-D \CEnuNS\ events}
\label{subsubsec:dsigma_dthetaNRnu}

 Combining Eq.~(\ref{eqn:dsigmanuN_dQQ})
 with modified Eq.~(\ref{eqn:dQQ_Enu_deta}),
 the differential \CEnuNS\ cross section
 (in the Standard Model)
 with respect to
 the equivalent recoil angle $\thetaNRnu$
 can generally be given by
 \cite{3D-CEnuNS}
\beqn
     \Dd{\sigmanuNSM}{\thetaNRnu}
 \eqnapprox
     \afrac{G_F^2}{\pi} \abrac{2 \Enu^2}
     \cbigg{  \grmv^2            \cctheta  \FSIQ
            + \grma^2 \bbrac{1 + \sstheta} \FSDQ  }
     \sdtheta
     \non\\
 \eqnapprox
     \afrac{G_F^2}{\pi} \grmv^2 \abrac{4 \Enu^2} \FSIQ
     \stheta \ccctheta
\~.
\label{eqn:dsigmanuN_dtheta}
\label{eqn:dsigmanuN_dtheta:SI}
\eeqn
 Multiplying
 the recoil energy $Q$
 given in Eq.~(\ref{eqn:QQ:Enu_eta}),
 we obtain
 the angular distribution of
 the nuclear recoil energy
 as
 \cite{3D-CEnuNS}
\beqn
     Q \aDd{\sigmanuNSM}{\thetaNRnu}
 \eqnpropto
     \FSIQ
     \ssstheta \ccctheta
\~.
\label{eqn:Q-dsigmanuN_dtheta:SI}
\eeqn
\begin{table} [t!]
\small
\begin{center}
\renewcommand{\arraystretch}{0.5}
\begin{tabular}{|| c | c | c | c ||}
\hline
\hline
 & & & \\
 \makebox[1.25 cm][c]{Angle}                           &
 \makebox[4.5  cm][c]{SI        vector term dominates} &
 \makebox[3.25 cm][c]{Two terms equal}                 &
 \makebox[5.72 cm][c]{SD axial--vector term dominates} \\
 & & & \\
\hline
\hline
 \multicolumn{4}{|| c ||}{} \\
 \multicolumn{4}{|| c ||}{Most frequent equivalent recoil angle} \\
 \multicolumn{4}{|| c ||}{} \\
\hline
 & & & \\
 $\thetaNRnu$       &
 $   30   ^{\circ}$ &
 $   45   ^{\circ}$ &
 $   \frac{1}{2} \cos^{-1}\afrac{3 - \sqrt{17}}{4}
  =  53.15^{\circ}$ \\
 & & & \\
\hline
\hline
 \multicolumn{4}{|| c ||}{} \\
 \multicolumn{4}{|| c ||}{Most energetic equivalent recoil angle} \\
 \multicolumn{4}{|| c ||}{} \\
\hline
 & & & \\
 $\thetaNRnu$       &
 $   45   ^{\circ}$ &
 $   60   ^{\circ}$ &
 $   \frac{1}{2} \cos^{-1}\afrac{5 - \sqrt{73}}{6}
  =  63.10^{\circ}$ \\
 & & & \\
\hline
\hline
\end{tabular}
\end{center}
\caption{
 The most frequent
 and the most energetic (equivalent) recoil angles
 $\eta$ ($\thetaNRnu$)
 in the incoming--neutrino coordinate system,
 estimated from
 Eqs.~(\ref{eqn:dsigmanuN_dtheta:SI})
 and (\ref{eqn:Q-dsigmanuN_dtheta:SI})
 as well as
 under the assumptions that
 the SD term
 in Eq.~(\ref{eqn:dsigmanuN_dQQ})
 dominates
 and equals
 the SI term,
 respectively
 \cite{3D-CEnuNS}.
}
\label{tab:Q-dsigmanuN_deta:eta/thetaNRnu}
\end{table}

 In Table \ref{tab:Q-dsigmanuN_deta:eta/thetaNRnu},
 we list
 the most frequent
 and the most energetic equivalent recoil angles
 $\thetaNRnu$
 in the incoming--neutrino coordinate system,
 estimated from
 Eqs.~(\ref{eqn:dsigmanuN_dtheta:SI})
 and (\ref{eqn:Q-dsigmanuN_dtheta:SI})
 as well as
 under the assumptions that
 the SD term
 in Eq.~(\ref{eqn:dsigmanuN_dQQ})
 dominates
 and equals
 the SI term,
 respectively.

 Finally,
 we use
 the expression for
 $d \sigmanuNSM / d \thetaNRnu$
 given by Eq.~(\ref{eqn:dsigmanuN_dtheta})
 as the generating probability distribution of
 the equivalent recoil angle
 $\thetaNRnu$
 \cite{3D-CEnuNS}:
\beqn
 \conti
     f_{{\rm N_R}, \nuin, \theta} (\thetaNRnu)
     \non\\
 \=  \Dd{\sigmanuNSM}{\thetaNRnu}
     \non\\
 \eqnapprox
     \afrac{G_F^2}{\pi} \abrac{2 \Enu^2}
     \cbigg{  \grmv^2            \cctheta  \FSIQ
            + \grma^2 \bbrac{1 + \sstheta} \FSDQ  }
     \sdtheta
     \non\\
 \eqnapprox
     \afrac{G_F^2}{\pi} \grmv^2 \abrac{4 \Enu^2} \FSIQ
     \stheta \ccctheta
\~.
\label{eqn:f_NR_thetaNRnu}
\eeqn
 Remind that
 the recoil energy $Q$
 depends on both of
 the energy of the incident (Solar $\rmB$) neutrino
 as well as
 the equivalent recoil angle $\thetaNRnu$.

\subsubsection*{Elastic nuclear form factors
                for WIMP/neutrino--nucleus scattering}
\label{subsubsec:FQ_SI/SD}

 In our simulation package,
 we adopt
 the commonly used analytic form
 for the elastic nuclear form factor
 \cite{SUSYDM96}:
\beq
     F_{\rm SI}^2 (Q)
  =  \bfrac{3 j_1(q R_1)}{q R_1}^2 e^{-(q s)^2}
\~,
\label{eqn:FQ_SI_WS}
\eeq
 as well as
 the thin--shell form factor
 \cite{Lewin96}:
\beq
     F_{\rm SD}^2 (Q)
  =  \cleft{\renewcommand{\arraystretch}{1.5}
            \begin{array}{l l l}
             j_0^2(q R_1)                      \~, & ~~~~ ~~~~ & 
             {\rm for}~q R_1 \le 2.55~{\rm or}~q R_1 \ge 4.5 \~, \\
             {\rm const.} \simeq 0.047         \~, &           &
             {\rm for}~2.5 5 \le q R_1 \le 4.5 \~,
            \end{array}}
\label{eqn:FQ_SD_TS}
\eeq
 for the nuclear form factors
 corresponding to the SI scalar/vector
 and the SD axial--vector
 WIMP/neutrino--nucleus interactions,
 respectively%
\footnote{
 For the nuclear form factor
 corresponding to
 the SD neutrino--nucleus interaction,
 this may theoretically not be realistic,
 but acceptable for
 a first--step approximate demonstration of
 the effects of
 non--negligible SD contribution
 combined with
 the form factor suppression.
}.
 Here
 $j_1(x)$ and $j_0(x)$ are
 the spherical Bessel functions,
 $q$ is
 the transferred 3-momentum
 given in Eq.~(\ref{eqn:qq}),
 and
 for the effective nuclear radius,
 we use
\beq
     R_1
  =  \sqrt{R_A^2 - 5 s^2}
\~,
\label{eqn:R1}
\eeq
 with
\beq
     R_A
 \simeq
     1.2 \~ A^{1 / 3} \~ {\rm fm}
\~,
\label{eqn:RA}
\eeq
 and a nuclear skin thickness
\beq
     s
 \simeq
     1 \~ {\rm fm}
\~.
\label{eqn:ss}
\eeq
\begin{figure} [t!]
\begin{center}
\includegraphics [width = 13 cm] {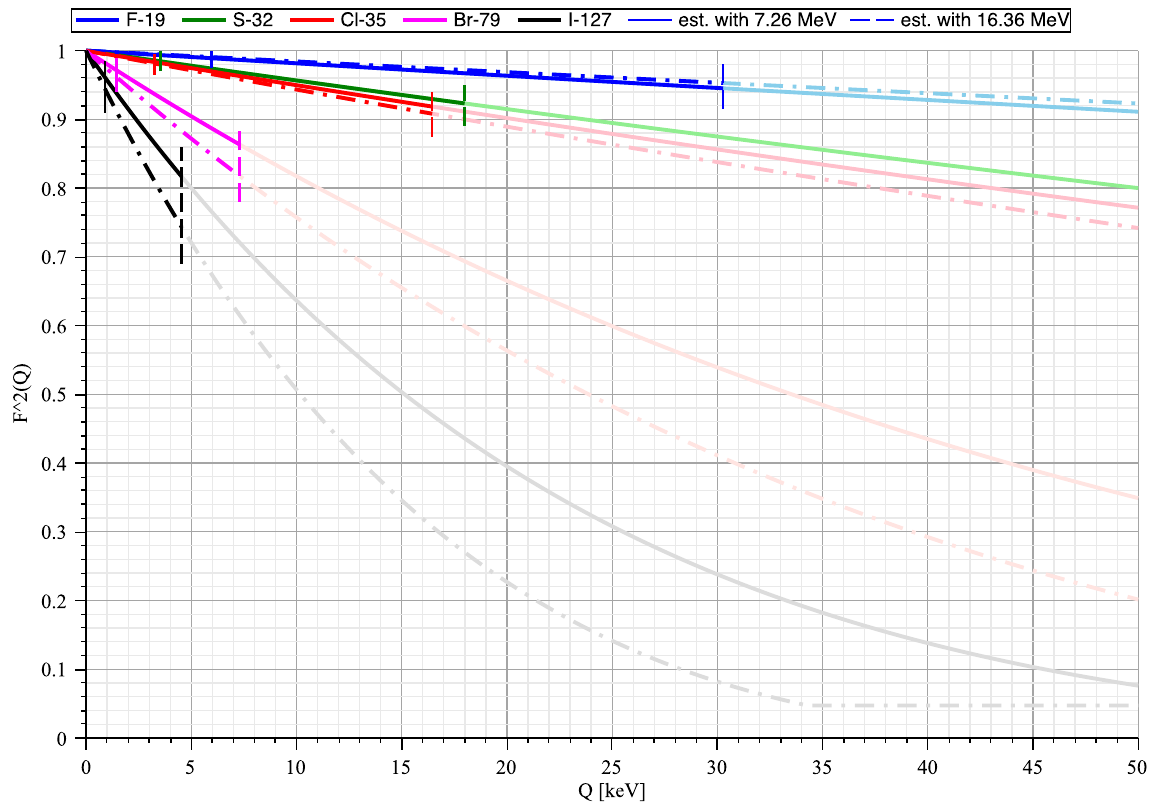}
\end{center}
\caption{
 Nuclear form factors of
 the $\rmF$     (blue),
 the $\rmS$     (green),
 the $\rmCl$    (red),
 the $\rmBr$    (magenta),
 and the $\rmI$ (black) nuclei
 as functions of the recoil energy
 up to 50 keV.
 The solid and dash--dotted curves
 indicate the form factors
 corresponding to the SI and SD cross sections,
 $F_{\rm SI}^2 (Q)$ and $F_{\rm SD}^2 (Q)$,
 given in Eqs.~(\ref{eqn:FQ_SI_WS}) and (\ref{eqn:FQ_SD_TS}),
 respectively.
 The thin vertical dashed cut--off lines
 indicate the maximal transferable recoil energies
 estimated by Eq.~(\ref{eqn:Qmax_Enu})
 with the maximal estimated energy of
 Solar $\rmB$ neutrinos of 16.36 MeV,
 while
 the short solid lines
 on the top--left corner
 are estimated
 with the root--mean--square energy
 $E_{\nu, {\rm rms}} = 7.26~{\rm MeV}$
 of Solar $\rmB$ neutrinos.
}
\label{fig:FQ}
\end{figure}

 In Fig.~\ref{fig:FQ},
 we show
 the recoil--energy dependence of
 the nuclear form factors corresponding to
 the SI (solid) and SD (dash--dotted) cross sections,
 $F_{\rm SI}^2 (Q)$ and $F_{\rm SD}^2 (Q)$,
 given in Eqs.~(\ref{eqn:FQ_SI_WS}) and (\ref{eqn:FQ_SD_TS}),
 respectively.
 Five frequently used target nuclei
 have been considered:
 $\rmF$     (blue),
 $\rmS$     (green),
 $\rmCl$    (red),
 $\rmBr$    (magenta),
 and $\rmI$ (black).
 The thin vertical dashed cut--off lines
 indicate the maximal transferable recoil energies
 estimated by Eq.~(\ref{eqn:Qmax_Enu})
 with the maximal estimated energy of
 Solar $\rmB$ neutrinos of 16.36 MeV,
 while
 the short solid lines
 on the top--left corner
 are estimated
 with the root--mean--square energy
 $E_{\nu, {\rm rms}} = 7.26~{\rm MeV}$
 of Solar $\rmB$ neutrinos.

\section{Numerical results}
\label{sec:NR_ang}

 In this section,
 we demonstrate
 the angular distributions of
 the nuclear recoil flux
 and the (accumulated and average) recoil energy
 scattered by incident Galactic halo WIMPs
 and Solar $\rmB$ neutrinos
 in the (laboratory/location--independent)
 {\em geocentric} Galactic
 coordinate system.

 Four light WIMP masses of
 $\mchi = 2$, 5, 10, and 20 GeV
 as well as
 two spin--sensitive nuclei
 used as targets
 in (directional) direct DM/WIMP detection experiments:
 $\rmF$
 and $\rmI$,
 have been considered.
 5,000 experiments
 with 500 accepted
 elastic WIMP-- and neutrino--nucleus scattering events
 on average
 (Poisson--distributed)%
\footnote{
 Note that,
 in our simulation package,
 the actual numbers of
 the accepted WIMP and neutrino scattering events
 in each simulated experiment
 are Poisson--distributed
 around their expectation values
 independently;
 the total event number recorded in one experiment
 is then the sum of these two numbers.
}
 in one observation period
 (365 days/year
  or 60 days/season)
 for one laboratory/target nucleus
 have been simulated.

 Note that,
 we assume simply that,
 firstly,
 the experimental threshold energies
 for all considered target nuclei
 are negligible,
 whereas
 the maximal experimental cut--off energy
 has been set as $\Qmax = 50$ keV for $\rmF$
 and $\Qmax = 10$ keV for $\rmI$,
 respectively.
 Secondly,
 all experimental systematic uncertainties
 as well as
 the uncertainty on the measurement of the recoil energy
 are ignored.

\subsection[Dependence on the mixing ratio
            of \CEnuNS\ events]
           {\boldmath
            Dependence on the mixing ratio
            of \CEnuNS\ events}
\label{subsec:NR_ang:r_nu}
 \def \vzero        {220}
 \def \nuSource     {B8}
 \def \ShortFrame   {G}
 \def \EventNumber  {05000}
 \def \TargetA      {019}
 \def \Target       {F19}
 \def \WIMPMass     {0020}
 \def \EnergyWindow {0000_0500}
 \InsertFigureNRangAnnual
  {chi}
  {}
  {}
  {}
  {The nuclear recoil spectrum (top)
   as well as
   the angular distributions of
   the nuclear recoil flux (middle top),
   the accumulated (middle bottom)
   and the average (bottom) recoil energies
   off the $\rmF$ nucleus
   induced purely by halo WIMPs of
   a mass of $\mchi = 20$ GeV
   in one entire year
   and four advanced 60-day seasons
   in the geocentric Galactic coordinate system.
   (Note that
    the scale of the color bar
    used in the bottom frame is different
    from those in two middle frames.)
   See the text for further details.
   \vspace{-1.95 cm}%
   }
 \def \nuRatio      {025}
 \InsertFigureNRangAnnual
  {tot}
  {-\nuSource}
  {-\nuRatio}
  {}
  {As in Figs.~\ref{fig:chi_ang-F19-0020-220-G-0000_0500-05000}
   ($\mchi = 20$ GeV,
    off $\rmF$),
   except that
   25\% accepted nuclear recoil events
   are \CEnuNS\ signals.%
   }
 \def \nuRatio      {050}
 \InsertFigureNRangAnnual
  {tot}
  {-\nuSource}
  {-\nuRatio}
  {}
  {As in Figs.~\ref{fig:tot_ang-F19-0020-220-B8-025-G-0000_0500-05000}
   ($\mchi = 20$ GeV,
    off $\rmF$),
   except that
   the amount of \CEnuNS\ events
   is raised to 50\%.%
   }
 \def \nuRatio      {075}
 \InsertFigureNRangAnnual
  {tot}
  {-\nuSource}
  {-\nuRatio}
  {}
  {As in Figs.~\ref{fig:tot_ang-F19-0020-220-B8-025-G-0000_0500-05000}
   and         \ref{fig:tot_ang-F19-0020-220-B8-050-G-0000_0500-05000}
   ($\mchi = 20$ GeV,
    off $\rmF$),
   except that
   the amount of \CEnuNS\ events
   is raised to 75\%.%
   }
 \def \EnergyWindow {0000_0350}
 \newcommand{\InsertPlotnuNRang} [3] {
 \begin{subfigure} [c] {#1 cm}%
  \includegraphics [width = #1 cm]
    {nu_#2_ang-F19-B8-G-0000_0350-05000-#3}%
 \end{subfigure}
}
 \newcommand{\InsertSubfigurenuNRangAnnual} [1] {
 \InsertPlotnuNRang
  {4.5}
  {#1} {\PlotNumberAa}%
 \\ \vspace{0.1 cm}
 \InsertPlotnuNRang
  {3.5}
  {#1} {\PlotNumberCa}%
 \InsertPlotnuNRang
  {3.5}
  {#1} {\PlotNumberCb}%
 \InsertPlotnuNRang
  {3.5}
  {#1} {\PlotNumberCc}%
 \InsertPlotnuNRang
  {3.5}
  {#1} {\PlotNumberCd}%
}
\begin{figure} [t!]
\begin{center}
 \begin{subfigure} [c] {4.5 cm}%
  \includegraphics [width = 4.5 cm]
    {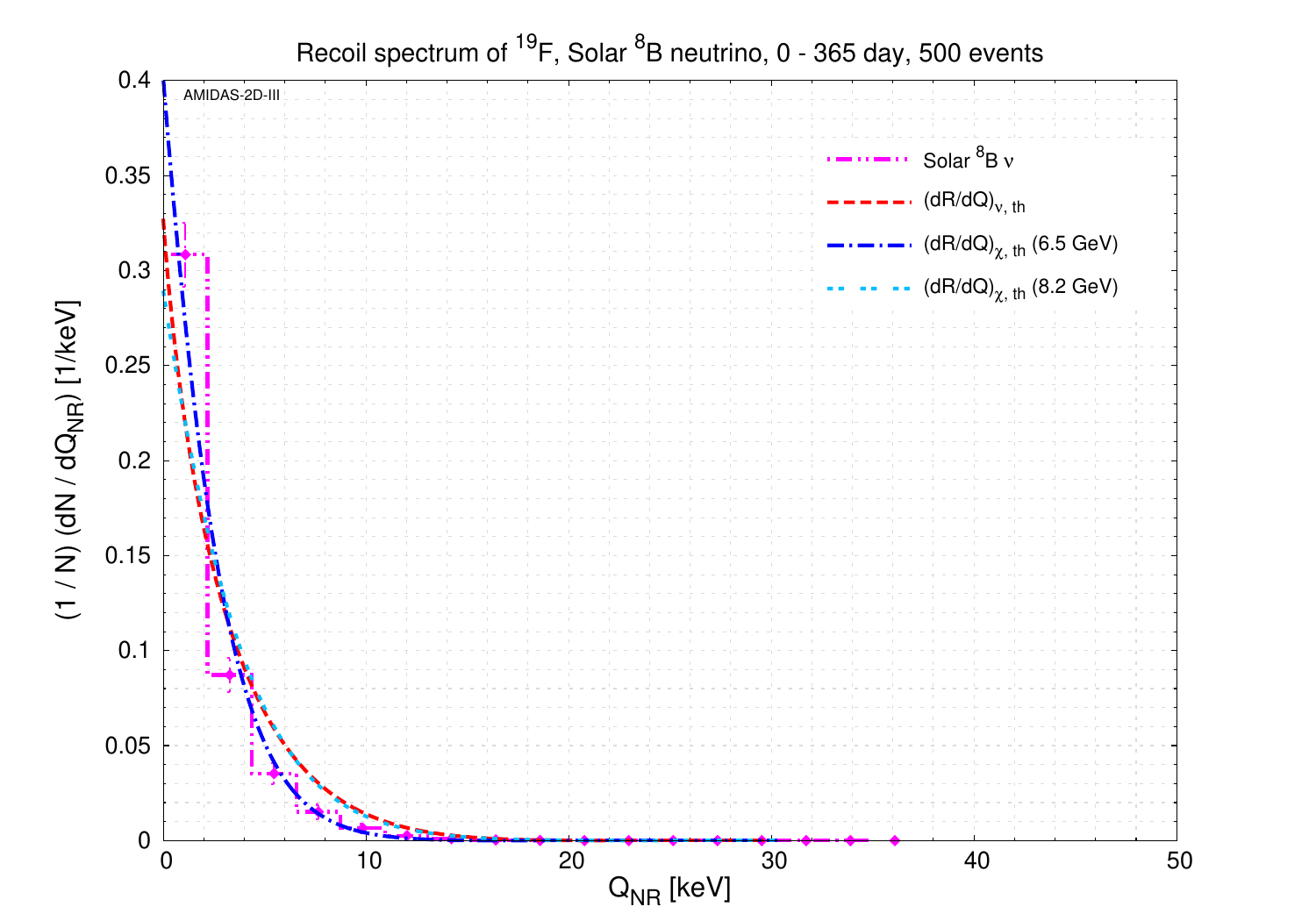}%
 \end{subfigure}
 \\ \vspace{0.5 cm}
 \InsertSubfigurenuNRangAnnual {NR}%
 \\ \vspace{0.5 cm}
 \InsertSubfigurenuNRangAnnual {Q}%
 \\ \vspace{0.5 cm}
 \InsertSubfigurenuNRangAnnual {QoN}%
\end{center}
\caption{
 As in Figs.~\ref{fig:chi_ang-F19-0020-220-G-0000_0500-05000}
 (off $\rmF$),
 except that
 all events are purely
 \CEnuNS\ signals
 induced by Solar $\rmB$ neutrinos.
 See the text for further details.
 (Plots from Ref.~\cite{3D-CEnuNS}.)
}
\label{fig:nu_ang-\Target-\nuSource-\ShortFrame-\EnergyWindow-\EventNumber}
\end{figure}

 In Figs.~\ref{fig:chi_ang-F19-0020-220-G-0000_0500-05000},
 we provide first
 the nuclear recoil spectrum%
\footnote{
 Details can be found
 in
 e.g.~%
 Appendix B of Ref.~\cite{3D-CEnuNS}.
}
 (top)
 as well as
 the angular distributions of
 the nuclear recoil flux (middle top),
 the accumulated (middle bottom)
 and the average (bottom) recoil energies
 off the $\rmF$ nucleus
 induced purely by halo WIMPs of
 a mass of \mbox{$\mchi = 20$ GeV}
 in unit of the all--sky average values
 in the geocentric Galactic coordinate system.
 One entire year
 and four advanced 60-day seasons
 (see Table \ref{tab:period_year})
 for the incoming/scattering time
 has been considered.

 While
 the magenta diamond
 on the right--hand (eastern) sky of each plot indicates
 the moving direction of the Solar system
 in the Galactic coordinate system
 \cite{DMDDD-N, DMDDD-3D-WIMP-N}:
 0.60$^{\circ}$N, 81.22$^{\circ}$E,
 the dark--green star
 on the left--hand (western) sky of each plot indicates
 the theoretical main direction of
 incident Galactic halo WIMPs.
 Additionally,
 the red--yellow square
 and the blue--yellow circle
 in each plot
 indicate
 the direction of/opposite to
 the Earth's movement in the Dark Matter halo
 on the central date of the observation period,
 respectively
 \cite{DMDDD-N}.

 Then,
 in Figs.~\ref{fig:tot_ang-F19-0020-220-B8-025-G-0000_0500-05000},
 25\% (125 events on average)
 accepted nuclear recoil events
 are replaced by
 \CEnuNS\ signals
 induced by Solar $\rmB$ neutrinos.
 One can see that,
 for a WIMP mass of \mbox{$\mchi = 20$ GeV}
 (or heavier),
 while
 the angular distributions of
 the nuclear recoil flux
 spread out
 along the trajectory of
 the incoming direction of
 incident Solar $\rmB$ neutrinos,
 the distribution patterns of
 the accumulated and the average recoil energies
 would remain approximately unchanged.

 In Figs.~\ref{fig:tot_ang-F19-0020-220-B8-050-G-0000_0500-05000},
 we raise
 the amount of \CEnuNS\ signals
 induced by Solar $\rmB$ neutrinos
 in our simulated dataset
 to 50\%
 (250 events on average,
  mixed with
  another 250 WIMP--induced scattering events).
 Not only
 the angular distributions of
 the nuclear recoil flux,
 but also
 those of
 the accumulated and the average recoil energies
 spread now out.
 One can also find
 the second high--flux peak
 in the observation period of
 \PeriodCc\ day
 (the advanced autumn).

 Once
 the amount of \CEnuNS\ events
 becomes the majority
 (75\%,
  375 events on average,
  mixed with
  only 125 WIMP events)
 in our simulated dataset,
 as demonstrated
 in Figs.~\ref{fig:tot_ang-F19-0020-220-B8-075-G-0000_0500-05000},
 all three kinds of
 the considered angular distributions
 indicate clearly
 the mixture patterns of
 WIMP and neutrino scattering events.
 In particular,
 in the advanced autumn
 (\PeriodCc\ day),
 one can observe clearly
 the characteristic distorted ring--like distributions of
 the most frequent
 and the most energetic recoil directions
 induce by Solar $\rmB$ neutrinos
 as well as
 the concentrated high--average--recoil--energy peak
 around the incoming direction of
 Solar neutrinos
 from the Solar center to the Earth's center
 in the four--season plots
 (see Fig.~\ref{fig:nu_N_ang-B8-G-05000}
  and Ref.~\cite{3D-CEnuNS}).

 Moreover,
 the recoil spectra
 shown in the top frames of
 Figs.~\ref{fig:chi_ang-F19-0020-220-G-0000_0500-05000}
 and   \ref{fig:tot_ang-F19-0020-220-B8-025-G-0000_0500-05000}
 indicate that,
 having enough recorded events
 with recoil energies above 5 or 10 keV,
 which should mostly be induced by halo WIMPs
 with a mass of $\mchi \~ \gsim \~ 10$ GeV,
 one could set
 a cut--off energy of 5 or 10 keV
 and analyze only these high--energy events.
 However,
 the recoil spectra
 shown in the top frames of
 Figs.~\ref{fig:tot_ang-F19-0020-220-B8-050-G-0000_0500-05000}
 and   \ref{fig:tot_ang-F19-0020-220-B8-075-G-0000_0500-05000}
 indicate that,
 if
 the amount of
 WIMP--nucleus scattering events
 is less than 50\%
 in our simulated dataset,
 its recoil spectrum
 could almost be covered by
 the \CEnuNS\ spectrum,
 especially
 in the low energy range of $<$ 10 keV.
 Such a dataset
 could then not be used
 for reconstructing WIMP properties
 any more.

 As a reference,
 in Figs.~\ref{fig:nu_ang-F19-B8-G-0000_0350-05000},
 we provide also
 the nuclear recoil spectrum
 as well as
 the angular distributions of
 the nuclear recoil flux,
 the accumulated
 and the average recoil energies
 off the $\rmF$ nucleus
 induced purely by Solar $\rmB$ neutrinos
 in the geocentric Galactic coordinate system
 presented in Ref.~\cite{3D-CEnuNS}%
\footnote{
 In the top frame,
 besides
 the simulated
 dash--double--dotted magenta histograms
 and
 the dashed red theoretical
 \CEnuNS\ spectrum,
 we draw also
 the dash--dotted blue and double--dashed cyan
 theoretical WIMP--nucleus scattering spectra
 with a WIMP mass of 6.5 GeV and 8.2 GeV
 \cite{3D-CEnuNS},
 respectively.
}.
\subsection{Dependence on the WIMP mass}
\label{subsec:NR_ang:mchi}

 As mentioned in Introduction
 and
 according to
 our simulation presented in Ref.~\cite{3D-CEnuNS},
 the \CEnuNS\ recoil spectrum
 off $\rmF$ nucleus
 could mimic
 the WIMP--nucleus scattering spectrum,
 with a mass of
 $\mchi \approx 6.5$ GeV.
 Hence,
 in this and the next subsections,
 we consider
 three light input masses of $\mchi = 10$, 5, and 2 GeV,
 respectively.

 \def \WIMPMass     {0010}
 \def \nuRatio      {050}
 \def \EnergyWindow {0000_0500}
 \InsertFigureNRangAnnual
  {tot}
  {-\nuSource}
  {-\nuRatio}
  {}
  {As in Figs.~\ref{fig:tot_ang-F19-0020-220-B8-050-G-0000_0500-05000}
   (50\% \CEnuNS\ events,
    off $\rmF$),
   except that
   the WIMP mass
   is reduced to $\mchi = 10$ GeV.%
   }
 \def \WIMPMass     {0005}
 \def \nuRatio      {025}
 \InsertFigureNRangAnnual
  {tot}
  {-\nuSource}
  {-\nuRatio}
  {}
  {As in Figs.~\ref{fig:tot_ang-F19-0020-220-B8-025-G-0000_0500-05000}
   (25\% \CEnuNS\ events,
    off $\rmF$),
   except that
   the WIMP mass
   is reduced to $\mchi =  5$ GeV.%
   }
 \def \WIMPMass     {0002}
 \InsertFigureNRangAnnual
  {tot}
  {-\nuSource}
  {-\nuRatio}
  {}
  {As in Figs.~\ref{fig:tot_ang-F19-0020-220-B8-025-G-0000_0500-05000}
   and         \ref{fig:tot_ang-F19-0005-220-B8-025-G-0000_0500-05000}
   (25\% \CEnuNS\ events,
    off $\rmF$),
   except that
   the WIMP mass
   is reduced to $\mchi =  2$ GeV.%
   }
\subsubsection*{\boldmath $\mchi = 10$ GeV}
\label{subsubsec:NR_ang:mchi:0010}

 We reduce first
 the input WIMP mass to $\mchi = 10$ GeV,
 which is a little heavier than
 the ``Solar--$\rmB$--neutrino--mimicked'' WIMP mass of 6.5 GeV
 for the $\rmF$ nucleus.

 In Figs.~\ref{fig:tot_ang-F19-0010-220-B8-050-G-0000_0500-05000},
 the mixing ratio of \CEnuNS\ events
 is set as 50\%.
 Comparing with
 Figs.~\ref{fig:tot_ang-F19-0020-220-B8-050-G-0000_0500-05000},
 one can find that,
 while
 the angular distributions of
 the nuclear recoil flux
 look very similar
 (i.e.,
  very weak WIMP--mass dependence),
 due to
 the reduction of
 the input WIMP mass
 and in turn
 the reduction of
 the incident kinetic energies,
 the distribution patterns of
 the accumulated and the average recoil energies
 become now
 more strongly influenced by
 \CEnuNS\ events
 in our simulated dataset.
 Hence,
 Figs.~\ref{fig:tot_ang-F19-0010-220-B8-050-G-0000_0500-05000}
 (10-GeV--WIMP signals mixed with 50\% \CEnuNS\ events)
 seem to look rather similar to
 Figs.~\ref{fig:tot_ang-F19-0020-220-B8-075-G-0000_0500-05000},
 (20-GeV--WIMP signals mixed with 75\% \CEnuNS\ events),
 except for
 two combined recoil spectra.
 The difference between two recoil spectra means
 the difference between
 the average recoil energies of
 two simulated datasets.
 Below
 we will discuss this point
 in more details.

 When
 we reduce
 the \CEnuNS\ mixing ratio
 further to only 25\%,
 due to
 the relatively heavy 10-GeV WIMP mass
 (heavier than
  the 6.5-GeV Solar--$\rmB$--neutrino--mimicked WIMP mass),
 all three kinds of
 the considered angular distributions
 become to the patterns
 dominated by
 contributions of
 WIMP scattering events:
 highly concentrated peaks
 around the direction opposite to
 the Solar Galactic movement
 (see also
  Figs.~\ref{fig:chi_ang-F19-0020-220-G-0000_0500-05000}
  and   \ref{fig:tot_ang-F19-0020-220-B8-025-G-0000_0500-05000}).

\subsubsection*{\boldmath $\mchi = 5$ GeV}
\label{subsubsec:NR_ang:mchi:0005}

 Then
 we reduce further
 the input WIMP mass to $\mchi = 5$ GeV,
 which is now (just) below
 the Solar--$\rmB$--neutrino--mimicked WIMP mass of 6.5 GeV.
 Although
 the mixing ratio of \CEnuNS\ events
 is set as only 25\%,
 one can already see
 the contributions of
 the neutrino--induced events
 to the angular distributions of
 the accumulated and,
 especially,
 the average recoil energies
 in the observation period of
 the advanced autumn
 (\PeriodCc\ day)
 shown in Figs.~\ref{fig:tot_ang-F19-0005-220-B8-025-G-0000_0500-05000}.

\subsubsection*{\boldmath $\mchi = 2$ GeV}
\label{subsubsec:NR_ang:mchi:0002}

 When
 the input WIMP mass
 is reduced to only $\mchi = 2$ GeV,
 as shown
 in the top frame of
 Figs.~\ref{fig:tot_ang-F19-0002-220-B8-025-G-0000_0500-05000},
 all WIMP scattering events
 fall only into the lowest energy bin,
 whereas
 the neutrino--induced events
 dominates in other higher energy bins.
 Hence,
 the distribution patterns of
 the accumulated and the average recoil energies
 are now
 significantly dominated by
 contributions from
 \CEnuNS\ events
 in our simulated dataset.
 In particular,
 one can see clearly
 the characteristic distorted ring--like distributions of
 the most energetic recoil directions
 as well as
 the concentrated high--average--recoil--energy peaks
 around the incoming direction of
 Solar neutrinos
 from the Solar center to the Earth's center
 in the four--season plots.

 Finally,
 by comparing
      Figs.~\ref{fig:tot_ang-F19-0020-220-B8-050-G-0000_0500-05000}
 with Figs.~\ref{fig:tot_ang-F19-0010-220-B8-050-G-0000_0500-05000}
 (50\% \CEnuNS\ mixing ratio)
 as well as
      Figs.~\ref{fig:tot_ang-F19-0020-220-B8-025-G-0000_0500-05000}
 with Figs.~\ref{fig:tot_ang-F19-0005-220-B8-025-G-0000_0500-05000}
 and        \ref{fig:tot_ang-F19-0002-220-B8-025-G-0000_0500-05000},
 (25\% \CEnuNS\ mixing ratio),
 one can find that
 the distribution pattern of
 the nuclear recoil flux
 depend primarily on
 the \CEnuNS\ mixing ratio
 and has only very weak WIMP--mass dependence.

\subsection{A way to distinguish similar angular distribution patterns}
\label{subsec:NR_ang:Qbar:F19}

 As demonstrated above,
 the angular distribution patterns of
 the nuclear recoil flux/energy
 for different combinations of
 the input WIMP mass
 with the mixing ratio of \CEnuNS\ events
 in our simulated dataset
 could be pretty similar.
 For reconstructing WIMP properties,
 whether and how
 we can identify the angular distribution pattern
 from which possible combinations of
 the WIMP mass
 and the \CEnuNS\ mixing ratio
 becomes a crucial issue.
 One simple reliable information would be
 the average nuclear recoil energy of
 all recorded scattering events.

\begin{table} [t!]
\begin{center}
\renewcommand{\arraystretch}{2}
\begin{tabular}{|| c || c | c | c | c ||}
\hline
\hline
 \makebox[3.25 cm][c]{\CEnuNS\ ratio}   &
 \makebox[2.85 cm][c]{$\mchi =  2$ GeV} &
 \makebox[2.85 cm][c]{$\mchi =  5$ GeV} &
 \makebox[2.85 cm][c]{$\mchi = 10$ GeV} &
 \makebox[2.85 cm][c]{$\mchi = 20$ GeV} \\
\hline
\hline
   0    &
  0.301 &
  1.414 &
  3.779 &
  8.094 \\
\hline
  25\%  &
  0.734 &
  \fbox{1.570} &
  \underline{3.345} &
  6.575 \\
  50\%  &
  1.169 &
  1.727 &
  2.909 &
  5.065 \\
  75\%  &
  \fbox{1.605} &
  1.881 &
  2.469 &
 \underline{3.551} \\
\hline
 100\%  &
  \multicolumn{4}{ c ||}{2.035} \\
\hline
\hline
\end{tabular}
\end{center}
\caption{
 The average nuclear recoil energy
 off the $\rmF$ nucleus
 over one entire year
 for four WIMP masses
 with four \CEnuNS\ mixing ratios.
}
\label{tab:Qbar:F19}
\end{table}

\begin{figure} [t!]
\begin{center}
\includegraphics [width = 10.5 cm] {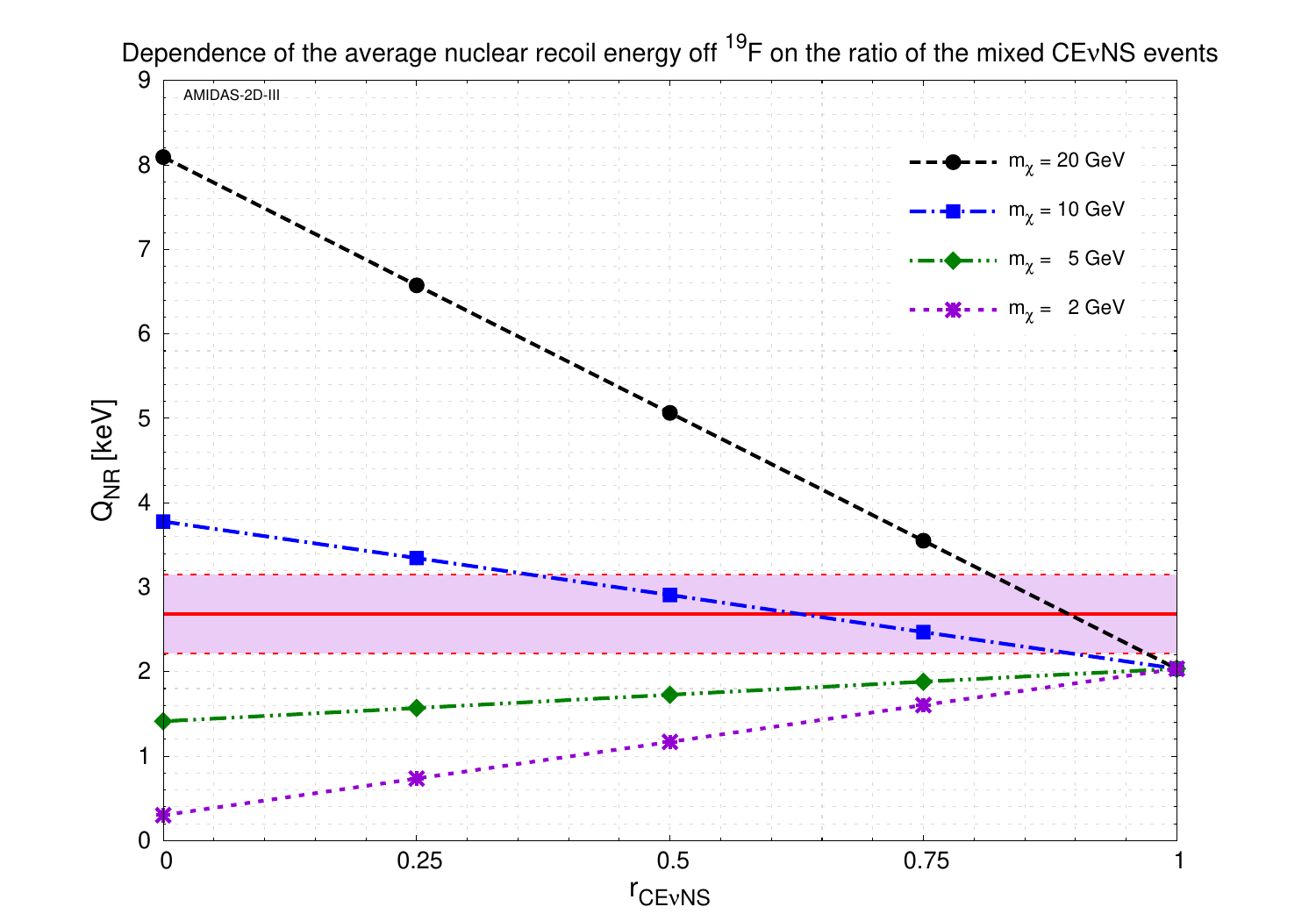}
\end{center}
\caption{
 Dependence of
 the average nuclear recoil energy
 off the $\rmF$ nucleus
 on the \CEnuNS\ mixing ratio
 (data listed in Table \ref{tab:Qbar:F19}).
 The horizontal solid red line
 is an assumed experimentally measured average recoil energy
 with an assumed 1$\sigma$ statistical uncertainty band.
 See the text for further details.
}
\label{fig:Qbar_rnu:F19}
\end{figure}

 We list and draw
 the average nuclear recoil energy
 off the $\rmF$ nucleus
 over one entire year
 for four WIMP masses
 with four mixing ratios of \CEnuNS\ events
 in Table.~\ref{tab:Qbar:F19}
 and in Fig.~\ref{fig:Qbar_rnu:F19},
 respectively.
 For demonstrating
 our concept of pinning down
 the possible combinations of
 the WIMP mass
 with the \CEnuNS\ mixing ratio
 by using the average nuclear recoil energy,
 we draw
 in Fig.~\ref{fig:Qbar_rnu:F19}
 a horizontal solid red line
 as an assumed experimentally measured average recoil energy
 with an assumed 1$\sigma$ statistical uncertainty band.
 Such an experimental measurement
 would suggest that
 the WIMP mass
 would be $\mchi \approx 8$ GeV
 with maximal 25\% mixed \CEnuNS\ events,
 or the WIMP mass
 could be $\mchi \approx 9$ GeV
 with a \CEnuNS\ mixing ratio of $\sim$ 25\% to 50\%,
 or $\mchi \approx 10$ GeV
 with a large mixing ratio of $\sim$ 50\% to 75\%.
 Anyway,
 an observation result like this one
 would give us an idea of the WIMP mass of
 $5~{\rm GeV} \~ \lsim \~ \mchi \~ \lsim \~ 10~{\rm GeV}$.%
\footnote{
 A WIMP mass of $\mchi \~ \gsim \~ 10$ GeV
 with a $\gsim \~ 75\%$ \CEnuNS\ mixing ratio
 would also be theoretically possible.
 But,
 since
 the angular distributions
 would obviously be dominated by
 contributions from \CEnuNS\ events,
 such a large mixing ratio
 should easily be identified.
}

 After that
 we could narrow down
 a most likely range of
 the WIMP mass,
 comparing
 the observed angular distribution patterns of
 the nuclear recoil flux/energy
 with simulations
 could further help us
 to estimate
 the mixing ratio of \CEnuNS\ events.
 For instance,
 the average nuclear recoil energy of
 a dataset of
 2-GeV--WIMP scattering events
 mixed with 75\% \CEnuNS\ events
 is approximately equal to
 that of
 a dataset of
 5-GeV--WIMP scattering events
 mixed with 25\% \CEnuNS\ events
 (boxed in Table \ref{tab:Qbar:F19}).
 Or,
 the average nuclear recoil energy of
 a dataset of
 \mbox{10-GeV--WIMP} scattering events
 mixed with 25\% \CEnuNS\ events
 is approximately equal to
 that of
 a dataset of
 20-GeV--WIMP scattering events
 mixed with 75\% \CEnuNS\ events
 (underscored in Table \ref{tab:Qbar:F19}).
 However,
 a comparison of
      Figs.~\ref{fig:tot_ang-F19-0002-220-B8-075-G-0000_0500-05000}
 with Figs.~\ref{fig:tot_ang-F19-0005-220-B8-025-G-0000_0500-05000}
 as well as
 a comparison of
      Figs.~\ref{fig:tot_ang-F19-0010-220-B8-025-G-0000_0500-05000}
 with Figs.~\ref{fig:tot_ang-F19-0020-220-B8-075-G-0000_0500-05000}
 should be able
 to estimate the \CEnuNS\ mixing ratio.
 Remind that,
 as discussed
 in the end of
 Sec.~\ref{subsec:NR_ang:mchi},
 the angular distribution of
 the nuclear recoil flux
 depend primarily on
 the \CEnuNS\ mixing ratio
 and has only very weak WIMP--mass dependence.

 \def \WIMPMass     {0002}
 \def \nuRatio      {075}
 \InsertFigureNRangAnnual
  {tot}
  {-\nuSource}
  {-\nuRatio}
  {}
  {As in Figs.~\ref{fig:tot_ang-F19-0002-220-B8-025-G-0000_0500-05000}
   ($\mchi =  2$ GeV,
    off $\rmF$),
   except that
   the amount of \CEnuNS\ events
   is raised to 75\%.%
   }
 \def \WIMPMass     {0010}
 \def \nuRatio      {025}
 \InsertFigureNRangAnnual
  {tot}
  {-\nuSource}
  {-\nuRatio}
  {}
  {As in Figs.~\ref{fig:tot_ang-F19-0002-220-B8-025-G-0000_0500-05000}
   and         \ref{fig:tot_ang-F19-0005-220-B8-025-G-0000_0500-05000}
   (25\% \CEnuNS\ events,
    off $\rmF$),
   except that
   the WIMP mass
   is raised to $\mchi = 10$ GeV.%
   }

 Note that
 we discuss here
 just an alternative
 for estimating roughly
 the WIMP mass
 and the \CEnuNS\ mixing ratio
 by using only
 the average value of
 all measured nuclear recoil energies
 and the angular distribution patterns of
 the nuclear recoil flux/energy.
 Analytic methods or processes
 using the binned or even unbinned 3-D information on
 each nuclear recoil signal
 for reconstructing WIMP properties more precisely
 should be investigated in the future.

\subsection{Dependence on the target nucleus}
\label{subsec:NR_ang:XA}

 As demonstrated
 in Refs.~\cite{DMDDD-NR} and \cite{3D-CEnuNS},
 since
 the incident kinetic energy of
 Galactic WIMPs
 with a mass of $\mchi = 20$ GeV
 (or smaller)
 as well as
 that of
 Solar $\rmB$ neutrinos
 are pretty low
 and so is the induced nuclear recoil energy,
 the nuclear form factor suppression
 can be ignored
 and
 the angular distribution patterns of
 the nuclear recoil flux/energy
 induced by both of
 WIMPs and neutrinos
 have no experimentally distinguishable target dependence.
 In this subsection,
 we consider
 a heavy nucleus $\rmI$
 as our target
 and focus on
 the target dependence of
 the angular distributions of
 the nuclear recoil flux,
 the accumulated and the average recoil energies of
 mixed datasets of
 both of halo WIMPs
 and Solar $\rmB$ neutrinos%
\footnote{
 Note that
 we consider here only the simplified cases that
 the \CEnuNS\ mixing ratios
 in two simulated datasets of
 $\rmF$ and $\rmI$ nuclei
 are the same.
}.
 \def \TargetA      {127}
 \def \Target       {I127}
 \def \WIMPMass     {0020}
 \def \nuRatio      {075}
 \def \EnergyWindow {0000_0100}
 \InsertFigureNRangAnnual
  {tot}
  {-\nuSource}
  {-\nuRatio}
  {}
  {As in Figs.~\ref{fig:tot_ang-F19-0020-220-B8-075-G-0000_0500-05000}
   ($\mchi = 20$ GeV,
    75\% \CEnuNS\ events),
   except that
   a heavy nucleus $\rmI$
   is considered as our target.%
   }
 \def \WIMPMass     {0010}
 \def \nuRatio      {050}
 \InsertFigureNRangAnnual
  {tot}
  {-\nuSource}
  {-\nuRatio}
  {}
  {As in Figs.~\ref{fig:tot_ang-F19-0010-220-B8-050-G-0000_0500-05000}
   ($\mchi = 10$ GeV,
    50\% \CEnuNS\ events),
   except that
   a heavy nucleus $\rmI$
   is considered as our target.%
   }

 Firstly,
 in Figs.~\ref{fig:tot_ang-I127-0020-220-B8-075-G-0000_0100-05000}
 and      \ref{fig:tot_ang-I127-0010-220-B8-050-G-0000_0100-05000},
 we show
 the angular distributions of
 the nuclear recoil flux,
 the accumulated and the average recoil energies of
 20-GeV--WIMP signals
 mixed with 75\% \CEnuNS\ events
 and
 10-GeV--WIMP signals
 mixed with 50\% \CEnuNS\ events,
 respectively.
 While
 the 6.5-GeV Solar--$\rmB$--neutrino--mimicked WIMP mass
 for the $\rmF$ nucleus
 is lighter than
 these two input WIMP masses,
 the 4.8-GeV one
 for the $\rmI$ nucleus
 \cite{3D-CEnuNS}
 is much lighter than them.
 Hence,
 comparing with
 Figs.~\ref{fig:tot_ang-F19-0020-220-B8-075-G-0000_0500-05000}
 and   \ref{fig:tot_ang-F19-0010-220-B8-050-G-0000_0500-05000},
 one can find that,
 while
 the angular distributions of
 the nuclear recoil flux
 off both targets
 remain,
 as expected,
 experimentally indistinguishable,
 the contributions of
 Solar $\rmB$ neutrinos
 (could be imagined as a light, second kind of WIMPs)
 to the distribution patterns of
 the accumulated and the average recoil energies
 off $\rmI$ nuclei
 are obviously diminished,
 and it is now hardly to see
 the second high--recoil--energy peaks
 in the four--season plots.

 \def \WIMPMass     {0005}
 \def \nuRatio      {025}
 \InsertFigureNRangAnnual
  {tot}
  {-\nuSource}
  {-\nuRatio}
  {}
  {As in Figs.~\ref{fig:tot_ang-F19-0005-220-B8-025-G-0000_0500-05000}
   ($\mchi =  5$ GeV,
    25\% \CEnuNS\ events),
   except that
   a heavy nucleus $\rmI$
   is considered as our target.%
   }
 \def \WIMPMass     {0002}
 \InsertFigureNRangAnnual
  {tot}
  {-\nuSource}
  {-\nuRatio}
  {}
  {As in Figs.~\ref{fig:tot_ang-F19-0002-220-B8-025-G-0000_0500-05000}
   ($\mchi =  2$ GeV,
    25\% \CEnuNS\ events),
   except that
   a heavy nucleus $\rmI$
   is considered as our target.%
   }

 Then
 we reduce the input WIMP mass to $\mchi = 5$ GeV
 and show
 in Figs.~\ref{fig:tot_ang-I127-0005-220-B8-025-G-0000_0100-05000}
 the angular distributions of
 the nuclear recoil flux/energy of
 a dataset
 mixed with 25\% \CEnuNS\ events.
 This input WIMP mass
 is ligher than
 the 6.5-GeV Solar--$\rmB$--neutrino--mimicked WIMP mass
 for $\rmF$,
 but
 a little bit heavier than
 the 4.8-GeV one
 for $\rmI$.
 Hence,
 comparing with
 Figs.~\ref{fig:tot_ang-F19-0005-220-B8-025-G-0000_0500-05000},
 the contributions of halo WIMPs
 to the distribution patterns of
 the accumulated and the average recoil energies
 off $\rmI$ nuclei
 look somewhat enhanced.

 Finally,
 in Figs.~\ref{fig:tot_ang-I127-0002-220-B8-025-G-0000_0100-05000},
 we consider a dataset of
 2-GeV--WIMP signals
 mixed with 25\% \CEnuNS\ events.
 Now
 the input WIMP mass
 is definitely ligher than
 both of 6.5-GeV and 4.8-GeV.
 Therefore,
 comparing with
 Figs.~\ref{fig:tot_ang-F19-0002-220-B8-025-G-0000_0500-05000},
 one can not find
 clear target dependence.

\subsubsection*{Distinguishing similar angular distribution patterns}
\label{subsubsec:NR_ang:Qbar:I127}

 As in Sec.~\ref{subsec:NR_ang:Qbar:F19},
 we check
 the reliability of
 using the average nuclear recoil energy of
 all recorded scattering events
 off the $\rmI$ nucleus
 to pin down
 the possible combinations of
 the WIMP mass
 with the \CEnuNS\ mixing ratio.

\begin{table} [t!]
\begin{center}
\renewcommand{\arraystretch}{2}
\begin{tabular}{|| c || c | c | c | c ||}
\hline
\hline
 \makebox[3.25 cm][c]{\CEnuNS\ ratio}   &
 \makebox[2.85 cm][c]{$\mchi =  2$ GeV} &
 \makebox[2.85 cm][c]{$\mchi =  5$ GeV} &
 \makebox[2.85 cm][c]{$\mchi = 10$ GeV} &
 \makebox[2.85 cm][c]{$\mchi = 20$ GeV} \\
\hline
\hline
   0    &
  0.054 &
  0.317 &
  1.132 &
  3.025 \\
\hline
  25\%  &
  0.114 &
  0.311 &
 \fbox{0.923} &
  2.342 \\
  50\%  &
  0.173 &
  0.305 &
  0.713 &
  1.658 \\
  75\%  &
  0.233 &
  0.299 &
  0.503 &
 \fbox{0.976} \\
\hline
 100\%  &
  \multicolumn{4}{ c ||}{0.293} \\
\hline
\hline
\end{tabular}
\end{center}
\caption{
 The average nuclear recoil energy
 off the $\rmI$ nucleus
 over one entire year
 for four WIMP masses
 with four \CEnuNS\ mixing ratios.
}
\label{tab:Qbar:I127}
\end{table}
\begin{figure} [t!]
\begin{center}
\includegraphics [width = 10.5 cm] {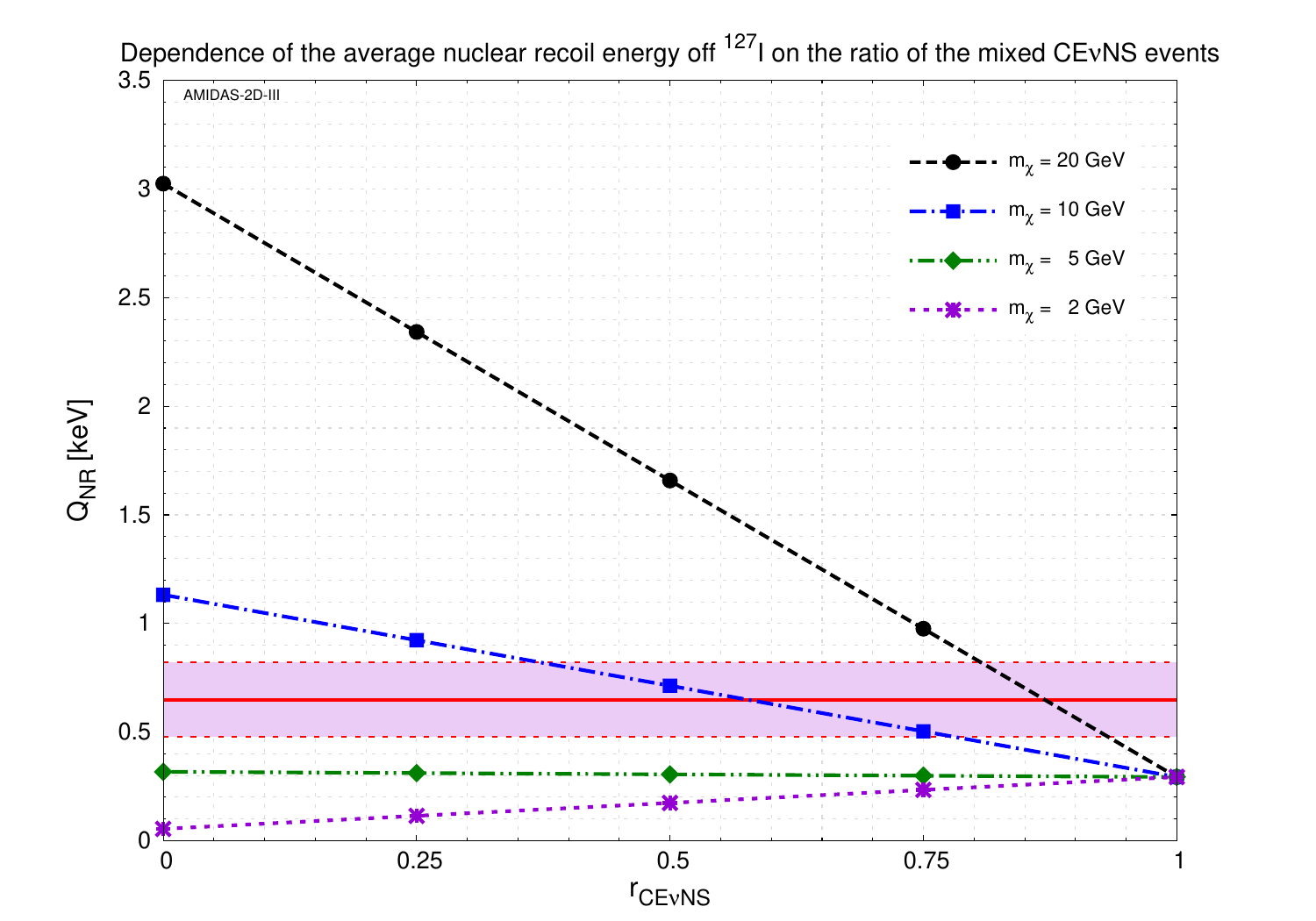}
\end{center}
\caption{
 As in Figs.~\ref{fig:Qbar_rnu:F19},
 except that
 the average nuclear recoil energies
 off the heavy nucleus $\rmI$
 listed in Table \ref{tab:Qbar:I127}
 is used.
}
\label{fig:Qbar_rnu:I127}
\end{figure}

 In Table.~\ref{tab:Qbar:I127}
 and Fig.~\ref{fig:Qbar_rnu:I127},
 we list and draw
 the average nuclear recoil energy
 off the $\rmI$ nucleus
 over one entire year
 for four WIMP masses
 with four \CEnuNS\ mixing ratios,
 respectively.
 The horizontal solid red line
 drawn in Fig.~\ref{fig:Qbar_rnu:I127}
 is the assumed experimentally measured average recoil energy
 with the assumed 1$\sigma$ statistical uncertainty band.
 Such an experimental measurement
 would also suggest that
 the mass of
 incident Galactic halo WIMPs
 would be $5~{\rm GeV} \~ \lsim \~ \mchi \~ \lsim \~ 10~{\rm GeV}$.

 Then,
 as discussed before,
 the \CEnuNS\ mixing ratio
 could be further estimated
 by comparing
 the observed angular distributions of
 the nuclear recoil flux/energy
 with simulations.
 For instance,
 for the $\rmI$ nucleus,
 the average nuclear recoil energy of
 a dataset of
 10-GeV--WIMP scattering events
 mixed with 25\% \CEnuNS\ events
 is approximately equal to
 the average nuclear recoil energy of
 a dataset of
 20-GeV--WIMP scattering events
 mixed with 75\% \CEnuNS\ events
 (boxed in Table \ref{tab:Qbar:I127}).
 But,
 as shown
 in Figs.~\ref{fig:tot_ang-I127-0020-220-B8-075-G-0000_0100-05000}
 and      \ref{fig:tot_ang-I127-0010-220-B8-025-G-0000_0100-05000},
 all three kinds of
 the angular distribution patterns
 of
 these two possibilities
 are apparently different.

 Moreover,
 as discussed
 in the end of Sec.~\ref{subsec:NR_ang:mchi},
 comparisons between
      Figs.~\ref{fig:tot_ang-I127-0010-220-B8-025-G-0000_0100-05000},
            \ref{fig:tot_ang-I127-0005-220-B8-025-G-0000_0100-05000},
 and        \ref{fig:tot_ang-I127-0002-220-B8-025-G-0000_0100-05000}
 (25\% \CEnuNS\ mixing ratio)
 as well as
 comparisons of
 the figures provided in this subsection
 (off the $\rmI$ nucleus)
 with those in the previous three subsections
 (off the $\rmF$ nucleus)
 can confirme that,
 while
 the angular distributions of
 the accumulated and the average recoil energies
 show strong WIMP--mass and target dependence,
 the distribution pattern of
 the nuclear recoil flux
 depends primarily on
 the \CEnuNS\ mixing ratio
 and
 only very slightly on
 the WIMP--mass and the target nucleus.

 Remind that
 the \CEnuNS\ recoil spectra
 off different target nuclei
 mimic the WIMP--nucleus scattering spectra
 with different WIMP masses.
 As demonstrated
 in the beginning of this subsection,
 due to
 the relations
 between different Solar--$\rmB$--neutrino--mimicked WIMP masses
 (off different target nuclei)
 and the true mass of
 incident Galactic halo WIMPs,
 cross comparisons of
 the angular distributions of
 the nuclear recoil flux/energy
 off different target nuclei
 could be an applicable alternative
 for narrowing down the WIMP mass.

 Finally,
 our simulation data
 listed in the third column of Table \ref{tab:Qbar:I127}
 indicate that
 the \CEnuNS\ recoil spectrum
 off the $\rmI$ nucleus
 would indeed mimic
 the WIMP scattering spectrum
 with a mass
 a little bit lighter than $\mchi \approx 5$ GeV.

 \def \WIMPMass     {0010}
 \InsertFigureNRangAnnual
  {tot}
  {-\nuSource}
  {-\nuRatio}
  {}
  {As in        Figs.~\ref{fig:tot_ang-I127-0002-220-B8-025-G-0000_0100-05000}
          and         \ref{fig:tot_ang-I127-0005-220-B8-025-G-0000_0100-05000}
   (25\% \CEnuNS\ events,
    off $\rmI$),
   except that
   the WIMP mass
   is raised to $\mchi = 10$ GeV.%
   }
\section{Summary}

 In this paper,
 as the first job in the second stage of
 our study on developing
 data analysis procedures
 for using 3-dimensional information
 offered by directional direct Dark Matter detection experiments
 in the future,
 we extend
 our double--Monte Carlo scattering--by--scattering simulation of
 the 3-D elastic WIMP--nucleus scattering process
 to include
 a non--negligible amount of
 coherent elastic neutrino--nucleus scattering events
 induced by Solar $\rmB$ neutrinos
 and investigate
 the combined nuclear recoil energy spectra
 as well as
 the mixed angular distributions of
 the recoil flux
 and the (accumulated and average) recoil energy of
 off different target nuclei.

 Firstly,
 not surprisingly,
 with the increase of
 the mixing ratio of
 \CEnuNS\ events
 induced by Solar $\rmB$ neutrinos
 in our simulated dataset,
 the angular distributions of
 the nuclear recoil flux
 as well as
 the accumulated and the average recoil energies
 vary from the WIMP--signals--dominated patterns:
 concentrated peaks
 around the direction opposite to
 the Solar Galactic movement,
 to the \CEnuNS--signals--dominated patterns:
 an annual variations of
 the characteristic distorted ring--like distributions
 as well as
 that of
 the concentrated average--recoil--energy peaks
 around the incoming direction of
 Solar ($\rmB$) neutrinos
 from the Solar center to the Earth's center.
 In particular,
 one could even find
 the second high--flux/energy peaks
 in the observation period of
 the advanced autumn
 (\PeriodCc\ day).

 Secondly,
 with the decrease of
 the considered mass of
 incident Galactic halo WIMPs
 (but fixed \CEnuNS\ mixing ratios),
 the distribution patterns of
 the accumulated and the average recoil energies
 become more and more \CEnuNS--signals--dominated,
 while
 the angular distributions of
 the nuclear recoil flux
 remain similar to each other
 (i.e.,
  very weak
  WIMP--mass dependence).

 Moreover,
 considering that
 different combinations of
 the mass of
 incident Galactic WIMPs
 with the mixing ratio of
 \CEnuNS\ events
 in our analyzed dataset
 could produce
 similar angular distribution patterns of
 the nuclear recoil flux and/or energy,
 we demonstrated the possibility of
 distinguishing and identifying the combination of
 the WIMP mass
 and the \CEnuNS\ mixing ratio.
 By comparing
 the average nuclear recoil energy of
 all recorded scattering events
 and
 the observed angular distributions of
 the nuclear recoil flux/energy
 with simulations,
 it should be able
 to narrow down
 a most likely range of
 the WIMP mass
 and to estimate further
 the \CEnuNS\ mixing ratio.

 Finally,
 for a given, light ($\lsim$ 20 GeV) WIMP mass
 and a given \CEnuNS\ mixing ratio,
 while
 the angular distributions of
 the nuclear recoil flux
 off one light and one heavy target nuclei
 would have at most very weak
 target dependence,
 the distributions of
 the accumulated and the average nuclear recoil energies
 would depend on
 the relations between
 the given (true)
 and two Solar--$\rmB$--neutrino--mimicked WIMP masses.
 When
 the given (true) WIMP mass
 is heavier than
 both of
 the mimicked WIMP masses,
 the \CEnuNS--events contribution
 to the angular distribution patterns of
 the nuclear recoil energies
 off the heavier target nucleus
 (with a lighter mimicked WIMP mass)
 would be diminished.
 However,
 if
 the given (true) WIMP mass
 is lighter than
 the (heavier)
 mimicked WIMP mass
 (of the lighter target nucleus)
 and heavier than
 the (lighter) one
 (of the heavier nucleus),
 the WIMP--events contribution
 to the angular distribution patterns of
 the accumulated and the average nuclear recoil energies
 off the heavier target nucleus
 would be enhanced.
 For the third case that
 the given (true) WIMP mass
 is lighter than
 both of
 the two mimicked WIMP masses,
 the angular distribution patterns of
 the nuclear recoil energy
 would then have no obvious target dependence.

 In our simulations
 presented in this paper,
 500 accepted
 elastic WIMP-- and neutrino--nucleus scattering events
 on average
 in one observation period
 (365 days/year
  or 60 days/season)
 in one experiment
 for one laboratory/target nucleus
 have been considered.
 In at least this and probably the next decades,
 $\cal O$(500) total
 elastic WIMP and neutrino scattering signals
 (per year) to observe
 (in one experiment/underground laboratory)
 would be a strong challenge
 for all
 (directional) direct DM/WIMP detectors.
 As a practical strategy,
 one could combine
 the recorded 3-D recoil information of
 WIMP/neutrino scattering events
 offered by different underground laboratories
 with the same target nucleus
 in the laboratory/location--independent
 Galactic and Equatorial coordinate systems
 for analyses.

 Regarding the observation periods
 considered in our simulations,
 we used several approximations
 about the Earth's orbital motion
 in the Solar system.
 First,
 the Earth's orbit around the Sun is perfectly circular
 in the Ecliptic plane
 and the orbital speed is thus a constant.
 Second,
 the date of the vernal equinox is exactly fixed
 at the end of the March 20th (the 79th day) of
 a 365-day year
 and the few extra hours
 in an actual Solar year
 have been neglected.
 Nevertheless,
 considering the low event rates for
 both of
 elastic WIMP-- and neutrino--nucleus scattering
 and thus maximal a few hundreds of
 total (mixed) nuclear recoil signals
 observed in at least a few tens (or even hundreds) of days
 for the first--phase analyses,
 these approximations should be acceptable.

 In summary,
 we have combined
 our double--Monte Carlo scattering--by--scattering simulations
 for WIMP-- and neutrino--nucleus scattering
 together
 for a more realistic experimental situation of
 (directional) direct Dark Matter/WIMP detection experiments.
 Hopefully,
 this (and more works accomplished in the future)
 could
 have some impact
 on the design and interpretations of
 future directional direct
 detection experiments
 as well as
 inspire our colleagues
 to develop useful ideas/approaches
 for studying DM/WIMP and neutrino physics
 beyond the Standard Model.

\subsubsection*{Acknowledgments}

 CLS appreciates
 N.~Bozorgnia and P.~Gondolo
 for useful discussions
 about the transformations between the celestial coordinate systems.
 CLS would also like to thank
 the friendly hospitality of
 the School of Nuclear Science and Technology,
 Lanzhou University,
 the Institute for Theoretical Physics,
 School of Physics and Optoelectronic Engineering,
 Beijing University of Technology,
 and
 the Department of Physics,
 Jinan University
 as well as
 the pleasant atmosphere of
 the W101 Ward and the Cancer Center of
 the Kaohsiung Veterans General Hospital,
 where part of this work was completed.

\appendix
\setcounter{equation}{0}
\setcounter{figure}  {0}
\setcounter{table}   {0}
 \renewcommand{\theequation}{A\arabic{equation}}
 \renewcommand{\thefigure}  {A\arabic{figure}}
 \renewcommand{\thetable}   {A\arabic{table}}
%

%
%
%
 \renewcommand{\arraystretch}{1.5}
\section{Definitions of and transformations between our coordinate systems}
\label{sec:XYZ}

 In this section,
 we summarize
 our definitions of
 and
 the transformations
 between the celestial coordinate systems
 used in our simulation package.
 Discussions and technical details
 can be found in Refs.~\cite{DMDDD-N}.

\subsection{Laboratory--independent coordinate systems}
\label{subsec:XYZ_G-S-Eq}

 We consider first
 the Galactic,
 the Ecliptic,
 and the Equatorial coordinate systems.

\subsubsection{Definitions}
\label{subsubsec:def-XYZ_G-S-Eq}

 In Fig.~\ref{fig:v_Sun_Eq-S-G-rotated},
 we show
 the definitions of
 and the relative orientations between
 the (black) Galactic,
 the (red) Ecliptic,
 and the (blue) Equatorial coordinate systems
 (on the date of the vernal equinox).

 Firstly,
 the origin of the Galactic coordinate system
 is at the (approximate) Galactic Center (GC).
 The primary direction (the $\xG$--axis)
 points from the Solar center to GC
 and
 the $\zG$--axis
 to the Galactic North Pole (GNP).
 Then
 the right--handed convention
 is used for defining the $\yG$--axis
 and the fundamental ($\xG - \yG$) plane
 is the approximate Galactic plane.

 Meanwhile,
 the origins of
 the Ecliptic
 and the Equatorial coordinate systems
 are at
 the center of the Sun
 and that of the Earth,
 respectively.
 The common primary direction (the $\xS$/$\xEq$--axis)
 is the direction
 pointing from the Solar center to the Earth's center
 at 12 o'clock midnight (the end) of
 the date of the vernal equinox,
 which
 is fixed exactly
 at the 79th day (the March 20th) of
 a 365-day year,
 the $\zS$-- and the $\zEq$--axes
 are perpendicular to the (yellow) Ecliptic
 and the (blue) Equatorial planes,
 respectively,
 and their $\yS$-- and $\yEq$--axes
 are then defined as usual by
 the right--handed convention.

 Additionally,
 in Fig.~\ref{fig:v_Sun_Eq-S-G-rotated},
 we also draw
 two (golden) arrows
 to indicate
 the direction of the movement of the Solar system
 around the Galactic center,
 which towards the Cygnus constellation.
 Note that
 the moving direction of the Solar system
 is not parallel to,
 but only approximately along
 the $\yG$--axis,
 (with an included angle of 8.87$^{\circ}$),
 nor in the (approximate) Galactic plane
 (0.60$^{\circ}$ above).

 Note also that
 the Ecliptic coordinate system
 only moves approximately linearly
 with the Solar Galactic orbital speed
 $\vSunG = |\bfvSunG| = v_0$
 and
 the tiny Galactic orbital rotation of
 the Solar system
 is considered to be imperceptible,
 whereas
 the Equatorial coordinate system
 moves orbitally around
 (and also linearly with) the Sun,
 but doesn't rotate.
 These mean that
 the axes of
 the Galactic,
 the Ecliptic,
 and the Equatorial coordinate systems
 defined in our simulation package
 are all fixed
 (see Table \ref{tab:CSs}
  for the summary of
  the styles of
  the movements and the rotations of
  different celestial coordinate systems).

\subsubsection{Transformations
               between the (geocentric) Galactic
               and the (geocentric) Ecliptic coordinate systems}
\label{subsubsec:tr-G-S}

 In our simulation package,
 the 3-D incident velocity of
 Galactic halo WIMPs
 in the Ecliptic coordinate system
 ${\bf v}_{\chi, {\rm S}}$
 transformed from
 the generated 3-D WIMP velocity
 in the Galactic coordinate system
\(
     {\bf v}_{\chi, {\rm G}} (v_{\rm \chi, G, x}, v_{\rm \chi, G, y}, v_{\rm \chi, G, z})
  =  {\bf v}_{\chi, {\rm G}} (\vchiG, \thetachiG, \phichiG)
\)
 can be given by
\cheqnXa{A}
\beq
     {\bf v}_{\chi, {\rm S}}
  =  \MaGS \abrac{{\bf v}_{\chi, {\rm G}} - \bfvSunG}
\~,
\label{eqn:bfvchiG->bfvchiS}
\eeq
 with the transformation matrix $\MaGS$
 given in Eq.~(\ref{eqn:Ma_G_S})
 and
\cheqnX{A}
\beq
         \bfvSunG
 \simeq  \left[\begin{array}{c}
                  33.58~{\rm km/s} \\
                 217.41~{\rm km/s} \\
                   2.32~{\rm km/s} \\
               \end{array}\right]_{\rm G}
\~,
\label{eqn:bfv_Sun_G}
\eeq
 is the moving velocity of the Solar system
 around the Galaxy
 (towards the Cygnus constellation)
 in the Galactic coordinate system
 \cite{DMDDD-N}.
 Conversely,
 for transforming
 the 3-D momentum of
 Solar neutrinos
 generated in the Ecliptic coordinate system,
 ${\bf p}_{\nu, {\rm S}}$,
 as well as
 the recoil direction of
 the WIMP/neutrino--scattered target nucleus
 into the geocentric Galactic coordinate system%
\footnote{
 The coordinate axes of
 the geocentric Galactic and Ecliptic coordinate systems
 are parallel to
 our Galactic and Ecliptic coordinate systems,
 respectively,
 but the origins are located
 at the Earth's center.
 Hence,
 the transformations
 between our Equatorial
 and geocentric Galactic/Ecliptic coordinate systems
 are pure rotations
 and
 the Earth's velocities
 in the Galaxy and in the Solar system
 are discarded.
},
 we can use
\cheqnXNx{A}{-2}{b}
\beq
     {\bf p}_{\nu, {\rm G}}
  =  \MaSG \~ {\bf p}_{\nu, {\rm S}}
\~,
\label{eqn:bfpnuS->bfpnuG}
\eeq
 and
\cheqnXNx{A}{-1}{c}
\beq
     {\bf v}_{\rm N_R, G}
  =  \MaSG \~ {\bf v}_{\rm N_R, S}
\~,
\label{eqn:bfvNRS->bfvNRG}
\eeq
\cheqnXN{A}{1}
 respectively,
 where
 the transformation matrix $\MaSG$
 is given in Eq.~(\ref{eqn:Ma_S_G}).

\subsubsection{Transformations
               between the (geocentric) Ecliptic
               and the Equatorial coordinate systems}
\label{subsubsec:tr-S-Eq}

 Similar to Eqs.~(\ref{eqn:bfvchiG->bfvchiS})
 and (\ref{eqn:bfpnuS->bfpnuG}),
 the 3-D incident velocity of
 Galactic halo WIMPs
 and
 the 3-D momentum of
 Solar neutrinos
 in the Equatorial coordinate system
 can be obtained by
 transforming the transformed 3-D WIMP velocity
 ${\bf v}_{\chi, {\rm S}}$
 and
 the generated 3-D neutrino momentum
 ${\bf p}_{\nu, {\rm S}}$
 in the Ecliptic coordinate system:
\cheqnXa{A}
\beq
     {\bf v}_{\chi, {\rm Eq}}
  =  \MaSEq \~ \bBig{{\bf v}_{\chi, {\rm S}} - \bfvEarthS (t)}
\~,
\label{eqn:bfvchiS->bfvchiEq}
\eeq
 and
\cheqnXb{A}
\beq
     {\bf p}_{\nu, {\rm Eq}}
  =  \MaSEq \~ {\bf p}_{\nu, {\rm S}}
\~,
\label{eqn:bfpnuS->bfpnuEq}
\eeq
 respectively,
 where
 $t$ is the UTC incoming/scattering time of
 the WIMP event,
 the transformation matrix $\MaSEq$
 is given in Eq.~(\ref{eqn:Ma_S_Eq}),
 and
\cheqnX{A}
\beq
     \bfvEarthS (t)
  =  \vEarthS
     \left[\renewcommand{\arraystretch}{1.5}
           \begin{array}{c}
            -\sin(\psiyear (t)) \\
             \cos(\psiyear (t)) \\
              0                 \\
           \end{array}\right]_{\rm S}
\~,
\label{eqn:bfv_Earth_S}
\eeq
 is the time--dependent
 Earth's orbital velocity around the Sun
 in the Ecliptic coordinate system.
 Here
 the Earth's orbital speed
 can be estimated as
\beq
         \vEarthS
   =     \frac{2 \pi \times 1.49 6 0         \times 10^8~{\rm km}}
               {3.1 55 7        \times 10^7~{\rm s}}
  \cong  29.79    ~{\rm km/s}
\~,
\label{eqn:v_Earth_S}
\eeq
 and
 the angle
 swept by the connection
 between the Solar and the Earth's centers
 from the day of the vernal equinox
 (the 79th day)
 can be expresses by
\beq
         \psiyear (t)
 \equiv  \frac{2 \pi}{365} \abrac{t - 79.0}
\~.
\label{eqn:psi_yr}
\eeq
 Conversely,
 for transforming
 the recoil direction of
 the WIMP/neutrino--scattered target nucleus
 into the geocentric Ecliptic coordinate system,
 we have
\cheqnXNx{A}{-4}{c}
\beq
     {\bf v}_{\rm N_R, S}
  =  \MaEqS \~ {\bf v}_{\rm N_R, Eq}
\~,
\label{eqn:bfvNREq->bfvNRS}
\eeq
\cheqnXN{A}{3}
 with the transformation matrix $\MaEqS$
 given in Eq.~(\ref{eqn:Ma_Eq_S}).

\subsubsection{Transformation matrices}
\label{subsubsec:Ma-XYZ_G-S-Eq}

 Firstly,
 by definition,
 the transformation matrix
 from the Ecliptic coordinate system
 to the Equatorial coordinate system
 can be given directly as
\cheqnXa{A}
\beqn
     \MaSEq
  =  \left[\begin{array}{c c c}
             1 ~&~   0              ~&~  0              \\
             0 ~&~  \cos(\psiEarth) ~&~ \sin(\psiEarth) \\
             0 ~&~ -\sin(\psiEarth) ~&~ \cos(\psiEarth) \\
           \end{array}\right]
  =  \left[\begin{array}{c c c}
             1 ~&~  0       ~&~ 0       \\
             0 ~&~  0.91775 ~&~ 0.39715 \\
             0 ~&~ -0.39715 ~&~ 0.91775 \\
           \end{array}\right]
\~,
\label{eqn:Ma_S_Eq}
\eeqn
 and,
 conversely,
\cheqnXb{A}
\beq
     \MaEqS
  =  \left[\begin{array}{c c c}
             1 ~&~  0              ~&~   0              \\
             0 ~&~ \cos(\psiEarth) ~&~ -\sin(\psiEarth) \\
             0 ~&~ \sin(\psiEarth) ~&~  \cos(\psiEarth) \\
           \end{array}\right]
  =  \left[\begin{array}{c c c}
             1 ~&~ 0       ~&~  0       \\
             0 ~&~ 0.91775 ~&~ -0.39715 \\
             0 ~&~ 0.39715 ~&~  0.91775 \\
           \end{array}\right]
\~,
\label{eqn:Ma_Eq_S}
\eeq
\cheqnX{A}
 where
 $\psiEarth = 23.4^{\circ}$
 is the Earth's obliquity.
 On the other hand,
 the directions of the Galactic Center
 and the Galactic North Pole
 in the Equatorial coordinate system
 can be expressed by
\cheqnXa{A}
\beqn
     \xGEq
 \=  \left[\begin{array}{c c c}
            \cos(\thetaGC) \cos(\phiGC) ~&~
            \cos(\thetaGC) \sin(\phiGC) ~&~
            \sin(\thetaGC)               \\
           \end{array}\right]_{\rm Eq}
     \non\\
 \eqncong
     \left[\begin{array}{c c c}
             0.05495 ~&~
             0.87340 ~&~
            -0.48389  \\
           \end{array}\right]_{\rm Eq}
\~,
\label{eqn:GC_Eq}
\eeqn
 and
\cheqnXb{A}
\beqn
     \zGEq
 \=  \left[\begin{array}{c c c}
            \cos(\thetaGNP) \cos(\phiGNP) ~&~
            \cos(\thetaGNP) \sin(\phiGNP) ~&~
            \sin(\thetaGNP)                \\
           \end{array}\right]_{\rm Eq}
     \non\\
 \eqncong
      \left[\begin{array}{c c c}
            0.86769 ~&~
            0.19793 ~&~
            0.45601  \\
           \end{array}\right]_{\rm Eq}
\~,
\label{eqn:GNP_Eq}
\eeqn
\cheqnX{A}%
 respectively,
 where
 we have adopted the values
 provided by Ref.~\cite{Wiki-Galactic}%
\footnote{
 Note that
 the common $\xS$/$\xEq$--axis
 defined in our Ecliptic and Equatorial coordinate systems
 points from the center of the Sun to that of the Earth
 and is thus opposite to
 the conventional astronomical definition.
 Hence,
 the right ascensions of GC
 and GNP
 in the Equatorial coordinate system
 given here
 differ from the values
 given in Ref.~\cite{Wiki-Galactic}
 by 180$^{\circ}$.
\label{fn:phi_GC_Eq}
}
\cheqnXa{A}
\beq
     \thetaGC
  = -28.94^{\circ}
\~,
     ~~~~ ~~~~ ~~~~ ~~~~ ~~~~ 
     \phiGC
  =  86.40^{\circ}
\~,
\label{eqn:ang_GC_Eq}
\eeq
 and
\cheqnXb{A}
\beq
     \thetaGNP
  =  27.13^{\circ}
\~,
     ~~~~ ~~~~ ~~~~ ~~~~ ~~~~ ~ 
     \phiGNP
  =  12.85^{\circ}
\~,
\label{eqn:ang_GNP_Eq}
\eeq
\cheqnX{A}
 as the declinations and the right ascensions of
 GC
 and GNP
 in the Equatorial coordinate system,
 respectively.
 Then,
 by combining Eqs.~(\ref{eqn:GC_Eq}) and (\ref{eqn:GNP_Eq}),
 the $\yG$--axis of the Galactic coordinate system
 in the Equatorial coordinate system
 can be calculated by
\cheqnXNx{A}{-2}{c}
\beqn
     \yGEq
 \=  \zGEq \times \xGEq
     \non\\
 \=  \footnotesize
     \left[\renewcommand{\arraystretch}{1.75}
           \begin{array}{c}
              \cos(\thetaGNP) \sin(\phiGNP)
              \sin(\thetaGC)
            - \sin(\thetaGNP)
              \cos(\thetaGC)  \sin(\phiGC)  \\
              \sin(\thetaGNP)
              \cos(\thetaGC)  \cos(\phiGC)
            - \cos(\thetaGNP) \cos(\phiGNP)
              \sin(\thetaGC)                \\
              \cos(\thetaGNP) \cos(\thetaGC)
              \bBig{\cos(\phiGNP) \sin(\phiGC) - \sin(\phiGNP) \cos(\phiGC)} \\
           \end{array}\right]_{\rm Eq}^{\rm T}
     \non\\
 \eqncong
      \left[\begin{array}{c c c}
            -0.49406 ~&~
             0.44492 ~&~
             0.74696  \\
           \end{array}\right]_{\rm Eq}
\~.
\label{eqn:Y_G_Eq}
\eeqn
\cheqnXN{A}{1}%
 Hence,
 the transformation matrices
 between the Equatorial
 and the Galactic coordinate systems
 can be given by
\cheqnXa{A}
\beq
     \MaEqG
  =  \left[\begin{array}{c}
            \xGEq \\
            \yGEq \\
            \zGEq \\
           \end{array}\right]
  =  \left[\begin{array}{c c c}
             0.05495 ~&~ 0.87340 ~&~ -0.48389 \\
            -0.49406 ~&~ 0.44492 ~&~  0.74696 \\
             0.86769 ~&~ 0.19793 ~&~  0.45601 \\
           \end{array}\right]
\~,
\label{eqn:Ma_Eq_G}
\eeq
 and,
 conversely,
\cheqnXb{A}
\beq
     \MaGEq
  =  \left[\begin{array}{c c c}
             0.05495 ~&~ -0.49406 ~&~ 0.86769 \\
             0.87340 ~&~  0.44492 ~&~ 0.19793 \\
            -0.48389 ~&~  0.74696 ~&~ 0.45601 \\
           \end{array}\right]
\~.
\label{eqn:Ma_G_Eq}
\cheqnX{A}
\eeq
 Finally,
 by combining with
 the transformation matrices
 between the Equatorial
 and the Ecliptic coordinate systems
 in Eqs.~(\ref{eqn:Ma_Eq_S}) and (\ref{eqn:Ma_S_Eq}),
 the transformations
 between the Galactic
 and the Ecliptic coordinate systems
 can be obtained by
\cheqnXa{A}
\beq
     \MaGS
  =  \MaEqS \~ \MaGEq
  =  \left[\begin{array}{c c c}
             0.05495 ~&~ -0.49406 ~&~ 0.86769 \\
             0.99374 ~&~  0.11168 ~&~ 0.00055 \\
            -0.09723 ~&~  0.86223 ~&~ 0.49711 \\
           \end{array}\right]
\~,
\label{eqn:Ma_G_S}
\eeq
 and,
 conversely,
\cheqnXb{A}
\beq
     \MaSG
  =  \MaEqG \~ \MaSEq
  =  \left[\begin{array}{c c c}
             0.05495 ~&~ 0.99374 ~&~ -0.09723 \\
            -0.49406 ~&~ 0.11168 ~&~  0.86223 \\
             0.86769 ~&~ 0.00055 ~&~ 0.49711  \\
           \end{array}\right]
\~.
\label{eqn:Ma_S_G}
\eeq
\cheqnX{A}
\subsubsection{Direction of the Galactic movement of the Solar system}
\label{subsubsec:v_Sun_G}

 For readers' reference,
 the direction
 (the declination and the right ascension) of
 the Galactic movement of the Solar system
 towards the Cygnus constellation
 in the Galactic,
 the Ecliptic,
 and the Equatorial coordinate systems
 are summarized here%
\footnote{
 Note that,
 as reminded in footnote \ref{fn:phi_GC_Eq},
 the right ascensions of
 the Cygnus constellation
 in the Equatorial coordinate system
 given here
 differ from the values
 given in Ref.~\cite{Bandyopadhyay10}
 by 180$^{\circ}$.
}:
\cheqnXa{A}
\beq
     \thetaCygnus[G]
  =  0.60^{\circ}
\~,
     ~~~~ ~~~~ ~~~~ ~~~~ ~~\;\;\:\: 
     \phiCygnus[G]
  =  81.22^{\circ}
\~,
\label{eqn:ang_Cygnus_G}
\eeq
\cheqnXb{A}
\beq
     \thetaCygnus[S]
  =  57.40^{\circ}
\~,
     ~~~~ ~~~~ ~~~~ ~~~~ ~~~~ 
     \phiCygnus[S]
  =  150.90^{\circ}
\~,
\label{eqn:ang_Cygnus_S}
\eeq
 and
 \cite{Bandyopadhyay10}
\cheqnXc{A}
\beq
     \thetaCygnus
  =  42^{\circ}
\~,
     ~~~~ ~~~~ ~~~~ ~~~~ ~~~~ ~\;\: 
     \phiCygnus
  =  129.30^{\circ}
\~.
\label{eqn:ang_Cygnus_Eq}
\eeq
\cheqnX{A}
 Detailed derivations can be found
 in Ref.~\cite{DMDDD-N}.

\subsection{Earth coordinate system}
\label{subsec:XYZ_E}

 As the connection of
 the Equatorial and the Ecliptic coordinate systems
 to the horizontal and the laboratory coordinate systems
 \cite{Bandyopadhyay10},
 we defined the Earth coordinate system
 in our simulation package.

\subsubsection{Definition}
\label{subsubsec:def-XYZ_E}
\InsertSKPPlotS [8.25]
 {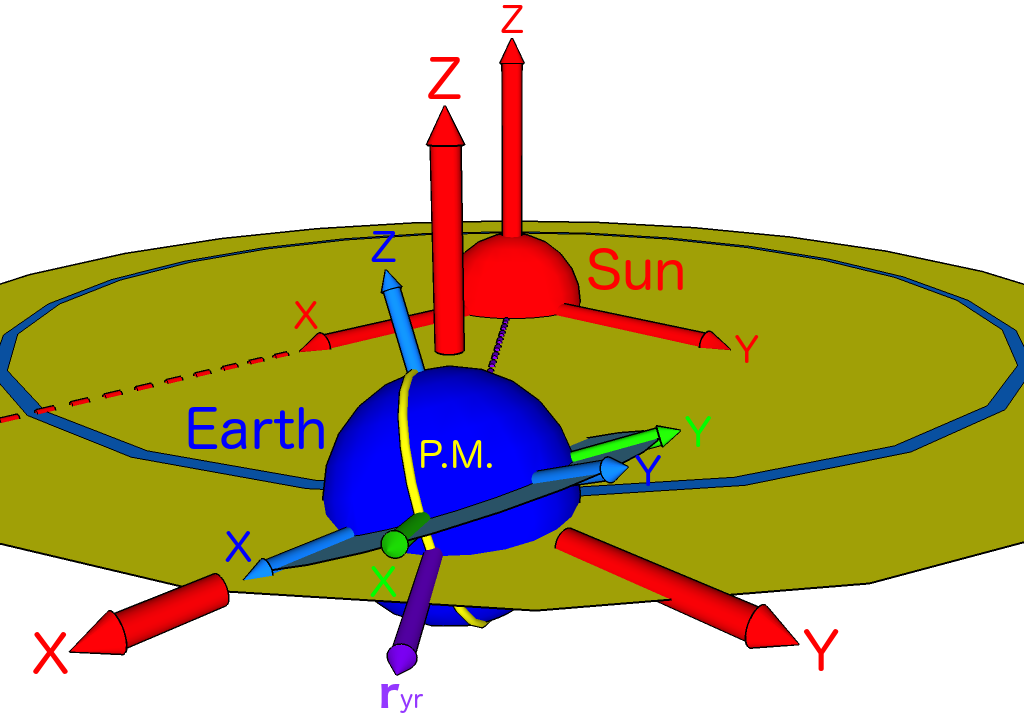}
 {The definition of
  the (light--green) Earth coordinate system
  at 12 o'clock midnight (the beginning)
  (i.e.,
   when the (yellow) Prime Meridian
   (the longitude 0$^{\circ}$)
   passes the purple arrow $\ryear$
   pointing from the Solar center to the Earth's center)
  of each single Solar day.
  The (red) Ecliptic and the (blue) Equatorial coordinate systems
  as well as
  the (blue) Earth's orbit around the Sun
  are also given here.
  See the text for the detailed description.%
  }

 As shown in Fig.~\ref{fig:E-Eq-S},
 we define
 the Earth coordinate system
 as follows:
 while
 the origin is also
 located at the Earth's center
 and
 the $\zE$--axis is still
 the Earth's north polar axis,
 the primary direction (the $\xE$--axis)
 points now from the Earth's center
 to the Prime Meridian
 (the longitude 0$^{\circ}$)
 at 12 o'clock midnight (the beginning)
 (i.e.,
  when the Prime Meridian
  passes the direction
  pointing from the Solar center to the Earth's center)
 of each single Solar day.
 The fundamental ($\xE - \yE$) plane is again
 the Equatorial plane
 and the right--hand convention is used
 to define the $\yE$--axis.

 Note that,
 for each single (Solar) day,
 the Earth coordinate system
 is fixed with the direction of the Prime Meridian
 at (UTC) 12 o'clock midnight,
 but rotates with the Earth
 during its orbital motion around the Sun.
 This means that
 our Earth coordinate system
 changes daily and discretely
 (see Table \ref{tab:CSs}).

\subsubsection{Transformations
               between the Equatorial and the Earth coordinate systems}
\label{subsubsec:tr-Eq-E}

 In our simulation package,
 the transformations of
 the 3-D (WIMP) velocity and neutrino momentum
 at the UTC incoming/scattering time $t$
 between the Equatorial
 and the Earth coordinate systems
 are pure rotations,
 which can be given by
\cheqnXa{A}
\beq
     {\bf v}_{\chi, {\rm E}}
  =  \MaEqE (t) \~ {\bf v}_{\chi, {\rm Eq}}
\~,
\label{eqn:bfvchiEq->bfvchiE}
\eeq
 and
\cheqnXb{A}
\beq
     {\bf p}_{\nu, {\rm E}}
  =  \MaEqE (t) \~ {\bf p}_{\nu, {\rm Eq}}
\~,
\label{eqn:bfpnuEq->bfpnuE}
\eeq
 respectively.
 Conversely,
 one has
%
 \cheqnXc{A}
\beq
     {\bf v}_{\rm N_R, Eq}
  =  \MaEEq (t) \~ {\bf v}_{\rm N_R, E}
\~,
\label{eqn:bfvNRE->bfvNREq}
\eeq
\cheqnX{A}
 with the time--dependent transformation matrices
 $\MaEqE (t)$ and $\MaEEq (t)$
 given in Eqs.~(\ref{eqn:Ma_Eq_E}) and (\ref{eqn:Ma_E_Eq}),
 respectively.

\subsubsection{Transformation matrices}
\label{subsubsec:Ma-XYZ_Eq-E}

 Following the calculations
 done by A.~Bandyopadhyay and D.~Majumdar
 in Ref.~\cite{Bandyopadhyay10},
 the transformation matrices
 between the Equatorial
 and the Earth coordinate systems
 can be expressed by
 \cite{DMDDD-N}
\cheqnXa{A}
\beqn
     \MaEqE (t)
 \=  \left[\begin{array}{c c c}
             \gamma (t) \cos(\psiyear (t - \tPM))                 ~&~
             \gamma (t) \sin(\psiyear (t - \tPM)) \cos(\psiEarth) ~&~
              0                                                    \\
            -\gamma (t) \sin(\psiyear (t - \tPM)) \cos(\psiEarth) ~&~
             \gamma (t) \cos(\psiyear (t - \tPM))                 ~&~
              0                                                    \\
              0                                                   ~&~
              0                                                   ~&~
              1                                                    \\
           \end{array}\right]
\~,
     \non\\
\label{eqn:Ma_Eq_E}
\eeqn
 and,
 conversely,
\cheqnXb{A}
\beqn
     \MaEEq (t)
 \=  \left[\begin{array}{c c c}
             \gamma (t) \cos(\psiyear (t - \tPM))                 ~&~
            -\gamma (t) \sin(\psiyear (t - \tPM)) \cos(\psiEarth) ~&~
              0                                                    \\
             \gamma (t) \sin(\psiyear (t - \tPM)) \cos(\psiEarth) ~&~
             \gamma (t) \cos(\psiyear (t - \tPM))                 ~&~
              0                                                    \\
              0                                                   ~&~
              0                                                   ~&~
              1                                                    \\
           \end{array}\right]
\~.
     \non\\
\label{eqn:Ma_E_Eq}
\eeqn
\cheqnX{A}%
 Here
 we define
\beq
         \gamma (t)
 \equiv  \frac{1}
              {\sqrt{  \cos^2(\psiyear (t - \tPM))
                     + \sin^2(\psiyear (t - \tPM)) \cos^2(\psiEarth) } }
\~,
\label{eqn:psi_yr_Earth}
\eeq
 and
 $\tPM$ indicates
 the fractional part of
 the UTC incoming/scattering time $t$ of
 each recorded
 WIMP/neutrino--nucleus scattering event
 in unit of day
 (see Fig.~\ref{fig:E-H-Lab}(b)).

\subsection{Laboratory--dependent coordinate systems}
\label{subsec:XYZ_H-Lab}

 Now
 we come to
 the horizontal and the laboratory coordinate systems.

\subsubsection{Definitions}
\label{subsubsec:def-XYZ_H-Lab}
\InsertSKPPlotD [6.5]
 {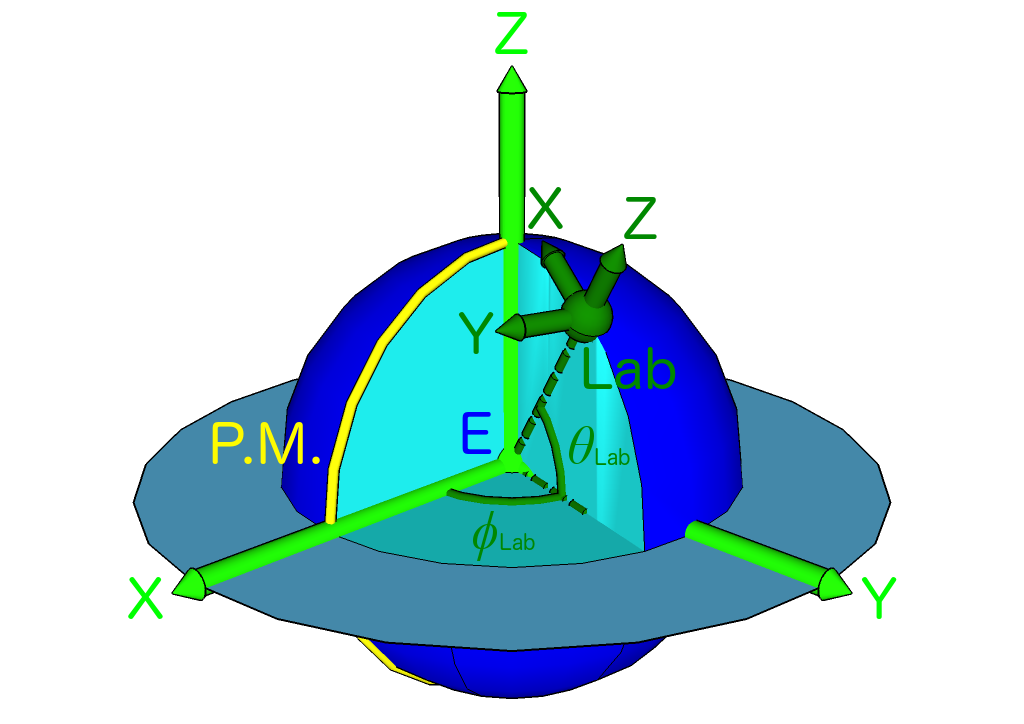}
 {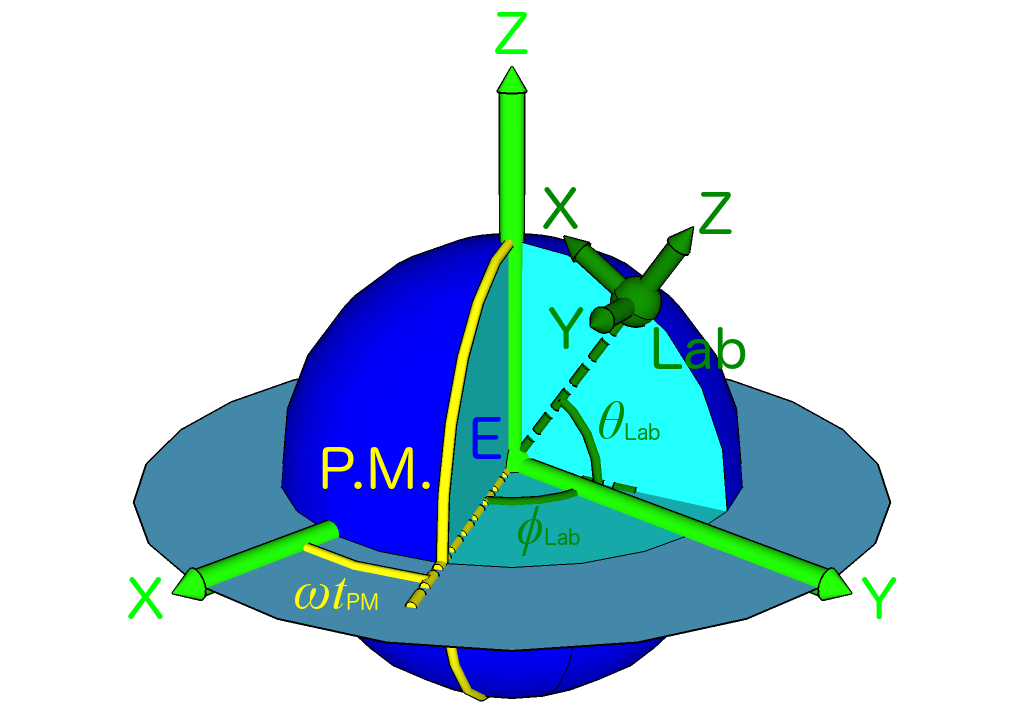}
 {Horizontal coordinate system}
 {Laboratory coordinate system}
 {E-H-Lab}
 {The definitions of
  the (dark--green) horizontal (a)
  and laboratory (b) coordinate systems.
  $\thetaLab$ and $\phiLab$ indicate
  the latitude and the longitude of
  the location of the laboratory of interest,
  respectively.
  $\omega \tPM$ indicates
  the rotation angle of the (yellow) Prime Meridian
  from (UTC) 12 o'clock midnight (the beginning) of
  each single Solar day.
  As a reference,
  our (light--green)
  Earth coordinate system
  is also sketched here.
  See the text for the detailed descriptions.%
  }

 In Figs.~\ref{fig:E-H-Lab},
 we sketch
 the definitions of
 the (dark--green) horizontal (a)
 and laboratory (b) coordinate systems,
 respectively.
 Our (light--green)
 Earth coordinate system
 is also sketched
 as a reference here.

 Firstly,
 the origin of the horizontal coordinate system
 is chosen as the location of
 the laboratory of interest
 at (UTC) 12 o'clock midnight (the beginning) of
 each single Solar day
 with
 $\thetaLab$ and $\phiLab$ indicating
 the latitude and the longitude of
 the laboratory location,
 respectively.
 The primary direction (the $\xH$--axis)
 and the $\zH$--axis
 point towards north
 and the zenith,
 respectively.
 Then,
 as usual,
 the right--handed convention is used
 for defining the $\yH$--axis.
 Note that,
 as the Earth coordinate system,
 for each single (Solar) day,
 our horizontal coordinate system
 is fixed with the direction of the Prime Meridian
 at (UTC) 12 o'clock midnight
 and thus
 changes daily and discretely.

 Moreover,
 we consider also
 the instantaneous (UTC) incoming/scattering time of
 each recorded
 WIMP/neutrino--nucleus scattering event
 and define
 our laboratory coordinate system.
 It is basically the same as
 the horizontal coordinate system,
 but rotates with the considered laboratory
 around the Earth's north polar ($\zEq/\zE$--axis)
 by an angle of $\omega \tPM$,
 where
\beq
         \omega
 \equiv  \frac{2 \pi}{1~{\rm day}}
         \abrac{1 + \frac{1}{365}}
\~,
\label{eqn:omega}
\eeq
 is the angular velocity of the Earth.
 Note that
 our laboratory coordinate system changes
 (rotates around the Earth's north polar axis)
 event by event
 (see Table \ref{tab:CSs}).

\subsubsection{Transformations
               between the Earth and the horizontal coordinate systems}
\label{subsubsec:tr-E-H}

 By definition,
 the transformations of
 the 3-D (WIMP) velocity and neutrino momentum
 (at the UTC incoming/scattering time $t$)
 between the Earth
 and the horizontal coordinate systems
 are pure time--independent rotations,
 which can be given by
\cheqnXa{A}
\beq
     {\bf v}_{\chi, {\rm H}}
  =  \MaEH (\thetaLab, \phiLab) \~ {\bf v}_{\chi, {\rm E}}
\~,
\label{eqn:bfvchiE->bfvchiH}
\eeq
 and
\cheqnXb{A}
\beq
     {\bf p}_{\nu, {\rm H}}
  =  \MaEH (\thetaLab, \phiLab) \~ {\bf p}_{\nu, {\rm E}}
\~,
\label{eqn:bfpnuE->bfpnuH}
\eeq
 respectively.
 Conversely,
%
 \cheqnXc{A}
\beq
     {\bf v}_{\rm N_R, E}
  =  \MaHE (\thetaLab, \phiLab) \~ {\bf v}_{\rm N_R, H}
\~,
\label{eqn:bfvNRH->bfvNRE}
\eeq
\cheqnX{A}
 where
 the transformation matrices
 $\MaEH (\thetaLab, \phiLab)$ and $\MaHE (\thetaLab, \phiLab)$
 depending only on the latitude and the longitude of
 the location of the considered laboratory
 $(\thetaLab, \phiLab)$
 are given in Eqs.~(\ref{eqn:Ma_E_H}) and (\ref{eqn:Ma_H_E}).

\subsubsection{Transformations
               between the horizontal and the laboratory coordinate systems}
\label{subsubsec:tr-H-Lab}

 Similar to Eqs.~(\ref{eqn:bfvchiE->bfvchiH})
 to (\ref{eqn:bfvNRH->bfvNRE}),
 the transformations (pure rotations) of
 the 3-D (WIMP) velocity and neutrino momentum
 at the UTC incoming/scattering time $t$
 between the horizontal
 and the laboratory coordinate systems
 can be given by
\cheqnXa{A}
\beq
     {\bf v}_{\chi, {\rm Lab}}
  =  \MaHLab (t, \thetaLab, \phiLab) \~ {\bf v}_{\chi, {\rm H}}
\~,
\label{eqn:bfvchiH->bfvchiLab}
\eeq
 and
\cheqnXb{A}
\beq
     {\bf p}_{\nu, {\rm Lab}}
  =  \MaHLab (t, \thetaLab, \phiLab) \~ {\bf p}_{\nu, {\rm H}}
\~,
\label{eqn:bfpnuH->bfpnuLab}
\eeq
 respectively.
 Conversely,
\cheqnXc{A}
\beq
     {\bf v}_{\rm N_R, H}
  =  \MaLabH (t, \thetaLab, \phiLab) \~ {\bf v}_{\rm N_R, Lab}
\~,
\label{eqn:bfvNRLab->bfvNRH}
\eeq
\cheqnX{A}
 where
 the transformation matrices
 $\MaHLab (t, \thetaLab, \phiLab)$ and $\MaLabH (t, \thetaLab, \phiLab)$
 depending not only on the latitude and the longitude of
 the laboratory location
 $(\thetaLab, \phiLab)$
 but also on the incoming/scattering time $t$ ($\tPM$)
 are given in Eqs.~(\ref{eqn:Ma_H_Lab}) and (\ref{eqn:Ma_Lab_H}).

\subsubsection{Transformation matrices}
\label{subsubsec:Ma-XYZ_H-Lab}

 Firstly,
 the transformation matrices
 between the Earth
 and the horizontal coordinate systems
 can be given by
 \cite{DMDDD-N}
\cheqnXa{A}
\beqn
     \MaEH (\thetaLab, \phiLab)
 \=  \left[\begin{array}{c c c}
            -\sin(\thetaLab) \cos(\phiLab) ~&~
            -\sin(\thetaLab) \sin(\phiLab) ~&~
             \cos(\thetaLab)                \\
                             \sin(\phiLab) ~&~
            -                \cos(\phiLab) ~&~
              0                             \\
             \cos(\thetaLab) \cos(\phiLab) ~&~
             \cos(\thetaLab) \sin(\phiLab) ~&~
             \sin(\thetaLab)                \\
           \end{array}\right]
\~.
     \non\\
\label{eqn:Ma_E_H}
\eeqn
 Conversely,
 we have
\cheqnXb{A}
\beqn
     \MaHE (\thetaLab, \phiLab)
 \=  \left[\begin{array}{c c c}
            -\sin(\thetaLab) \cos(\phiLab) ~&~
                             \sin(\phiLab) ~&~
             \cos(\thetaLab) \cos(\phiLab)  \\
            -\sin(\thetaLab) \sin(\phiLab) ~&~
            -                \cos(\phiLab) ~&~
             \cos(\thetaLab) \sin(\phiLab)  \\
             \cos(\thetaLab)               ~&~
              0                            ~&~
             \sin(\thetaLab)                \\
           \end{array}\right]
\~.
     \non\\
\label{eqn:Ma_H_E}
\eeqn
\cheqnX{A}%
 Remind that,
 since,
 by our definitions,
 both of
 the Earth
 and the horizontal coordinate systems
 are fixed with the direction of the Prime Meridian
 at (UTC) 12 o'clock midnight of
 each single Solar day,
 the transformations
 between them
 depend only on the location
 (the latitude and the longitude)
 of the considered laboratory.

 Similarly,
 the transformation matrices
 between the Earth
 and the laboratory coordinate systems
 can be obtained directly as
\cheqnXa{A}
\beqn
 \conti
     \MaELab (t, \thetaLab, \phiLab)
     \non\\
 \=  \footnotesize
     \left[\begin{array}{c c c}
            -\sin(\thetaLab) \cos\abrac{\phiLab + \omega \tPM} ~&~
            -\sin(\thetaLab) \sin\abrac{\phiLab + \omega \tPM} ~&~
             \cos(\thetaLab)                                    \\
                             \sin\abrac{\phiLab + \omega \tPM} ~&~
            -                \cos\abrac{\phiLab + \omega \tPM} ~&~
              0                                                 \\
             \cos(\thetaLab) \cos\abrac{\phiLab + \omega \tPM} ~&~
             \cos(\thetaLab) \sin\abrac{\phiLab + \omega \tPM} ~&~
             \sin(\thetaLab)                                    \\
           \end{array}\right]
\~,
\label{eqn:Ma_E_Lab}
\eeqn
 and
\cheqnXb{A}
\beqn
 \conti
     \MaLabE (t, \thetaLab, \phiLab)
     \non\\
 \=  \footnotesize
     \left[\begin{array}{c c c}
            -\sin(\thetaLab) \cos\abrac{\phiLab + \omega \tPM} ~&~
                             \sin\abrac{\phiLab + \omega \tPM} ~&~
             \cos(\thetaLab) \cos\abrac{\phiLab + \omega \tPM}  \\
            -\sin(\thetaLab) \sin\abrac{\phiLab + \omega \tPM} ~&~
            -                \cos\abrac{\phiLab + \omega \tPM} ~&~
             \cos(\thetaLab) \sin\abrac{\phiLab + \omega \tPM}  \\
             \cos(\thetaLab)                                   ~&~
              0                                                ~&~
             \sin(\thetaLab)                                    \\
           \end{array}\right]
\~.
     \non\\
\label{eqn:Ma_Lab_E}
\eeqn
\cheqnX{A}%
 Then,
 by combining Eqs.~(\ref{eqn:Ma_H_E}) and (\ref{eqn:Ma_Lab_E})
 with Eqs.~(\ref{eqn:Ma_E_Lab}) and (\ref{eqn:Ma_E_H}),
 the transformation matrices
 between the horizontal
 and the laboratory coordinate systems
 can be expressed as
\cheqnXa{A}
\beqn
 \conti
     \MaHLab (t, \thetaLab, \phiLab)
     \non\\
 \=  \MaELab (t, \thetaLab, \phiLab) \~
     \MaHE      (\thetaLab, \phiLab)
     \non\\
 \=  \scriptsize
     \left[\renewcommand{\arraystretch}{2}
           \begin{array}{c c c}
                      \cos(\omega \tPM)  \sin^2(\thetaLab) + \cos^2(\thetaLab) ~&~
                      \sin(\omega \tPM)  \sin  (\thetaLab)                     ~&~
            \bbig{1 - \cos(\omega \tPM)} \sin  (\thetaLab)   \cos  (\thetaLab)  \\
                    - \sin(\omega \tPM)  \sin  (\thetaLab)                     ~&~
                      \cos(\omega \tPM)                                        ~&~
                      \sin(\omega \tPM)                      \cos  (\thetaLab)  \\
            \bbig{1 - \cos(\omega \tPM)} \sin  (\thetaLab)   \cos  (\thetaLab) ~&~
                    - \sin(\omega \tPM)                      \cos  (\thetaLab) ~&~
                      \cos(\omega \tPM)  \cos^2(\thetaLab) + \sin^2(\thetaLab)  \\
           \end{array}\right]
\~,
     \non\\
\label{eqn:Ma_H_Lab}
\eeqn
 and
\cheqnXb{A}
\beqn
 \conti
     \MaLabH (t, \thetaLab, \phiLab)
     \non\\
 \=  \MaEH      (\thetaLab, \phiLab) \~
     \MaLabE (t, \thetaLab, \phiLab)
     \non\\
 \=  \scriptsize
     \left[\renewcommand{\arraystretch}{2}
           \begin{array}{c c c}
                      \cos(\omega \tPM)  \sin^2(\thetaLab) + \cos^2(\thetaLab) ~&~
                    - \sin(\omega \tPM)  \sin  (\thetaLab)                     ~&~
            \bbig{1 - \cos(\omega \tPM)} \sin  (\thetaLab)   \cos  (\thetaLab)  \\
                      \sin(\omega \tPM)  \sin  (\thetaLab)                     ~&~
                      \cos(\omega \tPM)                                        ~&~
                    - \sin(\omega \tPM)                      \cos  (\thetaLab)  \\
            \bbig{1 - \cos(\omega \tPM)} \sin  (\thetaLab)   \cos  (\thetaLab) ~&~
                      \sin(\omega \tPM)                      \cos  (\thetaLab) ~&~
                      \cos(\omega \tPM)  \cos^2(\thetaLab) + \sin^2(\thetaLab)  \\
           \end{array}\right]
\~.
     \non\\
\label{eqn:Ma_Lab_H}
\eeqn
\cheqnX{A}%
 Note that,
 while
 the transformations
 between the Earth
 and the laboratory coordinate systems
 in Eqs.~(\ref{eqn:Ma_E_Lab}) to (\ref{eqn:Ma_Lab_E})
 depend on
 both of the laboratory location
 and
 the incoming/scattering time of
 each
 WIMP/neutrino--nucleus scattering event
 (recorded in the considered laboratory),
 those
 between the horizontal
 and the laboratory coordinate systems
 are longitude ($\phiLab$) independent and
 depend only on
 the latitude of the laboratory location $\thetaLab$
 and the incoming/scattering time $t$.

\begin{table} [t!]
\small
\begin{center}
\renewcommand{\arraystretch}{1.5}
\begin{tabular}{|| c || c | c || c ||}
\hline
\hline
 \makebox[4   cm][c]{Coordinate system} &
 \makebox[2.5 cm][c]{Movement}          &
 \makebox[2.5 cm][c]{Rotation}          &
 \makebox[6   cm][c]{Style}             \\
\hline
\hline
 Galactic   & $\times$          & $\times^\dagger$ & Fixed \\
\hline
 Ecliptic   & $\surd$           & $\times$         & Orbital $\to$ approximately linear \\
 Equatorial & $\surd$           & $\times$         & Linear + orbital $\to$ spiral      \\
\hline
 Earth      & $\times^\ddagger$ & $\surd$          & Daily and discrete           \\
 Horizontal & $\times^\ddagger$ & $\surd$          & Daily and discrete           \\
 Laboratory & $\times^\ddagger$ & $\surd$          & Instantaneous and continuous \\
\hline
\hline
\end{tabular}
\end{center}
\caption{
 The summary of
 the styles of the movements and the rotations of
 all six celestial coordinate systems
 defined in our simulation package.
\\
 $^\dagger$:
 The tiny angle
 swept by the connection
 between the Solar and the Galactic centers
 during the orbital motion of the Solar system
 in the Galaxy
 is ignored in our package.
\\
 $^\ddagger$:
 Fixed on the Earth
 and combined additionally with
 the ``linear + orbital $\to$ helical'' movement of
 the Equatorial coordinate system.
}
\label{tab:CSs}
\end{table}
\subsection{Incoming--WIMP/neutrino coordinate systems}
\label{subsec:XYZ_chi}
\label{subsec:XYZ_nu}

 For our MC simulation of
 3-D elastic WIMP/neutrino--nucleus scattering event,
 we have introduced
 the incoming--WIMP/neutrino coordinate systems
 defined in Sec.~{\ref{subsec:XYZ_chi}.

\subsubsection{Transformations
               between the laboratory
               and the incoming--WIMP/neutrino coordinate systems}
\label{subsubsec:tr-Lab-chi}
\label{subsubsec:tr-Lab-nu}

 Finally,
 for the transformation (pure rotation) of
 the recoil direction of
 the WIMP/neutrino--scattered target nucleus
 generated in the incoming--WIMP/neutrino coordinate systems
 to the laboratory coordinate system,
 one has
\cheqnXa{A}
\beq
     {\bf v}_{\rm N_R, Lab}
  =  \MachiLab (\thetachiLab, \phichiLab) \~ {\bf v}_{\rm N_R, \chi_{in}}
\~,
\label{eqn:bfvNRchi->bfvNRLab}
\eeq
 and
\cheqnXb{A}
\beq
     {\bf v}_{\rm N_R, Lab}
  =  \ManuLab (\thetanuLab, \phinuLab) \~ {\bf v}_{\rm N_R, \nu_{in}}
\~,
\label{eqn:bfvNRnu->bfvNRLab}
\eeq
\cheqnX{A}
 respectively.
 Here
 the transformation matrices
 $\MachiLab (\thetachiLab, \phichiLab)$
 and $\ManuLab  (\thetanuLab,  \phinuLab)$
 depending on
 the elevations $\thetachiLab$
 and $\thetanuLab$
 as well as
 the azimuthal angle $\phichiLab$
 and $\phinuLab$ of
 the moving direction of
 the incident WIMP/neutrino
 measured in the laboratory coordinate system
 are given in Eqs.~(\ref{eqn:Ma_chi_Lab})
 and (\ref{eqn:Ma_nu_Lab}),
 respectively}.

\subsubsection{Transformation matrices}
\label{subsubsec:Ma-XYZ_chi-Lab}
\label{subsubsec:Ma-XYZ_nu-Lab}

 Similar to the transformations
 between the horizontal
 and the Earth coordinate systems,
 the transformations
 from the incoming--WIMP/neutrino coordinate systems
 to the laboratory coordinate system
 can be done by rotating
 first    $\pi / 2 - \thetachiLab$
 and $\pi / 2 - \thetanuLab$
 around the $\ychi$-- and $\ynu$--axis
 and then $\pi     - \phichiLab$
 and $\pi     - \phinuLab$
 around the $\zchi$-- and $\znu$--axis
 (see Fig.~\ref{fig:chi-Lab}),
 respectively.
 Thus
 they can be given by
\cheqnXa{A}
\beqn
 \conti
     \MachiLab (\thetachiLab, \phichiLab)
     \non\\
 \=  \left[\begin{array}{c c c}
            -\sin(\thetachiLab) \cos(\phichiLab) ~&~
                                \sin(\phichiLab) ~&~
             \cos(\thetachiLab) \cos(\phichiLab)  \\
            -\sin(\thetachiLab) \sin(\phichiLab) ~&~
            -                   \cos(\phichiLab) ~&~
             \cos(\thetachiLab) \sin(\phichiLab)  \\
             \cos(\thetachiLab)                  ~&~
              0                                  ~&~
             \sin(\thetachiLab)                   \\
           \end{array}\right]
\~,
\label{eqn:Ma_chi_Lab}
\eeqn
 and
\cheqnXb{A}
\beqn
 \conti
     \ManuLab (\thetanuLab, \phinuLab)
     \non\\
 \=  \left[\begin{array}{c c c}
            -\sin(\thetanuLab) \cos(\phinuLab) ~&~
                               \sin(\phinuLab) ~&~
             \cos(\thetanuLab) \cos(\phinuLab)  \\
            -\sin(\thetanuLab) \sin(\phinuLab) ~&~
            -                  \cos(\phinuLab) ~&~
             \cos(\thetanuLab) \sin(\phinuLab)  \\
             \cos(\thetanuLab)                 ~&~
              0                                ~&~
             \sin(\thetanuLab)                  \\
           \end{array}\right]
\~,
\label{eqn:Ma_nu_Lab}
\eeqn
\cheqnX{A}
 respectively.

%

%
%
%
 %
%

%
%

%

%
%
%
\end{document}